\documentclass[10pt,aps,prd,twocolumn,nofootinbib,superscriptaddress,floatfix,
preprintnumbers,raggedbottom]{revtex4-2}

\usepackage[tbtags]{amsmath}
\usepackage{amssymb,bm}
\allowdisplaybreaks[4]
\usepackage[dvipdfmx]{graphicx}
\graphicspath{{./}}
\usepackage{color}
\definecolor{orange}{rgb}{1,0.5,0}
\usepackage{hyperref}
\hypersetup{
   hidelinks,
   pdftitle={First post-Newtonian waveforms and gravitational memory from quasi-circular inspirals of spontaneously scalarized charged black holes},
   pdfauthor={Pawan Kumar Gupta, Antonio De Felice and Shinji Tsujikawa},
   pdfsubject={Scalarized BH matching, relative-1PN circular oscillatory waveforms and displacement memory}
}
\usepackage{enumitem}
\usepackage{array}
\usepackage{mathrsfs,booktabs,needspace}

\numberwithin{equation}{section}
\renewcommand{\theequation}{\arabic{section}.\arabic{equation}}

\newcommand{\Mpl}{M_{\rm Pl}}
\newcommand{\dd}{\mathrm d}
\newcommand{\qG}[1]{q_{#1}^{\rm G}}
\newcommand{\cD}{\mathcal D}
\newcommand{\cK}{\mathcal K}
\newcommand{\cC}{\mathcal C}
\newcommand{\ah}{\widehat\alpha}
\newcommand{\bh}{\widehat\beta}
\newcommand{\ord}[1]{\mathcal O(#1)}

\newcommand{\be}{\begin{equation}}
\newcommand{\ee}{\end{equation}}
\newcommand{\ba}{\begin{eqnarray}}
\newcommand{\ea}{\end{eqnarray}}

\begin{document}

\preprint{YITP-26-175, WUCG-26-14}

\title{First post-Newtonian waveforms and gravitational memory \texorpdfstring{\\}{ }
from quasi-circular inspirals of spontaneously scalarized charged black holes}
\author{Pawan Kumar Gupta}
\email{pkgupta@camk.edu.pl}
\affiliation{Nicolaus Copernicus Astronomical Center, Polish Academy of Sciences, 00-716, Warsaw, Poland}

\author{Antonio De Felice}
\email{antonio.defelice@yukawa.kyoto-u.ac.jp}
\affiliation{Center for Gravitational Physics 
and Quantum Information, Yukawa Institute for 
Theoretical Physics, Kyoto University, 
606-8502, Kyoto, Japan}

\author{Shinji Tsujikawa}
\email{tsujikawa@waseda.jp}
\affiliation{Department of Physics, Waseda University, 3-4-1 Okubo, Shinjuku, Tokyo 169-8555, Japan}

\date{\today}

\begin{abstract}
We derive the Fourier phase, tensor amplitudes, and secular null
displacement memory through relative first post-Newtonian (1PN) order
for quasi-circular inspirals of nonrotating, spontaneously scalarized
charged black holes in Einstein--scalar--Maxwell theory with an even
exponential gauge coupling. Isolated black-hole solutions matched at
fixed electric charge and horizon area supply the masses and scalar
responses. In the tensor quadrupole-driven (QD) regime, we expand
to first order in additional radiation and nonlinear radiative source
corrections, keeping the full conservative charge dependence.
The leading dipole flux promotes higher-order sources, wave tails,
and orbital harmonics through the sixth into the relative-1PN waveform.
We also obtain waveforms for dipole-driven (DD) inspirals and for vanishing
leading dipoles with finite additional quadrupole radiation.
Matched binaries illustrate all three regimes. When both charge-to-mass ratios agree between the bodies, the
leading dipoles cancel. A general
relativity (GR) fit can then reproduce the leading phase and amplitude
by adjusting the masses and distance. For the sequence studied here,
the 1PN phase and the accumulated memory distinguish the two waveforms.
For a scalarized charged black hole with a neutral Schwarzschild
companion, increasing the matched charges strengthens dipole radiation,
accelerates the inspiral, and further reduces the phase, spectral
amplitude, and accumulated memory relative to GR over the same frequency
interval. Scalar and electric radiation enter the memory with different
angular weights, providing information beyond their combined power in
the phase.
\end{abstract}
\maketitle

\section{Introduction}
\label{sec:introduction}
Gravitational-wave (GW) observations probe dynamical strong-field
gravity. The first binary black-hole (BH)
detection~\cite{LIGOScientific:2016aoc} and subsequent events
test general relativity
(GR)~\cite{Will:2014kxa,Berti:2015itd,Yunes:2016jcc,
LIGOScientific:2016lio,LIGOScientific:2018dkp,LIGOScientific:2020tif}.
The Advanced LIGO, Advanced Virgo, and KAGRA interferometers provide
the observational basis for such tests~\cite{LIGOScientific:2014pky,
VIRGO:2014yos,KAGRA:2018plz}. We focus on the inspiral before
coalescence, when a post-Newtonian (PN) expansion connects the orbital
dynamics and energy loss to the GW phase and amplitude.

Parameterized tests constrain departures from GR without selecting a
specific alternative theory~\cite{Arun:2006hn,Yunes:2009ke,
Mishra:2010tp,Li:2011cg,LIGOScientific:2019fpa,
LIGOScientific:2021sio,LIGOScientific:2021nrg,Shoom:2021mdj,
LIGOScientific:2026fcf,LIGOScientific:2026gwtc5gr}.
Theory-specific calculations instead connect those departures to
additional fields and their couplings~\cite{Will:1994fb,Yagi:2011xp,Yunes:2011we,Alsing:2011er,
Berti:2012bp,Yagi:2012ya,Yagi:2012vf,Mirshekari:2013vb,
Lang:2013fna,Lang:2014osa,Sennett:2016klh,Zhang:2017srh,
Sagunski:2017nzb,Silva:2017uqg,Liu:2018sia,Niu:2019ywx,
Liu:2020moh,Gupta:2021rod,Bernard:2022noq,Higashino:2022izi,
Gupta:2026dnd}.
The examples span scalar--tensor and Horndeski waveforms, massive scalars,
screened interactions, and quadratic-curvature gravity. Conservative and radiative corrections
must be treated consistently~\cite{Sotiriou:2015pka,
Berti:2018cxi,vanGemeren:2023rhh}.

Spontaneous scalarization provides a strong-field mechanism for generating
scalar charge. Damour and Esposito-Far\`ese first established this
phenomenon for neutron stars (NSs) in scalar--tensor
gravity~\cite{Damour:1993hw,Damour:1996ke}.
Scalar--Gauss--Bonnet couplings also permit scalarized
BHs~\cite{Doneva:2017bvd,Silva:2017uqg,Antoniou:2017acq},
including rotating solutions~\cite{Cunha:2019dwb} and branches whose
scalarization is induced by
spin~\cite{Dima:2020yac,Herdeiro:2020wei,Berti:2020kgk}.
Coupling a scalar to a gauge field instead realizes scalarization
within Einstein gravity, for charged
BHs~\cite{Herdeiro,Fernandes} and charged stars~\cite{Minamitsuji:2021vdb}.

Charged BH dynamics and radiation have been studied analytically and
numerically~\cite{Cardoso:2016olt,Bozzola:2020mjx,Bozzola:2021elc,
Wang:2020ori,Gupta:2021rod,Gupta:2022spq}.
A dark gauge field decoupled from Standard Model particles can evade
ordinary plasma neutralization~\cite{Cardoso:2016olt}. We use
``electric charge'' for the conserved charge of this Abelian field.
Scalar--gauge couplings evade minimally coupled scalar no-hair
assumptions~\cite{Bekenstein:1995un}. Analytic dilatonic
BHs~\cite{Gibbons:1987ps,Garfinkle:1990qj} motivate effective-particle
matching to binary dynamics~\cite{Julie:2017rpw,Julie,Khalil,Gupta:2026mqk}.

We study Einstein--scalar--Maxwell (ESM) theory with a real scalar
$\varphi$ and an Abelian vector $A_\mu$ coupled through the gauge
kinetic function $\mu(\varphi)=\exp(-\beta_{\rm ESM}\varphi^2/\Mpl^2)$.
Here $\Mpl=(8\pi G)^{-1/2}$ is the reduced Planck mass and $G$ is
Newton's constant. For the dimensionless coupling $\beta_{\rm ESM}<-1/8$,
a nodeless spherical scalar mode appears on the Reissner--Nordstr\"om
(RN) branch at a critical charge-to-mass ratio
(Sec.~\ref{sec:static-charges}). The even coupling gives two scalarized
branches related by $\varphi\to-\varphi$, with opposite scalar charges.
This representative model fixes the isolated nodeless BHs and the
strong-field parameters entering their binary waveform. The higher
response coefficients require varying the asymptotic scalar field at
fixed electric charge and horizon area. They cannot be obtained from
scalar charges calculated only for a vanishing asymptotic scalar field.
The combined gravitational, scalar, and electric force must also be
attractive at Newtonian order for the matched BHs to form a bound binary.

Restricting the coupling makes the isolated matching and radiative
calculation tractable within one specified theory. After fixing the
same vacuum normalization, the local PN expressions also apply to
smooth functions satisfying
$\left.\mathrm d\mu/\mathrm d\varphi\right|_{\varphi=\varphi_\infty}=0$,
where $\varphi_\infty$ is the asymptotic scalar value, with the second
derivative retained explicitly. Each function requires new isolated-BH
solutions and response matching. A nonzero first derivative introduces
a scalar--Maxwell vertex linear in the scalar perturbation and requires
additional conservative and radiative terms already at 1PN.

Reference~\cite{DeFelice} derived leading-order inspiral waveforms in
ESM theory, including the leading scalar and vector dipole corrections.
Here we obtain the tensor waveforms of spontaneously scalarized charged
BH binaries on adiabatic quasi-circular inspirals. We evaluate the
multipoles over one orbit at fixed separation and frequency and then use
energy balance to evolve the frequency. The resulting Fourier phase
and amplitudes include relative 1PN corrections. In GR, the leading
quadrupolar phase fixes the chirp mass, and its 1PN correction supplies
independent mass-ratio information.

The inspiral admits three controlled expansions.
In the tensor quadrupole-driven (QD) regime, the waveform is expanded to first order jointly in the additional radiative
flux and nonlinear radiative source amplitudes, while the conservative
charge dependence is kept unexpanded. The leading dipole flux is one
PN order below the tensor quadrupole: its products with higher sources
therefore require 2PN source and binding-energy coefficients, mass tails, and harmonics through
the sixth for a relative-1PN Fourier waveform. We also give the
relative-1PN waveform in the dipole-driven (DD) regime and a separate expression for
vanishing leading dipoles with finite scalar and electric quadrupole
flux. The scalar-free Einstein--Maxwell binary limit provides charged-BH
checks~\cite{Gupta:2022spq,Placidi:2025xyi}.

We compute the secular tensor null displacement memory accumulated
during the same inspiral intervals~\cite{Christodoulou1991,
Thorne1992,Favata,BieriGarfinkle2014}. This nonoscillatory strain is
sourced by the angular distribution of outgoing radiation. Its 1PN
calculation requires interferences that disappear from the total
luminosity, and its accumulation must use the same orbital balance
as the oscillatory waveform. We recover the GR result~\cite{Favata2009Memory}.
Scalar and electric radiation have different projected memory weights,
so memory can probe their relative contributions even when phasing
primarily measures their combined energy loss.

The main matched applications compare two charge configurations. For two
scalarized BHs on the same branch with equal scalar and electric
charge-to-mass ratios, the leading dipoles cancel, but scalar and
electric quadrupoles and conservative corrections remain. We compare
the phase, spectral amplitude, and memory with GR at the same masses
and distance. A GR reference with shifted masses and distance can match
the leading phase and amplitude; for the studied sequence, its masses
cannot also reproduce the 1PN phase coefficient. Memory supplies a
further comparison after that leading adjustment.

When only one member is a scalarized charged BH and the other is an
uncharged Schwarzschild BH, the binary instead has nonzero scalar and
electric dipoles. Their combined power accelerates the inspiral and
changes the leading frequency dependence of the phase and Fourier
amplitude. Along the matched sequence, increasing the charges lowers
these ratios to GR while increasing their departures from unity.
Memory also depends on how the outgoing energy is shared between the
scalar and electric fields. These comparisons illustrate potential
waveform signatures. Observational charge bounds require a joint
parameter analysis. A same-branch pair with slightly unequal electric
ratios illustrates a QD inspiral with weak dipole radiation.

The PN expansion assumes a weak orbital field and slow relative motion.
Each BH's strong-field response is matched adiabatically on a chosen
branch. Branch changes, merger, and ringdown need further calculations.

Sections~\ref{sec:action} and~\ref{sec:isolated} introduce the
effective action and match its parameters to isolated BHs.
Section~\ref{sec:conservative} relates the binding energy to the
orbital frequency.
Sections~\ref{sec:circular-radiation} and~\ref{sec:leading-memory}
derive the oscillatory waveform and memory using the same energy
balance. Section~\ref{sec:nlo-example} applies the results to
matched binaries, and Sec.~\ref{sec:conclusions} summarizes the
comparisons with GR. Appendix~\ref{app:numerical} describes the isolated-BH
matching, and Appendix~\ref{app:unreduced} derives the conservative
dynamics, including the 2PN energy and separation.
Appendices~\ref{app:tensor-moments} and~\ref{app:radiative-reduction}
derive the instantaneous tensor moments and 1PN luminosities,
respectively. Appendix~\ref{app:complete-2pn} gives the higher
radiative moments, Appendix~\ref{app:qd-integration} integrates the
frequency evolution, and Appendix~\ref{app:memory-completion}
projects the angular radiation pattern onto the memory.

We set the speed of light $c$ and the reduced Planck constant $\hbar$
to unity and use the metric signature $(-+++)$.
Greek indices run from $0$ to $3$ and spatial Latin indices from
$1$ to $3$, with repeated indices summed. A dot denotes a derivative
with respect to source time, and a superscript $(n)$ denotes $n$
such derivatives on a source moment or orbital tensor. Superscripts
in square brackets label PN order. A comma followed by a field name
denotes differentiation with respect to that field. A prime on a
background field denotes a radial derivative.

\section{Einstein--scalar--Maxwell theory and effective action}
\label{sec:action}

We consider ESM theory with a spacetime
metric $g_{\mu\nu}$, a real, neutral, massless scalar $\varphi$, and a
massless Abelian gauge potential $A_\mu$. The bulk action is
\begin{equation}
 S_{\rm bulk}=\int\dd^4x\sqrt{-g_{\rm M}}\biggl[\frac{\Mpl^2}{2}R-\frac{1}{2}(\nabla\varphi)^2
 -\frac{\mu(\varphi)}{4}F_{\mu\nu}F^{\mu\nu}\biggr],
 \label{eq:action}
\end{equation}
where $g_{\rm M}=\det(g_{\mu\nu})$, $R$ is the Ricci scalar,
$\nabla_\mu$ is the metric-compatible covariant derivative, and
$(\nabla\varphi)^2=g^{\mu\nu}\nabla_\mu\varphi\nabla_\nu\varphi$.
The field strength is $F_{\mu\nu}=\partial_\mu A_\nu-
\partial_\nu A_\mu$, with indices raised by the inverse metric $g^{\mu\nu}$.
We write $F^2=F_{\mu\nu}F^{\mu\nu}$.
The gauge potential is canonically normalized at $\varphi=0$.
We choose the positive gauge kinetic function
\begin{equation}
\mu(\varphi)=\exp\left(-\beta_{\rm ESM}\frac{\varphi^2}{\Mpl^2}\right),
\label{eq:coupling}
\end{equation}
where $\beta_{\rm ESM}$ is a dimensionless microscopic coupling.
There is no scalar potential. The bulk action is invariant under
$\varphi\to-\varphi$, and $\mu(0)=1$, $({\rm d}\mu/{\rm d} \varphi)(0)=0$.
The asymptotically vanishing scalar vacuum is used for the BH solutions
and binary configurations considered below. The coupling function itself
is held fixed when varying the asymptotic scalar to determine the
response of an isolated BH.
The full function in Eq.~\eqref{eq:coupling} determines the isolated-BH
solutions and their response in Sec.~\ref{sec:isolated}, while its
evenness relates the reflected scalar branches. The weaker local
conditions needed for the binary formulas are specified in
Sec.~\ref{sec:conservative}.

It is convenient to use the geometric variables of the scalarized-BH
literature~\cite{Herdeiro,Fernandes},
\begin{equation}
 \phi=\frac{\varphi}{\sqrt2\Mpl},\qquad
 \mathcal A_\mu=\sqrt{4\pi G}\,A_\mu,\qquad
 \alpha_{\rm H}=2\beta_{\rm ESM}.
 \label{eq:rescaled-variables}
\end{equation}
In terms of these fields, Eq.~\eqref{eq:action} becomes
\begin{equation}
 S_{\rm bulk}=\frac{1}{16\pi G}\int\dd^4x\sqrt{-g_{\rm M}}
 \left[R-2(\nabla\phi)^2-e^{-\alpha_{\rm H}\phi^2}\mathcal F^2\right],
 \label{eq:geometric-action}
\end{equation}
where $\mathcal F_{\mu\nu}=\partial_\mu\mathcal A_\nu-
\partial_\nu\mathcal A_\mu$ and
$\mathcal F^2\equiv\mathcal F_{\mu\nu}\mathcal F^{\mu\nu}$.
Our field derivatives obey $\mu_{,\phi}=\sqrt2\Mpl\mu_{,\varphi}$.
The parameter $\alpha_{\rm H}$ corresponds to the coupling called
$\alpha$ in Ref.~\cite{Herdeiro}; it must not be confused with
the BH scalar sensitivities defined in Sec.~\ref{sec:response-completion}.

For the effective two-body description, the BHs are represented at
separations much larger than their horizon radii by worldlines
$x_I^\mu$ ($I=A,B$)~\cite{Julie:2017rpw,Julie,Khalil}.
Each BH carries a primary conserved electric charge $q_I$. We denote by
$m_I$ its Arnowitt--Deser--Misner (ADM) mass in isolation at the
asymptotic scalar value $\varphi_\infty$.
We use the same canonical potential $A_\mu$, field strength, and
worldline sign as Eq.~(2.3) of Ref.~\cite{DeFelice}.
The electromagnetic coupling is $-q_I\int A_\mu\dd x_I^\mu$.
The charge $q_I$ is the coefficient of this canonical worldline
coupling.
By Gauss's law it determines the Coulomb coefficient; their relation
also depends on the asymptotic gauge kinetic coupling, as detailed
in Sec.~\ref{sec:static-charges}.
For the binary calculation we additionally use Gaussian variables,
\begin{align}
A_\mu^{\rm G}&=\sqrt{4\pi}\,A_\mu,\nonumber\\
 \qG{I}&=\frac{q_I}{\sqrt{4\pi}},\nonumber\\
 \mathcal A_\mu&=\sqrt G\,A_\mu^{\rm G}.
\label{eq:gaussian-normalization}
\end{align}
Thus $\qG{I}$ is the same conserved charge in Gaussian normalization,
not an additional charge, and
$-q_I A_\mu\dd x_I^\mu=-\qG{I}A_\mu^{\rm G}\dd x_I^\mu$.
The superscript ${\rm G}$ means Gaussian normalization, whereas
$G$ without a superscript is Newton's constant.
There is no sign reversal in Eq.~\eqref{eq:gaussian-normalization}.
The Maxwell term in these variables is
$-\int\dd^4x\sqrt{-g_{\rm M}}\,\mu(\varphi)(F^{\rm G})^2/(16\pi)$,
with $F_{\mu\nu}^{\rm G}=\partial_\mu A_\nu^{\rm G}-
\partial_\nu A_\mu^{\rm G}$.
The normalization $q_I^{\rm G}=q_I/\sqrt{4\pi}$ is independent of
$\mu_\infty\equiv\mu(\varphi_\infty)$, so varying the asymptotic
scalar at fixed $q_I$ also keeps $q_I^{\rm G}$ fixed.
Reference~\cite{DeFelice} uses the charge-to-mass
ratio $q_I/(\sqrt{4\pi\mu_\infty G}\,m_I)$. At our matching vacuum
$\varphi_\infty=0$, $\mu_\infty=1$, so this equals the signed ratio
$e_I=q_I/(\sqrt{4\pi G}\,m_I)$ used in the binary calculation
[Eq.~\eqref{eq:e-convention}].

We denote by $\varphi_\infty$ the asymptotic scalar-field value of an
isolated reference BH, and we define
$\phi_\infty=\varphi_\infty/(\sqrt2\Mpl)$ and
$\chi=\phi-\phi_\infty$. The leading point-particle action is
\begin{equation}
 S_{\rm pp}={}-\sum_{I=A,B}\int m_I(\phi_\infty+\chi)\dd\tau_I
 -\sum_{I=A,B}q_I\int A_\mu\dd x_I^\mu,
 \label{eq:point-particle}
\end{equation}
where $\dd\tau_I=\sqrt{-g_{\mu\nu}\dd x_I^\mu\dd x_I^\nu}$ is
proper time, $u_I^\mu=\dd x_I^\mu/\dd\tau_I$ is the four-velocity,
and $m_I(\phi)\equiv m_I(\varphi=\sqrt2\Mpl\phi)$ is the
effective gravitational mass. The reference mass is $m_I=m_I(\phi_\infty)$,
evaluated at $\phi_\infty=0$ for the binary. We match the response
of $m_I(\phi)$ to the regular external scalar at fixed charge and horizon
area, including the BH's strong-field scalar and electric configuration
as described in
Sec.~\ref{sec:response-completion}. We denote by $\chi_I$ the regular
value of $\chi$ on the worldline of body $I$. It includes the
companion's field and excludes the self-field already encoded in $m_I$.
The electric charges are conserved.
At this point-particle order, the total effective action for the binary is
\begin{equation}
 S_{\rm total}=S_{\rm bulk}+S_{\rm pp}.
 \label{eq:total-action}
\end{equation}

Varying the total action with respect to $A_\mu$ gives the sourced
Maxwell equation with the same sign as Ref.~\cite{DeFelice},
\begin{gather}
 \nabla_\nu[\mu(\varphi)F^{\nu\mu}]=J_{\rm em}^\mu,\\
 J_{\rm em}^\mu=\frac{1}{\sqrt{-g_{\rm M}}}\sum_I q_I
       \int\dd\tau_I\,u_I^\mu\delta^{(4)}(x-x_I).
\end{gather}
Here $J_{\rm em}^\mu$ is the electric four-current. The four-dimensional
Dirac delta $\delta^{(4)}(x-x_I)$ localizes the current at the
worldline point $x_I^\mu(\tau_I)$.
Equivalently, $\nabla_\nu[\mu F_{\rm G}^{\nu\mu}]=4\pi j_{\rm G}^\mu$,
where $j_{\rm G}^\mu=J_{\rm em}^\mu/\sqrt{4\pi}$ is the worldline
current. Rewriting the curved-spacetime equation with a flat wave
operator moves metric-dependent terms into an effective field source.
The 1PN effective charge density given later in
Eq.~\eqref{eq:maxwell-effective-density}
changes the radiative dipole while preserving the charges $q_I$.
Section~\ref{sec:isolated} fixes the worldline masses and scalar
responses by solving the source-free exterior equations with regular
horizon and asymptotic boundary conditions.

\section{The isolated scalarized branch}
\label{sec:isolated}
The binary effective action requires the mass, conserved electric charge,
and scalar response of each BH. We obtain these quantities from isolated
solutions of the source-free bulk equations. We first establish the
background equations and asymptotic charge conventions. We then construct
BHs with regular outer horizons, show their exterior radial profiles,
and extract the charge curves.
Finally, we determine the mass derivatives that enter the 1PN dynamics
of Sec.~\ref{sec:conservative} and the radiation calculation beginning
in Sec.~\ref{sec:circular-radiation}.

\subsection{Background equations and asymptotic charges}
\label{sec:static-charges}
We use the areal radius $r$ and write the static, spherically symmetric
metric as
\begin{align}
\dd s^2={}&-N(r)e^{-2\delta(r)}\dd t^2
       +\frac{\dd r^2}{N(r)}+r^2\dd\Omega^2,\nonumber\\
 N(r)={}&1-\frac{2\mathfrak m(r)}{r}.
\label{eq:static-metric}
\end{align}
Here $\mathfrak m(r)$ is the geometrical mass function,
$N(r)$ is the inverse radial metric component, and $\delta(r)$
is the dimensionless redshift function.
The unit-sphere line element is
$\dd\Omega^2=\dd\theta^2+\sin^2\theta\,\dd\varphi_{\rm az}^2$, where $\theta$ and $\varphi_{\rm az}$ are the polar and azimuthal angles. We denote the areal radius
of the outer event horizon by $r_H$, so that $N(r_H)=0$ and
$N(r)>0$ in the exterior. Its area is $A_H=4\pi r_H^2$.
We choose a purely electric potential and a radial scalar profile,
\begin{equation}
 \mathcal A_\mu=(V(r),0,0,0),\qquad \phi=\phi(r),
 \label{eq:static-potential}
\end{equation}
with components ordered as $(t,r,\theta,\varphi_{\rm az})$.
Thus $V=\mathcal A_t$ and $\mathcal F_{rt}=V'$; throughout this
section a prime on a background function denotes $\dd/\dd r$.
The asymptotic value of the mass function defines the geometrical BH mass, 
\begin{equation}
M_{\rm BH}\equiv\mathfrak m(\infty)=Gm\,,
\end{equation}
where $m$ is the physical ADM mass. We impose $\delta(\infty)=0$ and
$V(\infty)=0$ to fix the time normalization and electric gauge.

Variation of Eq.~\eqref{eq:action} gives the Maxwell and scalar equations
\begin{align}
 \nabla_\mu\bigl[\mu(\varphi)F^{\mu\nu}\bigr]&=0,
 \label{eq:covariant-maxwell}\\
 \Box\varphi&=\frac14\mu_{,\varphi}F_{\mu\nu}F^{\mu\nu},
 \label{eq:covariant-scalar}
\end{align}
where $\Box=\nabla_\mu\nabla^\mu$ and a comma denotes a field
derivative. The Maxwell equation has the first integral
\begin{equation}
 -r^2e^{\delta-\alpha_{\rm H}\phi^2}V'=\mathcal Q.
 \label{eq:maxwell-first-integral}
\end{equation}
The integration constant $\mathcal Q$ is the conserved electric flux
in geometric normalization. Since $F^{rt}=-e^{2\delta}A_t'$ and
$\sqrt{-g_{\rm M}}=e^{-\delta}r^2\sin\theta$, Gauss's law with our worldline sign gives the isolated BH's canonical charge $q=-4\pi r^2e^\delta\mu(\varphi)A_t'$.
Using $V=\sqrt{4\pi G}\,A_t$ and
$q^{\rm G}=q/\sqrt{4\pi}$, we therefore find
\begin{equation}
 \mathcal Q=\sqrt G\,q^{\rm G}
            =\sqrt{\frac{G}{4\pi}}\,q.
 \label{eq:geometric-charge}
\end{equation}
The Maxwell first integral and the independent Einstein and scalar
equations reduce to~\cite{Herdeiro,Fernandes}
\begin{align}
 V'&=-\frac{\mathcal Q}{r^2}
                    e^{-\delta+\alpha_{\rm H}\phi^2},
 \label{eq:background-V}\\
 \mathfrak m'&=\frac12r^2N\phi'^2
       +\frac{\mathcal Q^2}{2r^2}e^{\alpha_{\rm H}\phi^2},
 \label{eq:background-mass}\\
 \delta'&=-r\phi'^2,
 \label{eq:background-delta}\\
 \bigl(e^{-\delta}r^2N\phi'\bigr)'&=
    \frac{\alpha_{\rm H}\mathcal Q^2}{r^2}
           \phi e^{-\delta+\alpha_{\rm H}\phi^2}.
 \label{eq:background}
\end{align}
We solve Eqs.~\eqref{eq:background-mass}--\eqref{eq:background}
with the horizon and asymptotic conditions below, and then reconstruct
$V$ from Eq.~\eqref{eq:background-V}. The angular Einstein equation
follows from these equations through the contracted Bianchi identity.

Our reference BHs have $\phi_\infty=0$, for which $\mu(\infty)=1$.
The Maxwell first integral then gives
\begin{equation}
 V(r)=\frac{\mathcal Q}{r}+\ord{r^{-2}},\qquad
 A_t(r)=\frac{q_\infty}{r}+\ord{r^{-2}}.
 \label{eq:coulomb-tail}
\end{equation}
Here $q_\infty$ is the coefficient of the positive-sign canonical
Coulomb tail, not the canonical worldline charge $q$.
This convention agrees with Eqs.~(2.40)--(2.42) of Ref.~\cite{DeFelice}.
The corresponding charge conversions are
\begin{align}
q&=4\pi q_\infty,\qquad
 q^{\rm G}=\sqrt{4\pi}\,q_\infty,\nonumber\\
 \mathcal Q&=\sqrt{4\pi G}\,q_\infty.
\label{eq:charge-conversion}
\end{align}
We use the signed dimensionless electric charge-to-mass ratio
\begin{align}
e&=\frac{\mathcal Q}{M_{\rm BH}}
   =\frac{q^{\rm G}}{\sqrt G\,m}
   =\frac{q}{\sqrt{4\pi G}\,m}\nonumber\\
  &=4\sqrt2\pi\Mpl\frac{q_\infty}{m}.
\label{eq:e-convention}
\end{align}
The transformation $(\mathcal Q,V)\to(-\mathcal Q,-V)$ leaves the
metric and scalar profile unchanged. The scalar-charge magnitude thus depends on $|e|$,
while the signed $e$ determines the electric interaction in a binary.

The scalar-free RN solution has $\phi=\delta=0$,
$N=1-2M_{\rm BH}/r+\mathcal Q^2/r^2$, and
$\mathcal F^2=-2\mathcal Q^2/r^4$. Its linear scalar perturbations $\delta\phi$ obey
\begin{align}
\bigl(\Box_{\rm RN}-m_{\rm eff}^2\bigr)\delta\phi&=0,\nonumber\\
 m_{\rm eff}^2&=-\frac{\alpha_{\rm H}}2\mathcal F_{\rm RN}^2
             =\frac{\alpha_{\rm H}\mathcal Q^2}{r^4}.
\label{eq:RN-scalar-mass}
\end{align}
We evaluate $\Box_{\rm RN}$ and $\mathcal F_{\rm RN}^2$ on this
background. The constant background scalar and $\mu_{,\phi}(0)=0$
make the scalar decouple from metric and Maxwell perturbations at linear
order; its backreaction starts at quadratic order. For $\alpha_{\rm H}<0$,
the electric field gives a negative effective mass squared. The
scalarized branch bifurcates when the RN solution supports a static
scalar mode regular at the horizon and decaying at infinity. For the
fundamental spherical mode, this requires $\alpha_{\rm H}<-1/4$,
or $\beta_{\rm ESM}<-1/8$~\cite{Herdeiro,Fernandes}.
At each fixed coupling, we define $e_c>0$ as the critical value of
$|e|=|\mathcal Q|/M_{\rm BH}$ at which that static, nodeless mode
appears. We follow the nonlinear nodeless branch that bifurcates at
$|e|=e_c$.

To derive the scalar tail, we integrate Eq.~\eqref{eq:background}
from the horizon to a finite radius $r>r_H$. At a regular nonextremal
horizon, $\delta$ and $\phi'$ are finite and $N(r_H)=0$, so the
horizon boundary term vanishes. 
Therefore, we have
\begin{align}
&e^{-\delta(r)}r^2N(r)\phi'(r)\nonumber\\
&=\alpha_{\rm H}\mathcal Q^2\int_{r_H}^{r}
 \frac{\phi(r')e^{-\delta(r')+\alpha_{\rm H}\phi^2(r')}}
 {(r')^2}\dd r'.
\label{eq:scalar-radial-integral}
\end{align}
For a constant asymptotic scalar, the integral approaches a finite
limit. Since $N\to1$ and $\delta\to0$, this gives
$\phi'=\ord{r^{-2}}$ and hence
\begin{equation}
\phi(r)=\phi_\infty+\frac{Q_s}{r}+\ord{r^{-2}}.
\label{eq:scalar-tail-integral}
\end{equation}
We define the signed scalar charge by the asymptotic radial derivative,
\begin{equation}
 Q_s\equiv-\lim_{r\to\infty}r^2\phi'(r).
 \label{eq:scalar-charge-definition}
\end{equation}
This definition applies to any constant asymptotic value $\phi_\infty$.
For the reference solutions with $\phi_\infty=0$, it also equals
$\lim_{r\to\infty}r\phi(r)$, the coefficient of the $1/r$ tail in
Eq.~\eqref{eq:scalar-tail-integral}. Taking the limit $r\to\infty$ in
Eq.~\eqref{eq:scalar-radial-integral}, with $N\to1$ and
$\delta\to0$, gives
\begin{equation}
Q_s=-\alpha_{\rm H}\mathcal Q^2\int_{r_H}^{\infty}
\frac{\phi e^{-\delta+\alpha_{\rm H}\phi^2}}{r^2}\dd r.
\label{eq:identity}
\end{equation}
This identity relates the asymptotic scalar charge to its electromagnetic
source throughout the exterior; its integrand contains the nonlinear
solution. For the reference solutions with $\phi_\infty=0$ and
$\alpha_{\rm H}<0$, $Q_s$ has the sign of a nodeless scalar profile.
We label the reflected branches by $s=\pm1$, with
$s=+1$ for $\phi>0$, and define the positive charge ratio
\begin{align}
D_{\beta_{\rm ESM}}(|e|)&\equiv\frac{|Q_s|}{M_{\rm BH}},\nonumber\\
 Q_s&=sM_{\rm BH}D_{\beta_{\rm ESM}}(|e|).
\label{eq:scalar-ratio}
\end{align}
The subscript specifies the fixed microscopic coupling. We write $D(e)$
when that coupling is specified and $e>0$. In particular, $D_{-5}(e)$
denotes the reference curve for $\beta_{\rm ESM}=-5$, or
$\alpha_{\rm H}=-10$. Both reflected branches share this positive curve;
their signed charges are opposite.

\subsection{Boundary conditions, radial profiles, and charge curves}
\label{sec:isolated-numerics}

We construct the reference solutions by imposing a regular outer horizon
and asymptotic flatness with $\phi_\infty=0$. Since
$N=1-2\mathfrak m/r$, the horizon condition $N(r_H)=0$ fixes
$\mathfrak m(r_H)=r_H/2$. At a nonextremal outer horizon, $N$ has a simple zero and is positive
just outside, so $N'(r_H)>0$. 
Evaluating Eq.~\eqref{eq:background-mass}
at the horizon also gives
\begin{align}
\mathfrak m(r_H)&=\frac{r_H}{2},\nonumber\\
\Delta_H&\equiv r_H^2-\mathcal Q^2e^{\alpha_{\rm H}\phi_H^2}
=r_H^3N'(r_H)>0,
\label{eq:horizon-condition}
\end{align}
where $\phi_H=\phi(r_H)$. The quantity $\Delta_H$ measures the
nonextremality of the horizon: its surface gravity is
$\varkappa_H=e^{-\delta_H}\Delta_H/(2r_H^3)$, with
$\delta_H=\delta(r_H)$. Thus $\Delta_H>0$ selects a nondegenerate
outer horizon, whereas $\Delta_H=0$ would give vanishing surface gravity.

We initialize the integration using the regular horizon series
\begin{align}
 \mathfrak m(r)&=\frac{r_H}{2}
   +\frac{\mathcal Q^2e^{\alpha_{\rm H}\phi_H^2}}{2r_H^2}
         (r-r_H)+\ord{(r-r_H)^2},
 \label{eq:horizon-mass}\\
 \phi(r)&=\phi_H+\phi_1(r-r_H)+\ord{(r-r_H)^2},
 \label{eq:horizon-scalar}\\
 \delta(r)&=\delta_H-r_H\phi_1^2(r-r_H)+\ord{(r-r_H)^2},
 \label{eq:horizon-delta}\\
 \phi_1&=\frac{\alpha_{\rm H}\phi_H\mathcal Q^2
                      e^{\alpha_{\rm H}\phi_H^2}}{r_H\Delta_H}.
 \label{eq:horizon}
\end{align}
Regularity of the scalar equation at the horizon fixes
$\phi_1=\phi'(r_H)$ as given in Eq.~\eqref{eq:horizon}.

To specify the asymptotic behavior, we allow a constant scalar value
$\phi_\infty$, as required for the response calculation in
Sec.~\ref{sec:response-completion}. The fields have the following
expansions as $r\to\infty$:
\begin{align}
 \mathfrak m(r)&=M_{\rm BH}
   -\frac{\mathcal Q^2e^{\alpha_{\rm H}\phi_\infty^2}
                    +Q_s^2}{2r}+\ord{r^{-2}},
 \label{eq:asymptotic-mass}\\
 \phi(r)&=\phi_\infty+\frac{Q_s}{r}+\ord{r^{-2}},
 \label{eq:asymptotic-scalar}\\
 \delta(r)&=\frac{Q_s^2}{2r^2}+\ord{r^{-3}},
 \label{eq:asymptotic-delta}\\
 V(r)&=\frac{\mathcal Qe^{\alpha_{\rm H}\phi_\infty^2}}{r}
                    +\ord{r^{-2}}.
 \label{eq:asymptotic-potential}
\end{align}
Here $Q_s$ is the signed scalar charge defined in
Eq.~\eqref{eq:scalar-charge-definition}. The scalar expansion
equivalently gives
$Q_s=\lim_{r\to\infty}r[\phi(r)-\phi_\infty]$.
For the reference solutions with $\phi_\infty=0$, we have
$Q_s=sM_{\rm BH}D_{\beta_{\rm ESM}}(|e|)$.
When $\phi_\infty$ is varied at fixed Maxwell flux $\mathcal Q$,
the Coulomb coefficient changes through the factor
$e^{\alpha_{\rm H}\phi_\infty^2}=\mu_\infty^{-1}$ in
Eq.~\eqref{eq:asymptotic-potential}. More generally,
$A_t=q/(4\pi\mu_\infty r)+\ord{r^{-2}}$ and
$q_\infty=q/(4\pi\mu_\infty)$.
Thus fixed $q$, $q^{\rm G}$, or $\mathcal Q$ means the same
fixed conserved charge, whereas fixed $q_\infty$ does not.

\begin{figure*}[t]
\centering
\includegraphics[width=0.98\textwidth]{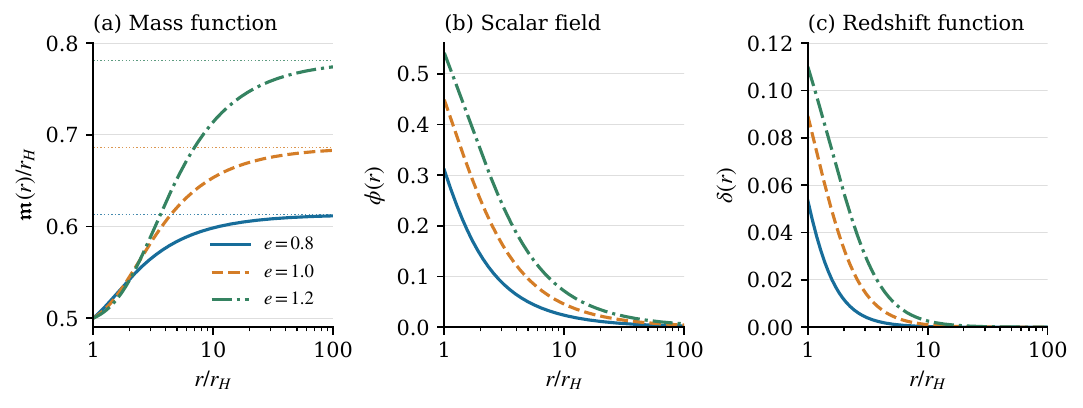}
\caption{Radial structure of the positive nodeless scalarized branch
for $\beta_{\rm ESM}=-5$, $\phi_\infty=0$, and electric ratios
$e=0.8,1.0,1.2$. We plot the geometrical mass function
$\mathfrak m(r)/r_H$, scalar field $\phi(r)$, and redshift function
$\delta(r)$ against the areal radius in horizon units. Each solution
has $\mathfrak m(r_H)=r_H/2$, a regular nonextremal horizon, and
$\delta(\infty)=0$. The horizontal dotted lines in the left panel
indicate the corresponding ADM masses $M_{\rm BH}/r_H$.
The scalar and redshift functions approach zero with $r^{-1}$ and
$r^{-2}$ tails, respectively.}
\label{fig:radial-profiles}
\end{figure*}

\begin{table*}[t]
\centering
\caption{Positive scalar-charge ratios $D=|Q_s|/M_{\rm BH}$ for
nodeless scalarized BHs with $\phi_\infty=0$. We determine the
bifurcation ratio $e_c$ independently from the fundamental linear scalar
mode on the RN background. The arguments of $D$ are positive electric
ratios $e=\mathcal Q/M_{\rm BH}$.}
\label{tab:charges}
\begin{tabular*}{0.82\textwidth}{@{\extracolsep{\fill}}|r|r|r|r|r|r|}
\hline
$\beta_{\rm ESM}$&$e_c$&$D(0.9)$&$D(1.0)$&$D(1.1)$&$D(1.2)$\\
\hline
$-2.5$&0.805021&0.322083&0.488057&0.631288&0.764653\\
$-5$&0.648896&0.499726&0.624236&0.743414&0.859476\\
$-10$&0.494696&0.618136&0.728598&0.837360&0.945008\\
\hline
\end{tabular*}
\end{table*}

\begin{figure*}[t]
\centering
\includegraphics[width=0.98\textwidth]{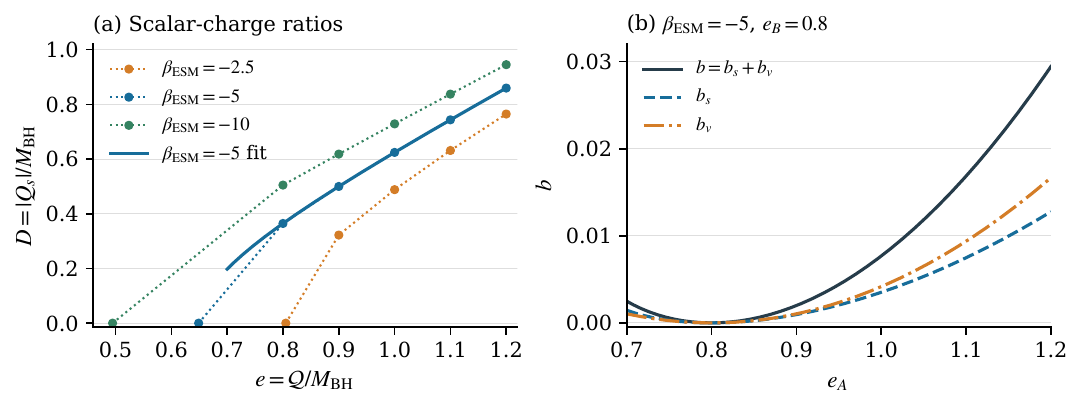}
\caption{From isolated scalar charges to binary dipole radiation.
Left: positive ratios $D=|Q_s|/M_{\rm BH}$ at $\phi_\infty=0$,
obtained from the asymptotic data of radial solutions such as those in
Fig.~\ref{fig:radial-profiles}. Points show numerical solutions; dotted segments connect neighboring
points. The solid curve is the fit~\eqref{eq:fit}
for $\beta_{\rm ESM}=-5$. 
Right: scalar and electric contributions $b_s$ and $b_v$ to the total
dipole strength $b=b_s+b_v$, in units of the leading tensor quadrupole
coefficient, as functions of the signed charge-to-mass ratio $e_A$ for
$\beta_{\rm ESM}=-5$, $e_B=0.8$, and both BHs on the positive scalar branch ($s_A=s_B=+1$). 
The matching in
Sec.~\ref{sec:response-completion} gives
Eqs.~\eqref{eq:dipole-scalar-matching} and
\eqref{eq:dipole-vector-matching}. Both leading dipole coefficients vanish at $e_A=e_B$
for this same-branch pair.
}
\label{fig:charges}
\end{figure*}

We construct the numerical solutions by integrating from just outside
the horizon, using Eqs.~\eqref{eq:horizon-mass}--\eqref{eq:horizon}
to initialize the fields. The scale invariance of the background
equations allows us to set $r_H=1$ in the numerical integration.
We use the dimensionless radius $\xi=r_H/r$, with the horizon at
$\xi=1$ and spatial infinity at $\xi=0$. For each positive $\phi_H$,
we determine $\mathcal Q>0$ by imposing $\phi_\infty=0$.
We independently check that $\phi(r)>0$ and $N(r)>0$ at every
finite radius $r>r_H$, thereby selecting the positive nodeless branch.
We extract $M_{\rm BH}$ and $Q_s$ at $\xi=0$.
We reconstruct $V$ by integrating Eq.~\eqref{eq:background-V}
with $V(\infty)=0$. The horizon potential is finite, and a constant
shift to the gauge $V(r_H)=0$ leaves the field strength unchanged.
Varying $\phi_H$ generates the reference charge curve.
The reflected scalar branch is obtained by
$(\phi,Q_s)\to(-\phi,-Q_s)$, and negative electric charges by
$(\mathcal Q,V)\to(-\mathcal Q,-V)$.

Figure~\ref{fig:radial-profiles} shows positive nodeless solutions
for $\beta_{\rm ESM}=-5$ and $e=0.8,1.0,1.2$.
The mass function increases from $\mathfrak m(r_H)=r_H/2$
toward $M_{\rm BH}$, while the scalar field decreases monotonically
toward zero with a $Q_s/r$ tail. The redshift function $\delta$
also decreases toward zero, with an $r^{-2}$ tail.
These behaviors follow from
Eqs.~\eqref{eq:background-mass}--\eqref{eq:background}
and the asymptotic expansions above.
For the $e=1$ solution, we obtain $\phi_H=0.4487044$,
$\delta_H=0.0892671$, $M_{\rm BH}/r_H=0.6864754$, and
$Q_s/r_H=0.4285225$.
We check the asymptotic charge by independently evaluating
Eq.~\eqref{eq:identity}. Further numerical checks are described
in Appendix~\ref{app:numerical}.

For each radial solution, the asymptotic mass and charges define
the dimensionless ratios
$(e,D)=(\mathcal Q/M_{\rm BH},|Q_s|/M_{\rm BH})$.
Varying $\phi_H$ at fixed microscopic coupling traces out
the charge curves shown in the left panel of
Fig.~\ref{fig:charges}, with representative values listed in
Table~\ref{tab:charges}. Each curve begins at the RN bifurcation
point $(|e|,D)=(e_c,0)$, from which a scalarized branch with
nonzero scalar charge emerges. The displayed scalarized branches
extend into the region $|e|>1$, beyond the extremality bound
for scalar-free RN BHs. A binary of these objects admits a Newtonian
circular orbit when the net force is attractive, as expressed by
Eq.~\eqref{eq:bound}.

For $\beta_{\rm ESM}=-5$ and $e>0$, we approximate the numerical
charge curve by
\begin{align}
D_{-5}(e)\simeq{}&\sqrt{y_{\rm fit}}\bigl(0.839687+0.682418y_{\rm fit}\nonumber\\
 &-0.241609y_{\rm fit}^2+0.092258y_{\rm fit}^3\bigr),
\label{eq:fit}
\end{align}
where
\begin{equation}
 y_{\rm fit}=e-0.6488958.
 \label{eq:fit-variable}
\end{equation}
The value $0.6488958$ is the numerical estimate of the bifurcation
charge $e_c$ for this coupling. The square-root prefactor makes
the fitted scalar charge vanish at this point. At 26 independently
computed test points in the interval $0.70\leq e\leq1.20$,
the maximum sampled relative error is $6.64\times10^{-5}$.
We use this fit only within the tested interval and extend it
to negative electric charges by replacing $e$ with $|e|$.

The right panel of Fig.~\ref{fig:charges} shows how the scalar
and electric charge-to-mass ratios determine the leading scalar
and Maxwell dipole contributions. In
Sec.~\ref{sec:response-completion}, we derive the relation between
these charge ratios and the effective worldline couplings.

\subsection{Scalar response and matching to the binary effective action}
\label{sec:response-completion}

The scalar charge of an isolated BH determines the linear coupling of
its effective mass to an external scalar field. The 1PN dynamics also
requires the derivative of this coupling. We determine both quantities
by matching the point-particle action~\eqref{eq:point-particle} to a
local family of stationary BH solutions.
In the overlap region between the horizon scale and the binary
separation, the regular scalar field produced by the companion is
approximately constant. Its value is represented by the boundary value
$\phi_\infty$ of an auxiliary isolated solution. This matching parameter
can vary even though the scalar field of the complete binary tends to
zero at spatial infinity.

The conservative, adiabatic response is defined at fixed electric flux
$\mathcal Q_I$ and horizon area $A_{H,I}$, or equivalently at fixed
electric charge and horizon entropy $A_{H,I}/(4G)$.
The microscopic coupling $\beta_{\rm ESM}$ is held fixed, and the
solutions are continued locally on the chosen scalar branch.
In particular, varying $\phi_\infty$ changes the boundary condition of
the same function $e^{-\alpha_{\rm H}\phi^2}$; it does not translate
its argument or keep its asymptotic value artificially equal to unity.
The conserved flux, rather than the scalar-dependent Coulomb coefficient
in Eq.~\eqref{eq:asymptotic-potential}, is held fixed.

We expand the mass function of body $I$ in the regular external
perturbation $\chi=\phi-\phi_\infty$ of the scalar field $\phi$:
\begin{align}
\frac{m_I(\phi_\infty+\chi)}{m_I}
 ={}&1+\ah_I\chi
 +\frac12(\ah_I^2+\bh_I)\chi^2\nonumber\\
 &+\frac16(\ah_I^3+3\ah_I\bh_I+c_I)\chi^3
 +\ord{\chi^4},
\label{eq:mass-expansion}
\end{align}
where $m_I=m_I(\phi_\infty)$ and
\begin{align}
 \ah_I&=\left.
 \frac{\partial\ln m_I}{\partial\phi_\infty}
 \right|_{\mathcal Q_I,A_{H,I}},
 \label{eq:alphahat-definition}\\
 \bh_I&=\left.
 \frac{\partial\ah_I}{\partial\phi_\infty}
 \right|_{\mathcal Q_I,A_{H,I}},
 \label{eq:betahat-definition}\\
 c_I&=\left.
 \frac{\partial\bh_I}{\partial\phi_\infty}
 \right|_{\mathcal Q_I,A_{H,I}}.
 \label{eq:third-response-definition}
\end{align}
Thus $m_{I,\phi_\infty\phi_\infty}/m_I=\ah_I^2+\bh_I$, and the
cubic coefficient follows from the same local family.
Appendix~\ref{app:numerical} evaluates it for the reference BH
with $\beta_{\rm ESM}=-5$ and $e=0.8$.
The derivatives are taken before setting $\phi_\infty=0$, which is
the matching vacuum used for all binary coefficients below.
In the conventions of Ref.~\cite{DeFelice},
$\ah_I=\sqrt2\alpha_I$ and $\bh_I=2\beta_I$.
Neither sensitivity is the microscopic parameter $\beta_{\rm ESM}$.

For the scalar normalization in Eq.~\eqref{eq:geometric-action}, the
first law for a nonrotating BH is~\cite{Gibbons:1996af,Julie:2017rpw}
\begin{equation}
 \dd M_{\rm BH}=\frac{\varkappa_H}{8\pi}\dd A_H
 +\Phi_H\dd\mathcal Q-Q_s\dd\phi_\infty,
 \label{eq:scalar-first-law}
\end{equation}
where $M_{\rm BH}=Gm$, $\varkappa_H$ is the horizon surface gravity,
and $\Phi_H=V(r_H)-V(\infty)$ is the horizon electric potential.
This sign follows from the negative worldline coupling:
for RN, $V=\mathcal Q/r$ and $\Phi_H=\mathcal Q/r_H$,
which equals $(\partial M_{\rm BH}/\partial\mathcal Q)_{r_H}$
for $M_{\rm BH}=(r_H^2+\mathcal Q^2)/(2r_H)$.
The scalar work term has the sign fixed by
$\phi=\phi_\infty+Q_s/r+\ord{r^{-2}}$.
At fixed area and electric flux, Eq.~\eqref{eq:scalar-first-law} gives
\begin{equation}
 \left.\frac{\partial M_{\rm BH}}{\partial\phi_\infty}
 \right|_{\mathcal Q,A_H}=-Q_s.
 \label{eq:fixed-area-first-law}
\end{equation}
Consequently, the linear worldline coupling is
\begin{equation}
 \ah_I=-\frac{Q_{s,I}}{M_{{\rm BH},I}}
 =-s_ID_{\beta_{\rm ESM}}(|e_I|),
 \label{eq:scalar-map}
\end{equation}
with the last equality evaluated at $\phi_\infty=0$.
An independent sign check follows from the leading point-particle
scalar equation. Its static solution is
$\chi_{\rm self}=-Gm_I\ah_I/r_I+\ord{r_I^{-2}}$,
which must reproduce the isolated tail $Q_{s,I}/r_I$.
Here $r_I$ is the distance from body $I$ in the overlap region;
this self-field is excluded from the regular field in the mass function.

For a single reference BH, we omit the body label $I$ from
$\ah_I,\bh_I$. Differentiating the first equality of
Eq.~\eqref{eq:scalar-map} at fixed charge and area yields
\begin{equation}
 \bh=-\frac{1}{M_{\rm BH}}
 \left.\frac{\partial Q_s}{\partial\phi_\infty}
 \right|_{\mathcal Q,A_H}-\ah^2.
 \label{eq:scalar-susceptibility}
\end{equation}
The second term comes from differentiating the mass in the denominator.
The reference curve $D(|e|)$ therefore fixes $\ah$ but cannot, by
itself, determine $\bh$: this curve lies at $\phi_\infty=0$, whereas
the required derivative varies $\phi_\infty$ at fixed $\mathcal Q$
and $r_H$. In particular, differentiating the fit~\eqref{eq:fit}
with respect to $e$ does not give the required susceptibility.

For each reference BH, we construct neighboring solutions by varying
$\phi_H$ at fixed $\mathcal Q$, $r_H$, and $\beta_{\rm ESM}$,
without retuning their asymptotic scalar to zero. The resulting functions
$M_{\rm BH}(\phi_H)$, $Q_s(\phi_H)$, and
$\phi_\infty(\phi_H)$ give
\begin{equation}
 \bh=\left.
 \frac{\dd(-Q_s/M_{\rm BH})/\dd\phi_H}
 {\dd\phi_\infty/\dd\phi_H}
 \right|_{\mathcal Q,r_H}.
 \label{eq:response-numerical}
\end{equation}
This expression assumes a smooth local family with
$\dd\phi_\infty/\dd\phi_H\ne0$; it need not remain regular at a
bifurcation or turning point. We verify the fixed-area first law using
the same neighboring solutions, as described in
Appendix~\ref{app:numerical}.
Table~\ref{tab:scalar-response} gives the sensitivities on the positive
nodeless branch. For the mass functions $m_+$ and $m_-$ on the positive and negative
scalar branches, reflection symmetry gives
$m_-(\phi_\infty)=m_+(-\phi_\infty)$ at fixed charge and area. Hence the negative branch has the opposite $\ah$
and the same $\bh$ at $\phi_\infty=0$.

\begin{table}[t]
\centering
\caption{Worldline sensitivities at $\phi_\infty=0$ on the positive
nodeless branch for $\beta_{\rm ESM}=-5$.
The linear coupling follows from $\ah=-Q_s/M_{\rm BH}$;
$\bh$ is obtained by varying the asymptotic scalar at fixed
conserved electric charge and horizon area.}
\label{tab:scalar-response}
\begin{tabular}{|r|r|r|}
\hline
$e$&$\ah$&$\bh$\\
\hline
0.8&$-0.364473$&$-2.203421$\\
0.9&$-0.499726$&$-1.827541$\\
1.0&$-0.624236$&$-1.757351$\\
1.1&$-0.743414$&$-1.805118$\\
1.2&$-0.859476$&$-1.919293$\\
\hline
\end{tabular}
\end{table}

The matched scalar and electric charge-to-mass ratios determine
two dimensionless measures of dipole emission. We normalize the
scalar and electric dipole powers to the leading tensor quadrupole
power. Their respective multipole factors, $1/3$ and $2/3$,
divided by the tensor factor $32/5$, give
\begin{align}
 b_s&=\frac5{96}(\ah_A-\ah_B)^2
 =\frac5{96}(s_AD_A-s_BD_B)^2,
 \label{eq:dipole-scalar-matching}\\
 b_v&=\frac5{48}(e_A-e_B)^2,
 \label{eq:dipole-vector-matching}
\end{align}
where $D_I=D_{\beta_{\rm ESM}}(|e_I|)$. The total dipole strength is
\begin{equation}
 b=b_s+b_v.
 \label{eq:total-dipole-strength}
\end{equation}
Dipole radiation contains two fewer powers of the relative orbital
speed than tensor quadrupole radiation. The dimensionless frequency parameter
$x=(G_{\rm eff}M\Omega)^{2/3}$ uses the effective Newton constant
$G_{\rm eff}$, total binary mass $M$, and orbital angular frequency
$\Omega$ [Eqs.~\eqref{eq:CK} and~\eqref{eq:circular-frequency-x}].
It equals the squared relative speed at Newtonian order, so the leading
power ratio is $b/x$
[Sec.~\ref{sec:circular-flux}].
The right panel of Fig.~\ref{fig:charges} evaluates these dipole
coefficients using $D_A=D_{-5}(e_A)$ and $D_B=D_{-5}(0.8)$ from
Eq.~\eqref{eq:fit}.
For the same-branch pair with $e_B=0.8$, both leading dipole coefficients vanish at
$e_A=0.8$. Equal signed electric ratios on opposite scalar branches
instead give $b_v=0$ and $b_s=5D_A^2/24$.
The same matched charges determine the Newtonian binding condition
in Eq.~\eqref{eq:bound}, while $\bh_I$ enters the 1PN potential term proportional to the inverse square of the
binary separation [Eqs.~\eqref{eq:CK} and~\eqref{eq:Lrelative}].
Although the even gauge kinetic function has no linear scalar--Maxwell
vertex at $\phi=0$, the binary dynamics already depends on
$\beta_{\rm ESM}$ through these matched sensitivities.

\section{Binary setup and conservative dynamics}
\label{sec:conservative}
We consider two nonspinning BHs with matched masses $m_I$, conserved
electric charges $q_I$, and responses $\ah_I,\bh_I$ at
$\phi_\infty=0$. We hold these reference parameters fixed along the
inspiral. The mass function $m_I(\phi)$ describes the response to the
companion's regular scalar perturbation $\chi$, which we take to be
small enough for the expansion~\eqref{eq:mass-expansion} to apply.
We use harmonic coordinates with $r_{H,I}\ll r\ll\lambda_{\rm rad}$,
where $r_{H,I}$ is the areal radius of the outer horizon of body $I$,
$r$ the binary separation, and $\lambda_{\rm rad}$ the radiation
wavelength. We describe the slow inspiral by a sequence of conservative
circular orbits. The separation and angular frequency $\Omega$ are
constant over one orbit to the accuracy used for the source moments.
Their secular evolution enters through energy balance in
Sec.~\ref{sec:fourier-waveform}.

\subsection{Relative Lagrangian and Hamiltonian}
We define the total mass, reduced mass, mass fractions, symmetric mass
ratio, and signed mass difference by
\begingroup
\belowdisplayskip=4pt
\belowdisplayshortskip=4pt
\begin{align}
M&=m_A+m_B,\quad X_I=\frac{m_I}{M},\quad \Delta_m=X_A-X_B,\nonumber\\
 \mu_r&=\frac{m_Am_B}{M},\quad \nu=X_AX_B=\frac{\mu_r}{M},\quad
 0<\nu\leq\frac14.
\label{eq:symmetric-mass-ratio}
\end{align}
\endgroup
In harmonic coordinates, we denote the position vector of black hole $I$
($I=A,B$) by $\bm x_I(t)$ and its velocity by $\bm v_I=\dd\bm x_I/\dd t$. The relative variables are $\bm r=\bm x_A-\bm x_B$,
$\bm v=\dot{\bm r}$, $r=|\bm r|$, $\bm n=\bm r/r$, and
$\dot r=\bm n\cdot\bm v$. The orbital azimuth is $\Phi$, with
$v^2=\bm v\cdot\bm v=\dot r^2+r^2\dot\Phi^2$ for planar motion.
The dimensionless force coefficient $g$ fixes $G_{\rm eff}$ and
the Kepler parameter $\kappa$. Including the 1PN interaction
coefficients $\cC$ and $\cK$, we have
\begingroup
\predisplaypenalty=0
\begin{align}
g&=1+\ah_A\ah_B-e_Ae_B,\quad G_{\rm eff}=Gg,\nonumber\\
 \kappa&=GMg,\qquad \cC=3-\ah_A\ah_B+\nu g,\nonumber\\
 \cK&=(1+\ah_A\ah_B)^2
       +X_A\ah_A^2\bh_B+X_B\ah_B^2\bh_A\nonumber\\
 &\quad+X_Ae_A^2+X_Be_B^2-2e_Ae_B.
\label{eq:CK}
\end{align}
\endgroup
In this expression the signed dimensionless electric charge-to-mass ratio is
\begin{equation}
 e_I=\frac{q_I}{\sqrt{4\pi G}\,m_I},\qquad I=A,B.
 \label{eq:electric-charge-to-mass-ratio}
\end{equation}
Positive
$\ah_A\ah_B$ produces scalar attraction, while positive $e_Ae_B$
produces electric repulsion. The coefficient $\cK$ includes the
fixed-charge, fixed-area second mass responses.

For $\mu(0)=1$ and $\mu_{,\phi}(0)=0$, the 1PN conservative dependence
on the coupling is encoded in the matched responses. The first direct
bulk vertex, $\chi^2F^2$, enters at 2PN. A nonzero $\mu_{,\phi}(0)$
would instead require additional 1PN terms~\cite{Khalil}.
The metric-dependent Maxwell interactions remain present in either case.
We retain the radial velocity while varying the action and forming
the canonical momentum. We then evaluate the energy at $\dot r=0$.

Eliminating the near-zone fields gives the Fokker action derived in
Appendix~\ref{app:unreduced}. After dropping the constant rest-mass
terms, we write the Lagrangian for the conservative relative motion
of the two BHs in the center-of-mass frame as
$L(\bm r,\bm v)=L_N+L_{1\rm PN}$ through 1PN order, where
\begin{align}
 \frac{L_N}{\mu_r}&=\frac{v^2}{2}+\frac{\kappa}{r},\\
 \frac{L_{1\rm PN}}{\mu_r}
 &=\frac{1-3\nu}{8}v^4
 +\frac{GM}{2r}(\cC v^2+\nu g\dot r^2)
 -\frac{G^2M^2\cK}{2r^2}.
 \label{eq:Lrelative}
\end{align}
The Newtonian center-of-mass positions are $\bm x_A=X_B\bm r$ and
$\bm x_B=-X_A\bm r$, with the analogous velocity relations. They
suffice in the explicit 1PN terms:
the common 1PN displacement has zero linear contribution to the
Newtonian kinetic energy because the total Newtonian momentum vanishes.

The canonical momentum $\bm p=\partial L/\partial\bm v$ is
\begin{equation}
 \bm p=\mu_r\left\{\bm v+\frac{1-3\nu}{2}v^2\bm v
 +\frac{GM}{r}(\cC\bm v+\nu g\dot r\bm n)\right\}.
 \label{eq:canonical-momentum}
\end{equation}
We write $p=|\bm p|$ and $p_r=\bm n\cdot\bm p$.
The Hamiltonian for the relative motion is the Legendre transform
$H(\bm r,\bm p)=\bm p\cdot\bm v-L(\bm r,\bm v)$.
Through 1PN order, $H=H_N+H_{1\rm PN}$, with
\begin{align}
 H_N&=\frac{p^2}{2\mu_r}-\frac{\kappa\mu_r}{r},
 \label{eq:HNewtonian}\\
 H_{1\rm PN}&=-\frac{1-3\nu}{8\mu_r^3}p^4
 -\frac{GM}{2\mu_r r}(\cC p^2+\nu g p_r^2)
 \nonumber\\
 &\quad+\frac{G^2M^2\mu_r\cK}{2r^2}.
 \label{eq:Hrelative}
\end{align}
Here $H_{1\rm PN}=-L_{1\rm PN}(\bm v=\bm p/\mu_r)$. The conserved
orbital angular momentum $\bm L_{\rm orb}=\bm r\times\bm p$ has
magnitude $L_{\rm orb}$ and fixes the orientation of the binary.
We denote the conserved orbital energy by $E=H$. In velocity variables,
it takes the form
\begin{align}
 \frac{E(r,\bm v)}{\mu_r}={}&\frac{v^2}{2}-\frac\kappa r
 +\frac{3(1-3\nu)}8v^4\nonumber\\
 &+\frac{GM}{2r}(\cC v^2+\nu g\dot r^2)
 +\frac{G^2M^2\cK}{2r^2}.
 \label{eq:energy-velocity}
\end{align}
On a conservative circular orbit $p_r=\dot r=0$.
Every 1PN term carries $c^{-2}$ when the speed of light is restored.

\subsection{Binding energy as a function of orbital frequency}
At Newtonian order the relative acceleration $\bm a=\ddot{\bm r}$
reduces to $\bm a_N=-\kappa\bm n/r^2$. The force is attractive
when
\begin{equation}
 g=1+s_As_BD_AD_B-e_Ae_B>0.
 \label{eq:bound}
\end{equation}
Here $s_I,D_I$ are the branch sign and scalar charge ratio
[Eqs.~\eqref{eq:scalar-ratio} and~\eqref{eq:scalar-map}]. A scalarized BH may
have $|e_I|>1$ even in an attractive pair. Near $g=0$, the PN
corrections must remain small.

With $\Omega=\dot\Phi=\dd\Phi/\dd t$ for orbital azimuth $\Phi$ and
source coordinate time $t$, the invariant frequency parameter $x$ and
harmonic-coordinate separation parameter $\gamma$ are
\begin{equation}
 x=(\kappa\Omega)^{2/3},\qquad \gamma=\frac{\kappa}{r}.
 \label{eq:circular-frequency-x}
\end{equation}
At leading order, the scalar and electric dipoles together radiate
$b/x$ times the tensor quadrupole power, with $b$ given by
Eq.~\eqref{eq:total-dipole-strength}.
Radial stationarity, $(\partial L/\partial r)_{\dot r=0,\,\dot\Phi=\Omega}=0$,
gives $\Omega^2r^3=\kappa$ at leading order. Through 1PN we obtain
the radius conversion $\gamma(x)$ and binding energy $E(x)=H$, with
relative 1PN coefficients $f_\gamma$ and $\varepsilon_1$, respectively,
\begin{align}
\gamma&=x(1+f_\gamma x)+\ord{x^3},\nonumber\\
 f_\gamma&=\frac{1-3\nu}{6}+\frac{\cC}{6g}
                              +\frac{\cK}{3g^2},\nonumber\\
 E(x)&=-\frac{\mu_r x}{2}(1+\varepsilon_1x)+\ord{\mu_r x^3},\nonumber\\
 \varepsilon_1&=-\frac{1-3\nu}{12}-\frac{\cC}{3g}
                              +\frac{\cK}{3g^2}.
\label{eq:energy}
\end{align}
The separation $r$ and $\gamma$ depend on the harmonic coordinates,
whereas $E(x)$ uses the asymptotically normalized frequency. In GR,
$g=\cK=1$, $\cC=3+\nu$, and $\varepsilon_1=-3/4-\nu/12$.
For a QD waveform with nonzero leading dipoles, we also require
the relative 2PN coefficients $\varepsilon_2$ in the energy and
$h_\gamma$ in the radius conversion,
\begin{align}
E(x)&=-\frac{\mu_r x}{2}(1+\varepsilon_1x+\varepsilon_2x^2)+\ord{\mu_r x^4},\nonumber\\
 \gamma&=x(1+f_\gamma x+h_\gamma x^2)+\ord{x^4}.
\label{eq:circular-2pn-preparation}
\end{align}
Appendix~\ref{app:conservative-2pn} derives $\varepsilon_2$
[Eq.~\eqref{eq:complete-energy}] and $h_\gamma$
[Eq.~\eqref{eq:complete-radius-conversion}] from the two-body action.
Dipole radiation starts one PN order below tensor quadrupole radiation.
In the QD expansion, its $b/x$ factor multiplies 2PN corrections to
the binding energy and source moments, producing terms of order $bx$
in the Fourier waveform and displacement memory at relative 1PN order.

\section{Radiation and inspiral waveforms}
\label{sec:circular-radiation}

We count PN orders relative to the leading term in each sector.
Dipole power starts at $x^4$ and quadrupole power at $x^5$.
Retaining flux terms through $x^5$ therefore includes the 1PN
corrections to the dipoles and the leading quadrupoles.
The 1PN correction to the tensor luminosity first enters at $x^6$.
For the instantaneous tensor strain, relative 1PN denotes terms
through $v^2h_N$, where the Newtonian quadrupole amplitude $h_N$
is of order $G\mu_r v^2/D_L$ at luminosity distance $D_L$. For the QD Fourier waveform, we
also expand in the strength of the additional radiation. Products
with its leading dipole factor $b/x$ promote higher source orders,
as specified in Sec.~\ref{sec:fourier-waveform}.

The motion of Sec.~\ref{sec:conservative} fixes the radiative sources
and the oscillatory tensor amplitudes through relative 1PN.
Tensor, scalar, and Maxwell fluxes determine the inspiral rate and
Fourier phase. We use asymptotically flat source-frame masses,
distances, and frequencies, fixed matched body parameters, and
adiabatic evolution. The first four subsections derive the instantaneous
strain and luminosities. Section~\ref{sec:fourier-waveform} combines
them with the higher-order sources needed for the Fourier waveform.
Section~\ref{sec:leading-memory} uses the angular distribution of
the same radiation to calculate null memory.

\subsection{From far-zone propagation to the time-domain waveform}
\label{sec:tensor-waveform}
We place the observer at $\bm X=D_L\bm N$, where $\bm N$ is a
unit propagation vector. In the asymptotically flat setting $D_L$ is the wave-zone radius, and
$D_L\gg\lambda_{\rm rad}\gg r$.
With Minkowski metric $\eta_{\mu\nu}$, the harmonic relaxed field is
$H^{\mu\nu}=\eta^{\mu\nu}-\sqrt{-g_{\rm M}}g^{\mu\nu}$ and satisfies
\begin{equation}
 \Box H^{\mu\nu}=-16\pi G\tau^{\mu\nu},\qquad
 \partial_\mu\tau^{\mu\nu}=0,\quad
 \Box=-\partial_t^2+\nabla^2.
 \label{eq:tensor-wave-equation}
\end{equation}
The effective source $\tau^{\mu\nu}$ contains particle, scalar,
Maxwell, and gravitational stresses; the particle stress alone is
not conserved~\cite{Blanchet:2013haa}. At leading radiative order
$H^{\mu\nu}$ equals the trace-reversed metric perturbation
$\bar h^{\mu\nu}$, where $g_{\mu\nu}=\eta_{\mu\nu}+h_{\mu\nu}$,
$\bar h_{\mu\nu}=h_{\mu\nu}-\eta_{\mu\nu}h/2$, and
$h=\eta^{\mu\nu}h_{\mu\nu}$.
The no-incoming-radiation solution is represented by
\begin{equation}
 H^{\mu\nu}(t,\bm X)=4G\int
 \frac{\tau^{\mu\nu}(t-|\bm X-\bm y|,\bm y)}
 {|\bm X-\bm y|}\dd^3y.
 \label{eq:tensor-retarded-solution}
\end{equation}
For noncompact field stresses, its PN expansion uses finite-part
matching to the exterior solution. The radiative moments and mass
tails below implement this matching. The common retarded time is
$t_{\rm ret}=t-D_L$, and $\bm y$ is a source integration coordinate.

Angle brackets on spatial indices denote the symmetric trace-free
(STF) projection. We symmetrize the enclosed indices with unit weight
and subtract all traces using the Kronecker delta $\delta_{ij}$.
For a spatial multi-index $L=i_1\cdots i_\ell$, we write
$y_{\langle L\rangle}\equiv y_{\langle i_1}\cdots y_{i_\ell\rangle}$
for the STF product of $\ell$ components of $\bm y$.
Evaluating this product at the position $\bm x_I$ of body $I$ and
raising its indices with $\delta^{ij}$ gives
$x_I^{\langle L\rangle}\equiv x_I^{\langle i_1}\cdots x_I^{i_\ell\rangle}$.
With $\bm y^2=y_a y_a$, the rank-two and rank-three products are
\begin{equation}
\begin{aligned}
y_{\langle i}y_{j\rangle}
 &=y_i y_j-\frac{\bm y^2}{3}\delta_{ij},\\
y_{\langle i}y_j y_{k\rangle}
 &=y_i y_j y_k-\frac{\bm y^2}{5}
   (\delta_{ij}y_k+\delta_{ik}y_j+\delta_{jk}y_i).
\end{aligned}
\label{eq:stf-cartesian-products}
\end{equation}
Setting $\bm y=\bm r$ in the first line gives the STF tensor
$S_{ij}=r_{\langle i}r_{j\rangle}$, which we use below in
Eq.~\eqref{eq:channel-quadrupole-moments} to express the scalar
and electric quadrupoles.
For $\bm y=\bm x_I$ in the center-of-mass frame, the second line gives
$x_I^{\langle i}x_I^j x_I^{k\rangle}$.
The weighted sums of this tensor over the two bodies define the scalar
and electric octupoles just before Eq.~\eqref{eq:circular-extra-field-fluxes-x6}.
Their binary reductions appear in Eqs.~\eqref{eq:leading-scalar-octupole}
and~\eqref{eq:leading-electric-octupole}, respectively.

We use the superscript $\mathrm N$ for Newtonian order.
With $\delta^{(3)}$ denoting the spatial Dirac delta, the density is
$\rho=\sum_I m_I\delta^{(3)}(\bm y-\bm x_I)$ and
$I_{ij}^{\rm N}=\int\rho y_{\langle i}y_{j\rangle}\dd^3y
=\mu_r r_{\langle i}r_{j\rangle}$.
At Newtonian radiative order, source conservation gives
$\int\tau_{ij}\dd^3y=\ddot{\mathcal I}_{ij}^{\rm N}/2$, with
$\mathcal I_{ij}^{\rm N}=\int\rho y_i y_j\dd^3y$.
For the transverse and transverse-traceless (TT) projectors,
\begin{equation}
 P_{ij}=\delta_{ij}-N_iN_j,\qquad
 \Pi_{ijab}=P_{i(a}P_{b)j}-\frac12P_{ij}P_{ab},
 \label{eq:tensor-tt-projector}
\end{equation}
we obtain
\begin{equation}
 h_{ij}^{\rm TT,N}=\frac{2G}{D_L}\Pi_{ijab}
                         I_{ab}^{\mathrm N(2)}(t_{\rm ret}).
 \label{eq:tensor-quadrupole-strain}
\end{equation}
Parentheses on indices indicate symmetrization with unit weight.
For source multipole moments, a superscript $(n)$ denotes $n$
derivatives with respect to the source coordinate time, evaluated at
$t_{\rm ret}$.

We define the inclination by
$\cos\iota=\widehat{\bm L}_{\rm orb}\cdot\bm N$, where
$\widehat{\bm L}_{\rm orb}=\bm L_{\rm orb}/L_{\rm orb}$, and choose
$\bm e_1=(\widehat{\bm L}_{\rm orb}-\cos\iota\bm N)/\sin\iota$,
$\bm e_2=\bm N\times\bm e_1$. A continuous limit at fixed azimuth
specifies the face-on basis. The plus and cross polarizations $h_+$ and $h_\times$ are
\begin{align}
 h_+&=\frac12(e_{1i}e_{1j}-e_{2i}e_{2j})h_{ij}^{\rm TT},
 \label{eq:tensor-polarizations0}\\
 h_\times&=\frac12(e_{1i}e_{2j}+e_{2i}e_{1j})h_{ij}^{\rm TT}.
 \label{eq:tensor-polarizations}
\end{align}
We measure the orbital phase $\Phi$ from the projection of
$\bm N$ into the orbital plane, increasing in the direction of motion. Then
\begin{align}
 h_+^{\rm N}&=-\frac{2G\mu_r x}{D_L}(1+\cos^2\iota)\cos2\Phi,
 \label{eq:tensor-leading-plus}\\
 h_\times^{\rm N}&=-\frac{4G\mu_r x}{D_L}\cos\iota\sin2\Phi.
 \label{eq:tensor-leading-polarizations}
\end{align}
These expressions reproduce Ref.~\cite{DeFelice}. Around the
vanishing asymptotic scalar and Maxwell backgrounds, the additional
fields do not mix linearly with the metric. For a neutral, minimally
coupled detector they alter the tensor source and orbital evolution,
but do not add linear metric polarizations.

\subsection{The tensor amplitude through relative 1PN}
\label{sec:tensor-amplitude-1pn}

We denote the rank-$\ell$ STF mass and current moments by
$I_L=I_{i_1\cdots i_\ell}$ and $J_L=J_{i_1\cdots i_\ell}$. The current
moments contain the specific kinetic angular momentum
$\bm h=\bm r\times\bm v$. Appendix~\ref{app:tensor-moments}
gives the leading mass and current moments and their binary reductions.

Source conservation reorganizes the retardation expansion into
these STF moments. We denote the oscillatory part of the spatial
metric perturbation after TT projection by $h_{ij}^{\rm TT,osc}$.
It is transverse to $\bm N$ and trace-free; the label ``osc''
distinguishes it from the radiation-induced memory treated in
Sec.~\ref{sec:leading-memory}. Its projection onto the polarization
basis gives $h_+^{\rm osc}$ and $h_\times^{\rm osc}$ via
Eqs.~\eqref{eq:tensor-polarizations0} and 
\eqref{eq:tensor-polarizations}.
We expand the instantaneous tensor waveform through 1PN relative
to the leading mass quadrupole~\cite{Khalil,BlanchetFayeIyerSinha2008}.
With the Levi--Civita symbol $\epsilon_{ijk}$, $\epsilon_{123}=1$,
and leading amplitude scale $h_N\sim G\mu_rv^2/D_L$, we obtain
\begin{align}
&h_{ij}^{\rm TT,osc}(t_{\rm ret},\bm N)\nonumber\\
&\quad=\frac{2G}{D_L}\Pi_{ijab}
\biggl[I_{ab}^{(2)}+\frac13N_c I_{abc}^{(3)}
-\frac43N_c\epsilon_{cd(a}J_{b)d}^{(2)}\nonumber\\
&\qquad +\frac1{12}N_cN_d I_{abcd}^{(4)}
-\frac12N_cN_d\epsilon_{ce(a}J_{b)ed}^{(3)}\biggr]
+\ord{v^3h_N}.
\label{eq:tensor-waveform-1pn}
\end{align}
All moments are evaluated at $t_{\rm ret}$.
The mass octupole $I_{ijk}$ and current quadrupole $J_{ij}$
contribute at relative half-PN order; the mass hexadecapole
$I_{ijkl}$ and current octupole $J_{ijk}$ contribute at relative
1PN. Their leading binary expressions are given in
Eqs.~\eqref{eq:tensor-higher-mass} and
\eqref{eq:tensor-current-moments} of
Appendix~\ref{app:tensor-moments}.

The mass quadrupole in Eq.~\eqref{eq:tensor-waveform-1pn} is
$I_{ij}=I_{ij}^{\rm N}+I_{ij}^{1\rm PN}$, where
Eq.~\eqref{eq:tensor-mass-quadrupole} includes kinetic, interaction,
retardation, and mass-flow corrections.
When differentiating its Newtonian term, we keep the 1PN acceleration
from Sec.~\ref{sec:conservative}. Newtonian acceleration suffices
in the explicit corrections and higher moments. Scattering of tensor
waves from the long-range
mass monopole produces propagation tails, which depend on the earlier
source history. They first enter at relative 1.5PN and are absent from
this instantaneous expression.
The QD Fourier waveform requires additional source orders because its
sweep contains $b/x$; Eq.~\eqref{eq:tensor-waveform-1pn} alone is not
a relative-1PN QD Fourier approximation. Those promoted moments and
the mass tails are included explicitly in Sec.~\ref{sec:fourier-waveform}.

To relate the tensor expression to the two 
observed strains, we define
the polarization tensors
\be
 e^+_{ab}=e_{1a}e_{1b}-e_{2a}e_{2b},\qquad
 e^\times_{ab}=e_{1a}e_{2b}+e_{2a}e_{1b}.
\ee
They are transverse and trace-free, so
$e^P_{ij}\Pi_{ijab}=e^P_{ab}$ for $P=+,\times$.
The oscillatory polarization is therefore
\be
 h_P^{\rm osc}=\frac12e^P_{ij}h_{ij}^{\rm TT,osc}.
 \label{eq:tensor-oscillatory-projection}
\ee
Equivalently, we obtain $h_P^{\rm osc}$ by contracting $e^P_{ab}$
with the bracketed tensor in Eq.~\eqref{eq:tensor-waveform-1pn}
and multiplying the result by $G/D_L$. This follows directly from the TT identity above.
We express the plus and cross polarizations in terms of the
dimensionless amplitudes $H_P\equiv D_Lh_P^{\rm osc}/(2G\mu_r x)$,
with $P=+,\times$ and $x=(\kappa\Omega)^{2/3}$
[Eq.~\eqref{eq:circular-frequency-x}].
For derivatives on a circular orbit we hold $r,\Omega$ fixed.
Thus $\bm v=r\Omega\bm\lambda$, with
$\bm\lambda=\dd\bm n/\dd\Phi$, and $\dd/\dd t=\Omega\,\dd/\dd\Phi$.
The leading quadrupole scales as $\mu_r(r\Omega)^2$;
the mass octupole and current quadrupole scale as
$\mu_r(r\Omega)^3$; and the mass hexadecapole and current octupole
scale as $\mu_r(r\Omega)^4$ inside the square brackets of
Eq.~\eqref{eq:tensor-waveform-1pn}.
Since $r\Omega=\sqrt{x}+\ord{x^{3/2}}$, these yield relative
orders $1$, $x^{1/2}$, and $x$ in $H_P$, respectively.
At relative 1PN we must also include the explicit correction to
$I_{ab}$ and the conversion
$r^2\Omega^2=x(1-2f_\gamma x)+\ord{x^3}$ from
Eq.~\eqref{eq:energy} in the leading quadrupole.
Collecting these contributions in the projected expression above gives
\begin{align}
h_P^{\rm osc}={}&\frac{2G\mu_r x}{D_L}
 \left[H_P^{[0]}+x^{1/2}H_P^{[1/2]}+xH_P^{[1]}\right]\nonumber\\
 &+\ord{x^{3/2}h_N}.
\label{eq:tensor-pn-polarizations}
\end{align}
Superscripts in square brackets label the relative PN order:
$H_P^{[0]}$ is the Newtonian coefficient, while
$x^{1/2}\,H_P^{[1/2]}$ and $xH_P^{[1]}$ are the $0.5$PN and
$1$PN corrections. The dimensionless coefficient functions depend on
$\Phi$, $\iota$, and the fixed binary parameters.
Appendix~\ref{app:tensor-moments} derives these functions from the source moments.
We use the same phase origin as in
Eqs.~\eqref{eq:tensor-leading-plus} and 
\eqref{eq:tensor-leading-polarizations}, with $\Delta_m$ defined in Eq.~\eqref{eq:symmetric-mass-ratio}.

The leading coefficients reproduce the Newtonian quadrupole
waveform:
\begin{align}
 H_+^{[0]}
 &= -(1+\cos^2\iota)\cos(2\Phi),
 \label{eq:tensor-polarization-zero}\\
 H_\times^{[0]}
 &= -2\cos\iota\sin(2\Phi).
 \label{eq:tensor-polarization-cross-zero}
\end{align}
At relative half-PN order, the leading mass octupole and current
quadrupole generate the first and third orbital harmonics:
\begin{align}
 H_+^{[1/2]}
 ={}& -\frac{\Delta_m\sin\iota}{8}
 \Bigl[(5+\cos^2\iota)\sin\Phi
 \nonumber\\
 &
 +9(1+\cos^2\iota)\sin(3\Phi)\Bigr],\label{eq:tensor-polarization-half-plus}\\
 H_\times^{[1/2]}
 ={}& \frac{3\Delta_m\sin\iota\cos\iota}{4}
 \bigl[\cos\Phi+3\cos(3\Phi)\bigr].
 \label{eq:tensor-polarization-half}
\end{align}
Both coefficients are proportional to the mass difference
$\Delta_m$ and vanish for equal masses.
At relative 1PN order, the correction to the mass quadrupole
and the leading higher multipoles modify the second harmonic
and generate a fourth harmonic:
\begin{align}
 H_+^{[1]}
 ={}& C_+\cos(2\Phi)
 \nonumber\\
 &+\frac{4}{3}(1-3\nu)\sin^2\iota
 (1+\cos^2\iota)\cos(4\Phi),\\
 H_\times^{[1]}
 ={}& C_\times\sin(2\Phi)
 \nonumber\\
 &+\frac{8}{3}(1-3\nu)\sin^2\iota
 \cos\iota\sin(4\Phi),
 \label{eq:tensor-polarization-one}
\end{align}
where the second-harmonic coefficients are
\begin{align}
 C_+
 ={}& -k_{22}(1+\cos^2\iota)
 \nonumber\\
 &+\frac{1-3\nu}{21}
 \bigl(13-22\cos^2\iota-7\cos^4\iota\bigr),\\
 C_\times
 ={}& -2k_{22}\cos\iota
 \nonumber\\
 &+\frac{4(1-3\nu)\cos\iota}{21}
 \bigl(3-7\cos^2\iota\bigr),
 \label{eq:tensor-polarization-coefficients}
\end{align}
where $k_{22}$ is the relative 1PN amplitude coefficient of the
dominant tensor mode,
\begin{equation}
 k_{22}=\frac{27\nu-23}{42}-2f_\gamma.
 \label{eq:tensor-mode-coefficient}
\end{equation}
The coefficient $f_\gamma$ is determined by the conservative
separation--frequency relation in Eq.~\eqref{eq:energy}.
Hence, the amplitude coefficients are fixed once the matched
binary parameters are specified.

The same coefficient $k_{22}$ appears in the dominant
$(\ell,m)=(2,2)$ mode of the strain. We define the complex mode coefficients $h_{\ell m}$
by the spin-weighted spherical-harmonic decomposition
$h_+-ih_\times=\sum_{\ell m}h_{\ell m}\,\bigl({}_{-2}Y_{\ell m}\bigr)$,
where ${}_{-2}Y_{\ell m}$ are orthonormal spin-weight $-2$ spherical
harmonics, $\ell$ is their angular rank, and $m$ their azimuthal index.
We choose the observer azimuth to be zero in the source frame,
so that the orbital phase is the same $\Phi$ defined above.
Through relative 1PN order, this mode is
\begin{align}
h_{22}={}&-8\sqrt{\frac{\pi}{5}}\,
 \frac{G\mu_r x}{D_L}e^{-2i\Phi}
 \left( 1+k_{22}x \right).
\label{eq:tensor-h22}
\end{align}
As shown in Appendix~\ref{app:tensor-moments}, the explicit
1PN correction to the mass quadrupole contributes
$(27\nu-23)/42$ to $k_{22}$.
The term $-2f_\gamma$ arises from the orbital conversion
given above, which follows from Eq.~\eqref{eq:energy}.
The $k_{22}$ terms in $C_+,C_\times$ come from $h_{22}$.
The remaining second-harmonic terms and the first, third, and fourth
harmonics require other modes. Correcting only the orbit in the
Newtonian quadrupole would account for the $f_\gamma$ term alone.

In the neutral, hairless GR limit, $f_\gamma=1-\nu/3$ and
$k_{22}=-107/42+55\nu/42$. The second-harmonic coefficients become
\ba
\hspace{-0.8cm}
 C_+^{\rm GR}
 &=& \frac{19}{6}+\frac32\cos^2\iota-\frac13\cos^4\iota \nonumber \\
 \hspace{-0.8cm}
 & &+\nu\left(-\frac{19}{6}+\frac{11}{6}\cos^2\iota+\cos^4\iota\right),
 \label{eq:tensor-gr-plus-amplitude}\\
 \hspace{-0.8cm}
 C_\times^{\rm GR}
 &=&\cos\iota \left[\frac{17}{3}-\frac43\cos^2\iota
 -\nu\left( \frac{13}{3}-4\cos^2\iota\right) \right].
\label{eq:tensor-gr-amplitude-check}
\ea
Together with the first, third, and fourth harmonics above, these
recover the oscillatory, nonspinning circular GR amplitude through
1PN~\cite{BlanchetFayeIyerSinha2008}. The phase and polarization
conventions of that reference are related to ours by
$\phi_{\rm B}=\Phi+\pi/2$ and $h_P=-h_{P,\rm B}$ at this order.
In the scalar-free Einstein--Maxwell limit, the instantaneous tensor
waveform through relative 1PN agrees with Ref.~\cite{Placidi:2026radiation}.
In particular, its Eq.~(68a) gives the coefficient $k_{22}$ in
Eq.~\eqref{eq:tensor-h22} after conversion to our frequency variable
and mode normalization.
At leading order, the identity
$\mu_r x=M_c^{5/3}(G_{\rm eff}\Omega)^{2/3}$, with chirp mass $M_c=\nu^{3/5}M$, makes
Eqs.~\eqref{eq:tensor-leading-plus} and
\eqref{eq:tensor-leading-polarizations} identical to
Eqs.~(3.23) and (3.24) of Ref.~\cite{DeFelice}.

\subsection{Energy carried by the radiative channels}
\label{sec:radiative-channels}

The scalar, Maxwell, and tensor multipole derivatives determine the
power radiated in each channel. We denote the instantaneous power
radiated to infinity by
$\mathcal F^\infty$. For example, the tensor luminosity is
\begin{equation}
 \mathcal F_T^\infty
 =\frac{D_L^2}{32\pi G}
 \int\dd\Omega\,
 \dot h_{ij}^{\rm TT,osc}
 \dot h_{ij}^{\rm TT,osc}.
 \label{eq:tensor-power-from-strain}
\end{equation}
Here $\dd\Omega$ is the solid-angle element for the direction $\bm N$. We apply the
TT projection for each direction and evaluate all fields at the
same retarded time.
Angle brackets $\langle\cdot\rangle$ denote the orbital phase average
$(2\pi)^{-1}\int_0^{2\pi}\dd\Phi$ at fixed $x$, taken after
differentiating the moments. The scalar and Maxwell luminosities
follow from their stress tensors.

We introduce the antisymmetric and mass-weighted symmetric
charge combinations
\ba
 \Delta_s
 &=& \ah_A-\ah_B,\qquad
 \Sigma_s
 =X_B\ah_A+X_A\ah_B,\nonumber\\
 \Delta_v
 &=&e_A-e_B,\qquad
 ~\,\Sigma_v
 =X_Be_A+X_Ae_B,\nonumber\\
 \cD
 &=&\Delta_s^2+2\Delta_v^2.
 \label{eq:radiative-charge-combinations}
\ea
The nonnegative combination $\cD$ controls the total leading
dipole luminosity. We use the convention that energy carried
away from the binary gives a positive flux.
The labels $s$, $v$, and $T$ denote scalar, Maxwell, and tensor
radiation, respectively, while $D$ and $Q$ denote the dipole
and quadrupole channels.

Tensor radiation begins with the mass quadrupole; we suppress
the subscript $Q$ on $\mathcal F_T$.
We denote the $i$th Cartesian components of the scalar and electric
radiative dipole moments by $D_{si}=(\bm D_s)_i$ and
$D_{vi}=(\bm D_v)_i$, respectively. Their leading terms are
\be
 D_{s0}^i=\mu_r\Delta_s r_i,\qquad
 D_{v0}^i=\sqrt G\,\mu_r\Delta_v r_i,
 \label{eq:leading-dipoles}
\ee
Here $0$ labels the leading dipole term, and $r_i$ is the $i$th
Cartesian component of $\bm r=\bm x_A-\bm x_B$; spatial
indices are raised and lowered with $\delta_{ij}$.
The luminosities below use these dipoles through 1PN, as given in
Eqs.~\eqref{eq:circular-scalar-dipole} and~\eqref{eq:circular-vector-dipole}. The scalar and electric
quadrupoles $\Psi_{ij},Q_{ij}$ are defined in
Eq.~\eqref{eq:channel-quadrupole-moments}.
The tensor mass quadrupole $I_{ij}$, mass octupole $I_{ijk}$,
and current quadrupole $J_{ij}$ are those of
Sec.~\ref{sec:tensor-amplitude-1pn} and Appendix~\ref{app:tensor-moments}.

As before, $(n)$ denotes $n$ source-time derivatives, so
$Q_{ij}^{(3)},J_{ij}^{(3)}$ are third derivatives.
The instantaneous luminosities, evaluated at a common retarded time, are
\begin{align}
 \mathcal F_s^\infty
 ={}&G\biggl[\frac13\ddot D_{si}\ddot D_{si}
+\frac1{30}\Psi_{ij}^{(3)}\Psi_{ij}^{(3)}\biggr],
 \label{eq:scalar-multipole-energy-flux}\\
 \mathcal F_v^\infty
 ={}&\frac23\ddot D_{vi}\ddot D_{vi}
 +\frac1{20}Q_{ij}^{(3)}Q_{ij}^{(3)},
 \label{eq:vector-multipole-energy-flux}\\
 \mathcal F_T^\infty
 ={}&\frac G5 I_{ij}^{(3)}I_{ij}^{(3)}
 +\frac G{189}I_{ijk}^{(4)}I_{ijk}^{(4)}
 +\frac{16G}{45}J_{ij}^{(3)}J_{ij}^{(3)}.
 \label{eq:multipole-energy-fluxes}
\end{align}
At fixed separation the scalar monopole is constant.
Its time derivative therefore contributes no power at the orders
retained here.

With $S_{ij}=r_{\langle i}r_{j\rangle}$, the leading scalar and
electric quadrupoles are
\begin{equation}
 \Psi_{ij}=\mu_r\Sigma_s S_{ij},\qquad Q_{ij}=\sqrt G\,\mu_r\Sigma_v S_{ij}.
 \label{eq:channel-quadrupole-moments}
\end{equation}
The Newtonian mass quadrupole of Sec.~\ref{sec:tensor-waveform}
is $I_{ij}^{\rm N}=\mu_r S_{ij}$. Newtonian acceleration suffices
to compute the leading powers radiated by all three quadrupoles.
The required derivative and contraction are
\begin{align}
S_{ij}^{(3)}
 &=-\frac{8\kappa}{r^2}n_{\langle i}v_{j\rangle},\nonumber\\*
 S_{ij}^{(3)}S_{ij}^{(3)}
 &=\frac{32\kappa^2v^2}{r^4}.
\label{eq:quadrupole-orbital-contraction}
\end{align}
The quadrupole terms in
Eqs.~\eqref{eq:scalar-multipole-energy-flux}--\eqref{eq:multipole-energy-fluxes}
carry $G/30$, $1/20$, and $G/5$ for the scalar, Maxwell,
and tensor channels, respectively. Their relative powers follow from the normalizations of the three
moments above and the common contraction in
Eq.~\eqref{eq:quadrupole-orbital-contraction}.
The electric moments use Gaussian units.

In Eqs.~\eqref{eq:scalar-multipole-energy-flux}
and~\eqref{eq:vector-multipole-energy-flux} we retain dipoles through
relative 1PN and quadrupoles at leading order. The tensor power in
Eq.~\eqref{eq:multipole-energy-fluxes} includes its own 1PN correction.

The corrected dipoles and leading octupoles share the mass-weighted
scalar and electric charge combinations
\begin{align}
B_\alpha&=X_B^2\ah_A-X_A^2\ah_B,
\label{eq:scalar-octupole-weight}\\
 B_e&=X_B^2e_A-X_A^2e_B,
\label{eq:circular-octupole-weights}
\end{align}
The scalar potential contribution to the corrected dipole also involves
\begin{align}
T_\alpha={}&(1+\ah_A\ah_B)(X_B\ah_A-X_A\ah_B)\nonumber\\
 &+X_B\bh_A\ah_B-X_A\bh_B\ah_A.
\label{eq:scalar-potential-weight}
\end{align}
The center-of-mass corrections and higher multipoles also contain
the mass-weighted ratios
\begin{align}
S_0&=X_A\ah_A+X_B\ah_B,
\label{eq:scalar-cm-coefficient}\\
\bar e&=X_Ae_A+X_Be_B.
\label{eq:dipole-channel-coefficients}
\end{align}
We use the normalization factors
\begin{equation}
 \lambda_s=\mu_r,\qquad
 \lambda_v=\sqrt G\,\mu_r,
 \label{eq:dipole-normalizations}
\end{equation}
for the scalar and Gaussian electric dipoles, respectively.
We write $\bm D_\sigma$ with $\sigma=s,v$ when treating the two
dipoles together.
Appendix~\ref{app:radiative-reduction} derives the corrections to
these dipoles and shows how their interference with the leading
moments enters the luminosity through $x^5$.

\subsection{Luminosities as functions of orbital frequency}
\label{sec:circular-flux}

We now evaluate the powers of Sec.~\ref{sec:radiative-channels}
with $\dot r=0$ and $v^2=r^2\Omega^2$. We omit the superscript
$\infty$ on the outgoing luminosities $\mathcal F_s,\mathcal F_v,
\mathcal F_T$.

At Newtonian order, $v^2=\gamma=x$ and $r=\kappa/x$,
so $G\mu_r^2\kappa^2/r^4=\nu^2x^4/(Gg^2)$.
Leading dipole powers therefore scale as $x^4$.
Their relative-1PN corrections and the leading quadrupole
powers contain an additional factor of $v^2$ or $\gamma$,
so they scale as $x^5$.
In the flux subscripts, $D$ and $Q$ denote dipole and
quadrupole radiation, while $s$ and $v$ denote the scalar
and Maxwell channels. We suppress $Q$ on the tensor
quadrupole luminosity $\mathcal F_T$.
With $\Delta_s,\Delta_v,\Sigma_s,\Sigma_v$ defined in
Eq.~\eqref{eq:radiative-charge-combinations}, the leading luminosities are
\ba
\mathcal F_{sD}
 &=& \frac{\nu^2x^4}{3Gg^2}\Delta_s^2,\qquad
 \mathcal F_{vD}
 =\frac{2\nu^2x^4}{3Gg^2}\Delta_v^2,
\label{eq:leading-dipole-fluxes}\\
 \mathcal F_T
 &=&\frac{32\nu^2x^5}{5Gg^2},
\label{eq:circular-tensor-leading-flux}\\
 \mathcal F_{sQ}
 &=&\frac{16\nu^2x^5}{15Gg^2}\Sigma_s^2,\qquad
 \mathcal F_{vQ}
 =\frac{8\nu^2x^5}{5Gg^2}\Sigma_v^2.
\label{eq:leading-fluxes}
\ea
The leading tensor quadrupole and the scalar and electric dipoles
agree with Eqs.~(4.8), (4.23), and (4.45) of Ref.~\cite{DeFelice},
respectively, after setting $\ah_I=\sqrt2\alpha_I$, $e_I=\sigma_I$,
and $G=G_N$ at $\mu_\infty=1$.
Dividing the sum of the leading dipole luminosities by the tensor
quadrupole luminosity gives $(\mathcal F_{sD}+\mathcal F_{vD})/\mathcal F_T=b/x$,
with $b$ defined in Eq.~\eqref{eq:total-dipole-strength}. In terms of
the matched charges,
\begin{align}
b&=\frac5{96}(\Delta_s^2+2\Delta_v^2)\nonumber\\
  &=\frac5{96}(s_AD_A-s_BD_B)^2
    +\frac5{48}(e_A-e_B)^2.
\label{eq:b}
\end{align}
We apply the conversions in Eq.~\eqref{eq:charge-conversion}
before inserting a canonical Coulomb-tail coefficient.
Section~\ref{sec:nlo-example} evaluates $b$ for matched binaries.
Equal electric ratios on the same scalar branch give $b=0$
independently of the mass ratio. Equal electric ratios on
opposite branches instead give $b=5D^2/24$, where $D$ is
their common scalar-charge magnitude. The binding condition
\eqref{eq:bound} must still be satisfied. Vanishing dipoles
do not, in general, eliminate scalar or electric quadrupole
radiation.

We next correct the leading dipoles~\eqref{eq:leading-dipoles}
through 1PN. The combinations $B_\alpha,B_e,T_\alpha$ that enter
their compact-source and retardation terms are defined in
Eqs.~\eqref{eq:scalar-octupole-weight}--\eqref{eq:scalar-potential-weight}.
Appendix~\ref{app:radiative-reduction} evaluates those terms.
The electric dipole includes a noncompact gravitational Maxwell
source. Through 1PN, the near-zone equation is
$\nabla^2\Phi^{\rm G}=-4\pi\rho_{\rm eff}^{\rm G}$, where
$\Phi^{\rm G}=A_0^{\rm G}$ is the Gaussian electric potential,
distinct from the orbital azimuth $\Phi$. The effective density is
\begin{equation}
 \rho_{\rm eff}^{\rm G}
 =\sum_I\qG{I}\delta_I
 -\frac1{2\pi}\partial_i\!
 \bigl(U\partial_i\Phi^{\rm G}\bigr).
 \label{eq:maxwell-effective-density}
\end{equation}
At the field point $\bm y$, we write $\delta_I=\delta^{(3)}(\bm y-\bm x_I)$
and $f_I=|\bm y-\bm x_I|^{-1}$. The Newtonian gravitational and
electric potentials are $U=-G\sum_I m_If_I$ and
$\Phi^{\rm G}=\sum_I\qG{I}f_I$, respectively. Expanding
$\partial_i(e^{-2U}\partial_i\Phi^{\rm G})=-4\pi\sum_I\qG{I}\delta_I$
gives this additional density; it does not change the conserved
total charge. Its finite two-body dipole is
\begin{align}
\delta D_{vi}^{\rm bulk}
 &=\frac1{2\pi}\,\mathrm{FP}\!\int\dd^3y\,
 U\partial_i\Phi^{\rm G}\nonumber\\
 &=G(m_A\qG{B}-m_B\qG{A})n_i
 =-\sqrt G\mu_r r_i\frac{\gamma\Delta_v}{g}.
\label{eq:maxwell-bulk-dipole}
\end{align}
The symbol FP denotes the finite part after removing self-field terms, as
in Appendix~\ref{app:unreduced}. This term is required even when
$\mu_{,\phi}(0)=0$: it arises from the metric dependence of the
Maxwell action, not from a linear scalar--Maxwell coupling.
The result is consistent with the independent source calculation of
Ref.~\cite{Placidi:2026radiation}, which identifies the corresponding
term missing in the electric density of Ref.~\cite{Khalil}.

Combining the compact, retardation, current, and field contributions,
we obtain the scalar and electric dipole components that enter
Eqs.~\eqref{eq:scalar-multipole-energy-flux} and~\eqref{eq:vector-multipole-energy-flux}
through 1PN,
\begin{align}
 D_{si}={}&\mu_r r_i\left[\Delta_s
 -\left(\frac35B_\alpha+\frac{T_\alpha}{g}\right)\gamma\right]
 +\ord{\mu_r r v^4},
 \label{eq:circular-scalar-dipole}\\
 D_{vi}={}&\sqrt G\mu_r r_i
 \left[\Delta_v-\left(\frac15B_e+\frac{\Delta_v}{g}\right)\gamma\right]
 \nonumber\\
 &+\ord{\sqrt G\mu_r r v^4}.
 \label{eq:circular-vector-dipole}
\end{align}
The term $-\sqrt G\,\mu_r r_i\gamma\Delta_v/g$ in
Eq.~\eqref{eq:circular-vector-dipole} is the bulk Maxwell
contribution $\delta D_{vi}^{\rm bulk}$ in
Eq.~\eqref{eq:maxwell-bulk-dipole}.
The common center-of-mass shift drops out through 1PN because
$v^2=\kappa/r$ at Newtonian order [Eq.~\eqref{eq:cm-shift-1pn}].
These dipole expressions also apply when either leading dipole vanishes.

At fixed $r,\Omega$ and matched charges, both dipoles rotate with the
separation vector, so $\ddot{\bm D}_\sigma=-\Omega^2\bm D_\sigma$
($\sigma=s,v$).
We insert Eqs.~\eqref{eq:circular-scalar-dipole} and
\eqref{eq:circular-vector-dipole} into the dipole terms of
Eqs.~\eqref{eq:scalar-multipole-energy-flux} and
\eqref{eq:vector-multipole-energy-flux}, respectively.
Using the separation--frequency relation
$r^2\Omega^4=x^4\kappa^{-2}[1-2f_\gamma x+\ord{x^2}]$,
we expand through $x^5$ and add the leading quadrupole powers in
Eqs.~\eqref{eq:circular-tensor-leading-flux}--\eqref{eq:leading-fluxes}
to obtain
\ba
 \mathcal F_s^{\leq x^5}
 &=&\frac{\nu^2}{3Gg^2}\biggl\{\Delta_s^2x^4
 +x^5\biggl[-2f_\gamma\Delta_s^2 \nonumber\\
 & &-\frac65\Delta_s B_\alpha
 -\frac{2\Delta_s T_\alpha}{g}
 +\frac{16}{5}\Sigma_s^2\biggr]\biggr\},\label{Fsc1}\\
 \mathcal F_v^{\leq x^5}
 &=&\frac{2\nu^2}{3Gg^2}\biggl\{\Delta_v^2x^4
 +x^5\biggl[-2f_\gamma\Delta_v^2 \nonumber\\
 & &-\frac25\Delta_v B_e-\frac{2\Delta_v^2}{g}
 +\frac{12}{5}\Sigma_v^2\biggr]\biggr\},
 \label{eq:circular-vector-flux-common}\\
 \mathcal F_T^{\leq x^5}
 &=&\frac{32\nu^2x^5}{5Gg^2}.\label{Ftc1}
\label{eq:flux-NLO}
\ea
The superscript $\leq x^5$ includes the $x^4$ dipole power, its
1PN correction, and the leading quadrupoles. The first correction
to the tensor luminosity enters at $x^6$ in Eq.~\eqref{eq:tensor-1pn}.

The scalar result agrees with the zero-linear-coupling limit of
Refs.~\cite{Julie,Khalil}. The additional term
$-2\Delta_v^2/g$ in Eq.~\eqref{eq:circular-vector-flux-common} is the interference
of Eq.~\eqref{eq:maxwell-bulk-dipole} with the leading dipole.
The scalar-free electric luminosity through $x^5$ agrees with
Ref.~\cite{Placidi:2026radiation}.
Both expressions remain regular when a leading dipole vanishes
($g\ne0$).

Adding the three channels (\ref{Fsc1})--(\ref{Ftc1}) gives
\begin{equation}
 \mathcal F_{\rm tot}^{\leq x^5}
 =\frac{\nu^2x^4}{3Gg^2}
 \left(\cD+\frac{\mathcal H}{5}x\right),
 \label{eq:total}
\end{equation}
where $\cD=\Delta_s^2+2\Delta_v^2$ is the leading dipole coefficient
defined in Eq.~\eqref{eq:radiative-charge-combinations}. The coefficient
$\mathcal H$ combines the 1PN dipole corrections and the leading
quadrupole powers,
\begin{align}
\mathcal H={}&96-10f_\gamma\cD
 -6\Delta_s B_\alpha-4\Delta_v B_e\nonumber\\
 &-\frac{10\Delta_s T_\alpha}{g}
 -\frac{20\Delta_v^2}{g}
 +16\Sigma_s^2+24\Sigma_v^2.
\label{eq:total-flux-coefficient}
\end{align}
Equations~\eqref{Fsc1} and~\eqref{eq:circular-vector-flux-common}
give the scalar and Maxwell luminosities through $x^5$. This suffices
for the relative-1PN DD energy balance because the leading dipole power
scales as $x^4$. In the QD regime the leading tensor quadrupole power
scales as $x^5$ [Eq.~\eqref{Ftc1}], so a term of order $x^6$ changes
the total luminosity at relative order $x$, or 1PN. To obtain the QD
Fourier phase and amplitude to this accuracy, we therefore extend the
instantaneous scalar and Maxwell luminosities through $x^6$.

We denote the leading scalar and electric octupoles by $\Psi_{ijk}$
and $Q_{ijk}$, respectively. They are the sums of
$x_I^{\langle i}x_I^j x_I^{k\rangle}$ weighted by $m_I\ah_I$ and
$\qG{I}$, respectively. The leading magnetic quadrupole is
$\mathcal M_{ij}=\sum_I\qG{I}x_I^{\langle i}
(\bm x_I\times\bm v_I)^{j\rangle}$. To isolate the $x^6$ power, we
write each instantaneous luminosity in terms of the contributing
multipoles. We evaluate their derivatives at the same retarded time
and contract all spatial indices in each square, obtaining
\begin{subequations}
\label{eq:circular-extra-field-fluxes-x6}
\begin{align}
\mathcal F_s^{\rm inst}
   &=G\left[\frac13(\ddot D_{si})^2
       +\frac1{30}(\Psi_{ij}^{(3)})^2
       +\frac1{630}(\Psi_{ijk}^{(4)})^2\right],
\label{eq:scalar-instantaneous-luminosity-x6}\\
 \mathcal F_v^{\rm inst}
   &=\frac23(\ddot D_{vi})^2+\frac1{20}(Q_{ij}^{(3)})^2\nonumber\\
   &\quad+\frac2{945}(Q_{ijk}^{(4)})^2
          +\frac1{45}(\mathcal M_{ij}^{(3)})^2.
\label{eq:maxwell-instantaneous-luminosity-x6}
\end{align}
\end{subequations}
The first terms in Eqs.~\eqref{eq:scalar-instantaneous-luminosity-x6}
and~\eqref{eq:maxwell-instantaneous-luminosity-x6} are the scalar and
electric dipole powers from $D_{si}$ and $D_{vi}$, respectively.
They begin at $x^4$. Their $x^6$ terms come from the interference of
the leading and 2PN dipoles and from the square of the 1PN correction.
The second terms are the scalar and electric quadrupole powers from
$\Psi_{ij}$ and $Q_{ij}$. They begin at $x^5$, so the leading and
1PN quadrupole moments suffice. The third terms are the octupole
powers from $\Psi_{ijk}$ and $Q_{ijk}$. The fourth term in
Eq.~\eqref{eq:maxwell-instantaneous-luminosity-x6} is the magnetic
quadrupole power from $\mathcal M_{ij}$. These last three contributions
begin at $x^6$, so we retain only their leading moments.

\subsection{Frequency evolution and Fourier-domain tensor waveforms}
\label{sec:fourier-waveform}
\label{sec:qd}

We write the DD and QD strains as sums of orbital harmonics and
use the same stationary-phase convention. In the QD regime we expand
to first order in additional radiation at fixed conservative
parameters.
In the DD regime the leading dipole luminosity exceeds the sum of
the leading quadrupole luminosities in
Eqs.~\eqref{eq:leading-dipole-fluxes}--\eqref{eq:leading-fluxes}
by a large factor. Expanding the balance law then requires
$\cD>0$, $|\mathcal Hx/(5\cD)|\ll1$, and
$|\varepsilon_1x|\ll1$. The QD expansion requires the full
scalar-plus-Maxwell to tensor luminosity ratio to be small, as in
Eq.~\eqref{eq:qd-condition}; $b/x\ll1$ alone is insufficient.
When $\Delta_s=\Delta_v=0$, the finite-quadrupole solution keeps
the leading extra quadrupole power unexpanded and requires small
PN corrections. The transition $b\sim x$ is not covered by either
DD or QD analytic expansion. It would require integration of an
unexpanded, positive balance law with controlled source inputs;
the $b=0$ solution is not an interpolation through this transition.

Energy balance gives $\dot E=E'(x)\dot x=-\mathcal F(x)$, where
$E'(x)=\dd E/\dd x$ and $\mathcal F$ is the total outgoing luminosity.
Using $\dot\Phi=\Omega(x)$, we obtain
\begin{equation}
 \frac{\dd t}{\dd x}=-\frac{E'(x)}{\mathcal F(x)},\qquad
 \frac{\dd\Phi}{\dd x}
 =-\frac{\Omega(x)E'(x)}{\mathcal F(x)}.
 \label{eq:waveform-balance-kernel}
\end{equation}
Through relative 1PN in the DD regime, we use
$E'=\dd E/\dd x=-\mu_r(1+2\varepsilon_1x)/2$ and the positive
total outgoing luminosity $\mathcal F=\mathcal F_{\rm tot}^{\leq x^5}$
of Eq.~\eqref{eq:total}. Substitution into the balance law and
expansion through $x^5$ gives
\begin{align}
\dot x={}&\frac{2\nu}{3GMg^2}x^4
 \left[\cD+\left(\frac{\mathcal H}{5}-2\varepsilon_1\cD\right)x\right]\nonumber\\
 &+\ord{x^{11/2}/(GM)}.
\label{eq:chirp}
\end{align}
The combination $\mathcal H/5-2\varepsilon_1\cD$ displays the radiative and
conservative 1PN corrections to the DD chirp.

We use $m$ for the orbital harmonic index and $\mathcal H_{Pm}$
for the complex harmonic coefficients. The flux coefficient
$\mathcal H$ is defined in Eq.~\eqref{eq:total-flux-coefficient}.
The instantaneous 1PN strain of Sec.~\ref{sec:tensor-amplitude-1pn}
has the harmonic decomposition
\begin{equation}
 h_P^{\rm osc}(t)=\operatorname{Re}\sum_{m=1}^{4}
 {\cal H}_{Pm}(x,\iota)e^{im\Phi(t)},\qquad P=+,\times.
 \label{eq:circular-harmonics}
\end{equation}
Here $\operatorname{Re}$ denotes the real part.
The positive-phase coefficients $\mathcal H_{Pm}$ follow from
Eqs.~\eqref{eq:tensor-polarization-zero}--\eqref{eq:tensor-polarization-coefficients}
using $\operatorname{Re}(ie^{im\Phi})=-\sin m\Phi$.
For example, the $m=2$ coefficients are
\begin{align}
\mathcal H_{+2}
 &=\frac{2G\mu_r x}{D_L}\left[-(1+\cos^2\iota)+C_+x\right],\nonumber\\
 \mathcal H_{\times2}
 &=\frac{2iG\mu_r x}{D_L}\left[2\cos\iota-C_\times x\right].
\label{eq:second-harmonic-source}
\end{align}
The first and third harmonics start at relative
half-PN order ($x^{1/2}$), and the fourth harmonic starts at
relative 1PN order ($x$).

For Fourier frequency $f$ in cycles per unit time, we use the convention $\widetilde h(f)=\int h(t)e^{-2\pi ift}\dd t$.
For $f>0$, the positive-phase term in
Eq.~\eqref{eq:circular-harmonics} has a stationary point at
$m\Omega(x_m)=2\pi f$, where
\begin{equation}
 x_m=\left(\frac{2\pi\kappa f}{m}\right)^{2/3},
 \qquad m=1,2,\ldots\,.
 \label{eq:xm-definition}
\end{equation}
We write $x_f\equiv x_{m=2}=(\pi\kappa f)^{2/3}$ for the dominant
harmonic. For a monotonically increasing frequency and an adiabatic amplitude,
the stationary-phase approximation (SPA) yields~\cite{Droz:1999qx}
\begin{align}
\widetilde h_P^{\rm osc}(f)
 &=\sum_{m=1}^{4}\widetilde h_{P,m}(f),\nonumber\\
 \widetilde h_{P,m}(f)
 &=\frac{\mathcal H_{Pm}(x_m,\iota)}2
 \sqrt{\frac{2\pi}{m\dot\Omega(x_m)}}\,e^{-i\Psi_m(f)}.
\label{eq:spa-polarization-sum}
\end{align}
The harmonic Fourier phases are
\begin{equation}
 \Psi_m(f)=2\pi ft(x_m)-m\Phi(x_m)-\frac\pi4 .
 \label{eq:spa-harmonics}
\end{equation}
The frequency sweep at the $m$th stationary point is
$\dot\Omega(x_m)=3\sqrt{x_m}\dot x(x_m)/(2\kappa)$, evaluated
using the same balance law that determines the phase.
We denote the initial and final values of the frequency parameter
by $x_{\rm ini}$ and $x_{\rm fin}$, respectively. We retain each harmonic over the interval
in which its stationary point exists,
$m\Omega(x_{\rm ini})/(2\pi)<f<m\Omega(x_{\rm fin})/(2\pi)$.
This restriction also applies to the QD harmonics through $m=6$ below.
Near an endpoint, a taper or an endpoint treatment replaces the
interior SPA.

For observational constraints of the type studied in
Ref.~\cite{Takeda:2023wqn}, the waveform entering the detector
likelihood is the antenna-pattern projection of
Eq.~\eqref{eq:spa-polarization-sum}:
\begin{equation}
 \widetilde h_d^{\rm osc}(f)
 =e^{-2\pi if\tau_d}
 \left[F_d^+\widetilde h_+^{\rm osc}(f)
       +F_d^\times\widetilde h_\times^{\rm osc}(f)\right].
\label{eq:detector-projected-strain}
\end{equation}
Here $d$ labels a detector, $F_d^P$ are its antenna patterns,
and $\tau_d$ is its arrival-time delay relative to a common
reference.

We define the common Fourier-amplitude scale for the
$m$th harmonic by
\begin{equation}
 \mathcal A_{\mathrm{sw},m}=\frac{2G\mu_r x_m}{D_L}
       \sqrt{\frac{2\pi}{m\dot\Omega(x_m)}}.
 \label{eq:spa-sweep-amplitude}
\end{equation}
Here $\mathrm{sw}$ denotes the frequency sweep; the square
root is the stationary-phase factor.
The remaining source coefficient in Eq.~\eqref{eq:spa-polarization-sum}
is $D_L\mathcal H_{Pm}/(4G\mu_r x_m)$ and carries the
polarization, inclination, and PN amplitude corrections.
We expand these products through relative 1PN.

For an analytic DD inspiral, with $\cD$ defined in
Eq.~\eqref{eq:radiative-charge-combinations}, we require
$\cD>0$, $|\mathcal Hx/(5\cD)|\ll1$, and $|\varepsilon_1x|\ll1$.
With $\lambda=\mathcal H/(5\cD)-2\varepsilon_1$, expanding the reciprocal sweep
to first order in $x$ and integrating gives
\begin{align}
 t_c-t&=\frac{GMg^2}{2\nu\cD}x^{-3}
 \left(1-\frac32\lambda x\right),\\
 \Phi_c-\Phi
 &=\frac{g}{\nu\cD}x^{-3/2}(1-3\lambda x).
 \label{eq:dipole-time-phase}
\end{align}
The constants $t_c,\Phi_c$ fix the time and phase origins.
Substituting Eq.~\eqref{eq:dipole-time-phase} into
Eqs.~\eqref{eq:spa-harmonics} and~\eqref{eq:spa-sweep-amplitude}
gives the complete 1PN DD Fourier phase and sweep
normalization for every harmonic $m=1,2,3,4$. The subscript
$\mathrm D$ labels the DD solution and $0$ its leading sweep amplitude:
\begin{align}
 \begin{aligned}[b]
 \Psi_{m,\rm D}(f)={}&2\pi ft_c-m\Phi_c-\frac\pi4\\
 &+\frac{mg}{2\nu\cD}x_m^{-3/2}
 \left(1-\frac92\lambda x_m\right),
 \end{aligned}
 \label{eq:SPA}\\
 \begin{aligned}[b]
 \mathcal A_{\mathrm{sw,D},m}(f)
 &=\mathcal A_{0,\mathrm D,m}(f)
    \left(1-\frac\lambda2x_m\right),\\
 \mathcal A_{0,\mathrm D,m}(f)
 &=\frac{2\sqrt{2\pi}\,G^2M^2\sqrt\nu\,g^{3/2}}
 {\sqrt{m}\,D_L\sqrt\cD}\,x_m^{-5/4}.
 \end{aligned}
 \label{eq:dipole-SPA-amplitude}
\end{align}
Inserting these expressions and the polarization coefficients in
Eqs.~\eqref{eq:tensor-polarization-zero}--\eqref{eq:tensor-polarization-coefficients}
into Eq.~\eqref{eq:spa-polarization-sum}, and truncating the products
consistently, gives both tensor polarizations through relative 1PN in a
DD interval. The leading sweep scales as
$\mathcal A_{0,\mathrm D,m}\propto f^{-5/6}$.

We now evaluate the QD Fourier waveform using the same source and
stationary-phase convention as above.
The combined dipole luminosity
$\mathcal F_D=\mathcal F_{sD}+\mathcal F_{vD}$ scales as $x^4$ at
leading order, while $\mathcal F_T\propto x^5$, giving the ratio $b/x$.
At first order in additional radiation, the factor $b/x$ in the
phase kernel, the SPA amplitude, and the memory integrand brings
2PN source and energy terms to relative 1PN and 1.5PN tails to
relative 0.5PN.
The additional scalar and Maxwell fluxes must also be retained
through $x^6$, one PN order above the leading tensor power:
this requires 2PN dipoles, 1PN quadrupoles, and leading higher moments.
The conservative coefficients remain those of the coupled theory.

In a DD interval, 1PN conservative dynamics and dipoles, together
with leading quadrupoles, suffice. When $b=0$, the leading dipoles
vanish in both channels. At order $x^6$ this removes the product
of the leading and 2PN dipoles, while the square of the 1PN dipole
can remain. The 2PN conservative and tensor inputs then also drop
out of the relative-1PN waveform.
Appendix~\ref{app:conservative-2pn} derives the conservative
coefficients, and Appendix~\ref{app:complete-2pn} evaluates the
scalar, Maxwell, and tensor source coefficients.
Table~\ref{tab:pn-input-inventory} lists the higher source
orders required by this QD construction.

\begin{table*}[t]
\centering\small
\caption{Source orders required for nonzero leading dipoles
in the QD Fourier waveform and displacement memory.
LO denotes the leading term of each source moment.}
\label{tab:pn-input-inventory}
\begin{tabular}{|l|c|c|}\hline
Source input&QD Fourier waveform&QD displacement memory\\\hline
Binding energy and separation--frequency relation&2PN&2PN\\
Tensor mass quadrupole&2PN&2PN\\
Tensor mass octupole/current quadrupole&1PN&1PN\\
Tensor mass rank four/current rank three&1PN&1PN\\
Tensor mass ranks five--six/current ranks four--five&LO&LO\\
Scalar/electric dipoles&2PN&2PN\\
Scalar/electric quadrupoles&1PN&1PN\\
Scalar/electric octupoles&LO&1PN\\
Scalar/electric ranks four--five&not needed&LO\\
Magnetic quadrupole&LO&1PN\\
Magnetic ranks three--four&not needed&LO\\
Mass tails&retained products&retained products\\\hline
\end{tabular}
\end{table*}

Inserting the tensor moments into
Eq.~\eqref{eq:multipole-energy-fluxes} gives the following tensor luminosity through relative 1PN.
Appendix~\ref{app:radiative-reduction} derives the same coefficient
from the mode amplitudes.
\begin{equation}
 \mathcal F_T=\frac{32\nu^2}{5Gg^2}x^5
 [1+t_1x+\ord{x^{3/2}}],
 \label{eq:tensor-1pn}
\end{equation}
where
\begin{equation}
 t_1=\frac{97}{336}-\frac{17\nu}{4}-4f_\gamma.
 \label{eq:tensor-coeff-compact}
\end{equation}
Equation~\eqref{eq:tensor-1pn} contains only tensor radiation.
Scalar and electric dipole waves also scatter from the gravitational
field of the total mass. This scattering produces a tail that depends
on the earlier motion of the source. Evaluating the logarithmic
tail kernels at frequency
$\Omega$ gives the real relative amplitude $\pi GM\Omega$
\cite{Lang:2014osa,HenryMemory2024}; the linear power correction
is twice this amplitude.
Using Eq.~\eqref{eq:leading-dipole-fluxes},
$GM\Omega=x^{3/2}/g$, and the leading tensor-flux normalization
$\mathcal F_0=32\nu^2/(5Gg^2)$, we find the dipole tail and its
dimensionless coefficient $\tau_D$,
\begin{align}
\mathcal F_{D,\mathrm{mass\ tail}}
 &=2\pi GM\Omega(\mathcal F_{sD}+\mathcal F_{vD})\nonumber\\
 &=\frac{2\pi\nu^2\cD}{3Gg^3}x^{11/2}
 =\mathcal F_0\tau_Dx^{11/2},\nonumber\\
 \tau_D&=\frac{2\pi b}{g}.
\label{eq:dipole-tail-flux}
\end{align}
This $x^{11/2}$ term is relative half-PN to the leading tensor
$x^5$ flux and is required for the relative-1PN QD waveform.

The dipole powers in Eqs.~\eqref{eq:scalar-instantaneous-luminosity-x6}
and~\eqref{eq:maxwell-instantaneous-luminosity-x6} are proportional to
$|\ddot{\bm D}_\sigma|^2$. To extract their instantaneous $x^6$ terms,
we write the scalar ($\sigma=s$) and electric ($\sigma=v$) dipole
accelerations through relative 2PN order as
\begin{align}
\ddot{\bm D}_\sigma\big|_{\rm inst}
 &=-\frac{\lambda_\sigma x^2}{\kappa}
 [\Delta_\sigma+d_{\sigma1}x+d_{\sigma2}x^2]\bm n+\cdots,\nonumber\\
 d_{s1}&=-f_\gamma\Delta_s-\frac35B_\alpha-\frac{T_\alpha}{g},\nonumber\\
 d_{v1}&=-f_\gamma\Delta_v-\frac15B_e-\frac{\Delta_v}{g}.
\label{eq:circular-radiative-dipoles}
\end{align}
Here $d_{\sigma1}$ and $d_{\sigma2}$ are the 1PN and 2PN coefficients,
respectively. Squaring the bracket gives the combination
$d_{\sigma1}^2+2\Delta_\sigma d_{\sigma2}$ in the $x^6$ power,
which reduces to $d_{\sigma1}^2$ when $\Delta_\sigma=0$.
The scalar and electric coefficients $d_{s2}$ and $d_{v2}$ are
given in Eqs.~\eqref{eq:complete-dipole-sources}
and~\eqref{eq:complete-radiative-dipoles}, respectively.
They include the common correction $\delta\bm x_{\rm cm}$ to
the Newtonian center-of-mass positions, defined by
$\bm x_A=X_B\bm r+\delta\bm x_{\rm cm}$ and
$\bm x_B=-X_A\bm r+\delta\bm x_{\rm cm}$.
Its 1PN term vanishes by Eq.~\eqref{eq:cm-shift-1pn}, leaving
$\delta\bm x_{\rm cm}/r=\ord{x^2}$ as evaluated in Eq.~\eqref{eq:complete-com}.
The scalar and electric quadrupole corrections $\mathfrak q_{s1}$
and $\mathfrak q_{v1}$ in Eqs.~\eqref{eq:complete-scalar-quadrupole}
and~\eqref{eq:complete-quadrupoles} are normalized so that each
luminosity bracket is $\Sigma_\sigma^2+2\Sigma_\sigma\mathfrak q_{\sigma1}x$.
We define $\delta_1$ by writing the $x^6$ term in
$\mathcal F_s^{\rm inst}+\mathcal F_v^{\rm inst}$ as
$\mathcal F_0\delta_1x^6$, where $\mathcal F_0x^5$ is the leading
tensor luminosity.
We substitute these moments into Eqs.~\eqref{eq:scalar-instantaneous-luminosity-x6}
and~\eqref{eq:maxwell-instantaneous-luminosity-x6}, add the two
luminosities, and collect the terms proportional to $x^6$ to obtain
\begin{equation}
\begin{aligned}[b]
\delta_1={}&\frac5{96}(d_{s1}^2+2\Delta_s d_{s2})
              +\frac5{48}(d_{v1}^2+2\Delta_v d_{v2})\\
 &+\frac13\Sigma_s\mathfrak q_{s1}
       +\frac12\Sigma_v\mathfrak q_{v1}\\
 &+\frac{1367}{3360}
      \left(B_\alpha^2+\frac43B_e^2\right)+\frac1{576}B_e^2.
\end{aligned}
\label{eq:delta1-complete}
\end{equation}
The last line gives the scalar/electric octupole and magnetic
quadrupole powers. The mass fractions are already included in
$B_\alpha,B_e$. For equal masses, $B_\alpha=\Delta_s/4$ and
$B_e=\Delta_v/4$; these terms need not vanish for unequal
charge-to-mass ratios.

For the QD energy balance, $T(x)$ and $S(x)$ denote the tensor
luminosity and the additional luminosity
$\mathcal F_{s+v}=\mathcal F_s+\mathcal F_v$, respectively, each in
units of $\mathcal F_0x^5$. We write
\begin{align}
E&=-\frac{\mu_r x}{2}(1+\varepsilon_1x+\varepsilon_2x^2+\cdots),
\label{eq:qd-energy}\\
 \mathcal F_T&=\mathcal F_0x^5 T(x),
\label{eq:qd-tensor-flux}\\
 T(x)&=1+t_1x+t_{3/2}x^{3/2}+t_2x^2+\cdots,
\label{eq:qd-tensor-series}\\
 \mathcal F_{s+v}&=\mathcal F_0x^5 S(x),
\label{eq:qd-additional-flux}\\
 S(x)&=\frac b x+\delta_0+\tau_Dx^{1/2}+\delta_1x+\cdots,
\label{eq:qd-flux}\\
 \delta_0&=\frac{\mathcal H-96}{96},
\label{eq:qd-delta0}\\
 C_Q&=1+\delta_0,\qquad
 k_Q=2\varepsilon_1-\frac{t_1+\delta_1^{(b=0)}}{C_Q}.
\label{eq:finite-Q-defs}
\end{align}
The binding-energy expansion uses $\varepsilon_1$ from Eq.~\eqref{eq:energy}
at 1PN and $\varepsilon_2$ from Eq.~\eqref{eq:complete-energy} at 2PN.
The corresponding coefficients in the tensor luminosity are $t_1$
[Eq.~\eqref{eq:tensor-coeff-compact}] and $t_2$
[Eq.~\eqref{eq:complete-tensor-flux}]. In $S(x)$,
Eq.~\eqref{eq:b} expresses the dipole strength $b$ in terms of the charges,
and Eq.~\eqref{eq:total-flux-coefficient} specifies the combination
$\mathcal H$ entering the constant term $\delta_0$.
The dipole tail in Eq.~\eqref{eq:dipole-tail-flux} fixes $\tau_D$,
while the instantaneous $x^6$ luminosity determines $\delta_1$
through Eq.~\eqref{eq:delta1-complete}.
The superscript $(b=0)$ means evaluation at vanishing
leading dipoles.
In this limit $C_Q$ is the leading total quadrupole luminosity in units
of $\mathcal F_0x^5$, and $k_Q$ is the relative 1PN coefficient in
$\dd t/\dd x$. The label $Q$ denotes this finite-quadrupole solution.
We denote its harmonic SPA phase by $\Psi_{m,Q}$ and its normalized
frequency-sweep factor by $\mathcal S_Q$.
Appendix~\ref{app:qd-integration} derives their explicit expressions
\eqref{eq:finite-Q-time-phase} and~\eqref{eq:finite-Q-sweep},
and the Fourier modes used in Sec.~\ref{sec:application-circular-GR}.
The tensor mass-tail coefficient in Eq.~\eqref{eq:qd-tensor-series} is
\begin{equation}
 t_{3/2}=\frac{4\pi}{g}.
 \label{eq:tensor-mass-tail-coefficient}
\end{equation}
The additional-field 1.5PN tensor-amplitude terms are in quadrature
with the leading mode, so their interference contributes no power
at this order. The derivative of the binding energy defines
\begin{equation}
N_E(x)\equiv-\frac{2E'(x)}{\mu_r}
=1+2\varepsilon_1x+3\varepsilon_2x^2+\cdots.
\label{eq:qd-energy-slope}
\end{equation}
The tensor luminosity $\mathcal F_T$ in Eq.~\eqref{eq:qd-tensor-flux}
includes the PN corrections in $T(x)$ [Eq.~\eqref{eq:qd-tensor-series}].
Its leading term $\mathcal F_0x^5$ is the quadrupole luminosity in
Eq.~\eqref{eq:circular-tensor-leading-flux}. With $\mathcal F_{s+v}$
from Eq.~\eqref{eq:qd-additional-flux}, we define the QD expansion parameter
\begin{equation}
 \epsilon_{\rm QD}(x)\equiv\frac{\mathcal F_{s+v}}{\mathcal F_T}
 =\frac{S(x)}{T(x)}.
 \label{eq:qd-luminosity-ratio}
\end{equation}
We apply the QD expansion on frequency intervals satisfying
\begin{equation}
 |\epsilon_{\rm QD}(x)|\ll1,\qquad T(x)>0,\qquad N_E(x)>0.
 \label{eq:qd-condition}
\end{equation}
By energy balance [Eq.~\eqref{eq:waveform-balance-kernel}],
$\dot x=-\mathcal F/E'(x)=2\mathcal F/(\mu_r N_E)$.
For positive outgoing luminosity, $N_E>0$ therefore selects the
increasing-frequency inspiral branch used in our SPA waveform.
The balance kernel through first order in the ratio
$\epsilon_{\rm QD}$ of Eq.~\eqref{eq:qd-luminosity-ratio} is
\begin{align}
\frac{\dd t}{\dd x}
 &=\frac{5GMg^2}{64\nu}x^{-5}K(x),\nonumber\\
 K(x)&=\frac{N_E(x)}{T(x)}
       \left[1-\frac{S(x)}{T(x)}\right]
       +\ord{\epsilon_{\rm QD}^2}.
\label{eq:qd-kernel}
\end{align}
Because $S$ contains $b/x$, the tensor tail and the 2PN tensor flux
contribute at relative orders $x^{1/2}$ and $x$, respectively, in
the terms linear in $b$. Truncating $T$ at $1+t_1x$ would discard
those contributions.

We write the retained kernel as
$K=\sum_{j\in\{-1,0,1/2,1\}}a_jx^j$.
The coefficient $a_j$ multiplies the indicated power $x^j$; explicitly,
\begin{align}
a_{-1}&=-b,\nonumber\\
a_0&=1-\delta_0-2b(\varepsilon_1-t_1),\nonumber\\
a_{1/2}&=2bt_{3/2}-\tau_D,\nonumber\\
a_1&=2\varepsilon_1-t_1-\delta_1-2\delta_0(\varepsilon_1-t_1)\nonumber\\
&-b(3\varepsilon_2-4\varepsilon_1t_1+3t_1^2-2t_2).
\label{eq:qd-kernel-coefficients}
\end{align}
We denote the harmonic Fourier phase of Eq.~\eqref{eq:spa-harmonics}
in the QD regime by $\Psi_{m,\rm QD}(f)$. As for the DD phase in
Eq.~\eqref{eq:SPA}, we evaluate $t$ and $\Phi$ at the stationary
point $x_m$. Substituting the QD solutions for $t(x_m)$ and $\Phi(x_m)$
derived in Appendix~\ref{app:qd-integration} into Eq.~\eqref{eq:spa-harmonics}
gives
\begin{align}
\Psi_{m,\rm QD}(f)={}&2\pi ft_c-m\Phi_c-\frac\pi4\nonumber\\
 &+\frac{3mg}{256\nu}x_m^{-5/2}
 \biggl[-\frac{4b}{7x_m}+a_0\nonumber\\
 &+\frac{10}{7}a_{1/2}x_m^{1/2}
                   +\frac{20}{9}a_1x_m\biggr].
\label{eq:qd-phase}
\end{align}
The half-PN term in the phase bracket is
\begin{equation}
 \frac{10}{7}a_{1/2}
 =-\frac{10}{7}\tau_D+\frac{20}{7}bt_{3/2}.
\end{equation}
The first term is the direct scalar/electric
dipole tail, while the second comes from the leading
dipole flux multiplying the tensor tail in the reciprocal
total flux. Substituting $\tau_D=2\pi b/g$ and
$t_{3/2}=4\pi/g$ gives
$10 a_{1/2}/7=60\pi b/(7g)$.

The tensor baseline $\mathcal F_T=\mathcal F_0x^5$ and
$E'=-\mu_r/2$ give
$\dot\Omega=96\nu x^{11/2}/(5G^2M^2g^3)$.
Inserting this sweep into Eq.~\eqref{eq:spa-sweep-amplitude}
gives the leading QD Fourier-amplitude scale
\begin{equation}
 \mathcal A_{0,\mathrm{QD},m}
 =\sqrt{\frac{5\pi}{12m}}\,
 \frac{G^2M^2\sqrt\nu\,g^{3/2}}{D_L}x_m^{-7/4}.
 \label{eq:qd-leading-sweep}
\end{equation}
We expand the square root at fixed conservative parameters through
first order in the additional radiation:
\begin{equation}
 \sqrt K=\sqrt{\frac{N_E}{T}}
       -\frac{S}{2}\sqrt{\frac{N_E}{T^3}}+\ord{S^2}.
\end{equation}
Here $\ord{S^2}$ is the formal radiative grading followed by PN truncation.
The $b/x$ term requires the prefactor multiplying $S$ through $x^2$,
hence $N_E,T$ through 2PN. Linearizing in the full $K-1$ would discard
products that are first order in additional radiation.
We denote the amplitude factor in Eq.~\eqref{eq:spa-sweep-amplitude},
evaluated with the QD frequency sweep, by $\mathcal A_{\mathrm{sw,QD},m}$.
Factoring out its leading value from Eq.~\eqref{eq:qd-leading-sweep}
defines the normalized sweep factor $\mathcal S_{\rm QD}$ through
\begin{align}
\mathcal A_{\mathrm{sw,QD},m}
 &=\mathcal A_{0,\mathrm{QD},m}\mathcal S_{\rm QD}(x_m),\nonumber\\
 \mathcal S_{\rm QD}(x)
 &=1-\frac b{2x}+q_0+q_{1/2}x^{1/2}+q_1x,
\label{eq:qd-sweep-m}
\end{align}
where the corrections $q_0$, $q_{1/2}$, and $q_1$ to the sweep
amplitude are, to first order in the additional radiation fraction,
\begin{align}
q_0={}&-\frac{\delta_0}{2}
        -\frac b2\left(\varepsilon_1-\frac32t_1\right),\nonumber\\
 q_{1/2}={}&-\frac{\tau_D}{2}+\frac34bt_{3/2},\nonumber\\
 q_1={}&\varepsilon_1-\frac{t_1}{2}-\frac{\delta_1}{2}
       -\frac{\delta_0}{2}\left(\varepsilon_1-\frac32t_1\right)\nonumber\\
 &-\frac b2\biggl(\frac32\varepsilon_2-\frac12\varepsilon_1^2-\frac32\varepsilon_1t_1
 +\frac{15}{8}t_1^2-\frac32t_2\biggr).
\label{eq:qd-sweep-coefficients}
\end{align}
In particular, $q_1$ contains the promoted term $3bt_2/4$,
while $q_{1/2}$ contains $3bt_{3/2}/4$.
In the GR limit, $q_1=\varepsilon_1-t_1/2=743/672+11\nu/8$.
No separate substitution for these coefficients is made when the
source amplitudes are multiplied by the sweep below.
Substituting the mass-tail coefficients from Eqs.~\eqref{eq:dipole-tail-flux}
and~\eqref{eq:tensor-mass-tail-coefficient} into Eqs.~\eqref{eq:qd-kernel-coefficients}
and~\eqref{eq:qd-sweep-coefficients} gives $a_{1/2}=6\pi b/g$ and
$q_{1/2}=2\pi b/g$.

The complete additional-flux Fourier amplitude is most compact in
spin-weighted spherical modes. This also displays the fifth and sixth
harmonics generated by the $b/x$ order shift. We fix the observer azimuth
to zero and define
\begin{equation}
 Y^{\pm}_{\ell m}(\iota)
 ={}_{-2}Y_{\ell m}(\iota,0)
       \mathbin{\pm}(-1)^\ell{}_{-2}Y_{\ell,-m}(\iota,0).
\label{eq:polarization-angular-harmonics}
\end{equation}
The spin-weighted harmonics at zero observer azimuth have the explicit form
\begin{align}
{}_{-2}Y_{\ell m}(\iota,0)={}&
 \sqrt{\frac{(2\ell+1)(\ell+m)!(\ell-m)!}
 {4\pi(\ell+2)!(\ell-2)!}}\nonumber\\*
 &\times\sum_{j=j_-}^{j_+}(-1)^{\ell+m-j}
 \binom{\ell+2}{j}\binom{\ell-2}{j-m-2}\nonumber\\*
 &\times\left(\cos\frac\iota2\right)^{2j-m-2}
 \left(\sin\frac\iota2\right)^{2\ell+m+2-2j}.
\label{eq:explicit-spin-minus-two}
\end{align}
Here $\ell\geq2$, $|m|\leq\ell$, $j$ is an integer,
$j_-=\max(0,m+2)$,
$j_+=\min(\ell+2,\ell+m)$, and the binomials have their factorial
meaning. Substitution at $\pm m$ into
Eq.~\eqref{eq:polarization-angular-harmonics} gives, for example,
\begin{align}
(Y^+_{22},Y^-_{22})&=\sqrt{\frac5{16\pi}}(1+\cos^2\iota,2\cos\iota).
\label{eq:angular-Y22}
\end{align}
These signs and normalizations reproduce the leading polarization
factors in Eqs.~\eqref{eq:tensor-polarization-zero}--\eqref{eq:tensor-polarization-cross-zero}.
We define the dimensionless source-mode amplitude $H_{\ell m}$ by
\begin{equation}
h_{\ell m}=-8\sqrt{\frac\pi5}\frac{G\mu_r x}{D_L}
             e^{-im\Phi}H_{\ell m}(x).
\label{eq:normalized-source-modes}
\end{equation}
Through relative 1PN order, the dimensionless mode amplitude is
$H_{\ell m}(x)=K_{\ell m}x^{p_{\ell m}}(1+k_{\ell m}x+\cdots)$.
Table~\ref{tab:complete-modes} lists these constants and powers.
The exponent $p_{\ell m}$ measures the leading amplitude order relative
to the Newtonian $(2,2)$ mode. Equation~\eqref{eq:normalized-source-modes}
factors out the leading power of $x$ in $h_{22}$, so at Newtonian
order $H_{22}=1$ and $p_{22}=0$. The exponent is distinct from the
orbital momentum $p$ in Sec.~\ref{sec:conservative}. The instantaneous $(2,2)$ amplitude is
$H_{22}|_{\rm inst}=1+k_{22}x+z_{22}x^2+\cdots$; the overall physical
strain has the negative leading $(2,2)$ amplitude in
Eq.~\eqref{eq:tensor-h22}. Equation~\eqref{eq:tensor-mode-coefficient}
gives $k_{22}$, and Appendix~\ref{app:complete-2pn} gives $z_{22}$
and the other required $k_{\ell m}$.

Scattering by the mass monopole contributes a tail term
$K_{\ell m}x^{p_{\ell m}}\theta_{\ell m}(x)x^{3/2}$ to $H_{\ell m}$,
at relative 1.5PN order. We keep the logarithmic phase correction in
the complex mode amplitude. For a fixed radiative-coordinate time scale
$b_0$, the same logarithmic function $L_{\rm tail}(x)$ enters the
phase of each mode through the imaginary part of $\theta_{\ell m}(x)$,
\begin{align}
L_{\rm tail}(x)&=\ln(4b_0\Omega)+\gamma_{\rm E}-\frac{11}{12},\nonumber\\
 \theta_{\ell m}(x)&=\theta^0_{\ell m}+\frac{2im}{g}L_{\rm tail}(x),
 \qquad \Omega=\frac{x^{3/2}}{GMg}.
\label{eq:source-mode-mass-tail}
\end{align}
Here $\gamma_{\rm E}$ is the Euler--Mascheroni constant,
and $\theta^0_{\ell m}$ is the constant mass-monopole tail
coefficient. Table~\ref{tab:complete-modes} lists the product
$g\theta^0_{\ell m}$.
The $(2,1)$ entry is a current-moment tail; the $(2,2)$, $(3,3)$,
and $(3,1)$ entries are mass-moment tails with different constants.
For example, $\theta_{22}=2\pi/g+4iL_{\rm tail}/g$. Keeping this logarithm is
necessary under the same $b/x$ counting as the real tail amplitude.
The convention $b_0=GM$ is used by the numerical implementation.
A change of radiative time convention must be made in the phase and
amplitude together.

\begin{table*}[t]
\centering
\caption{All modes required by Eqs.~\eqref{eq:complete-fourier-polarizations} and~\eqref{eq:complete-fourier-cross}.
The leading normalized source mode scales as
$K_{\ell m}x^{p_{\ell m}}$, and $P_5=1-5\nu+5\nu^2$.
The last column lists $g\theta^0_{\ell m}$, the scaled constant part
of the tail coefficient in Eq.~\eqref{eq:source-mode-mass-tail}. A dash denotes a correction beyond relative 1PN even after the
$b/x$ promotion, not a vanishing coefficient.}
\label{tab:complete-modes}
\begin{tabular}{|c|c|c|c|c|}
\hline
$(\ell,m)$ & $p_{\ell m}$ & $K_{\ell m}$ & $k_{\ell m}$ & $g\theta^0_{\ell m}$\\
\hline
$(2,2)$ & $0$ & $1$ & Eq.~\eqref{eq:tensor-mode-coefficient} & $2\pi$\\
$(2,1)$ & $1/2$ & $i\Delta_m/3$ & Eq.~\eqref{eq:complete-mode-21} & $\pi-i(1/2+2\ln2)$\\
$(3,3)$ & $1/2$ & $-3i\sqrt{15/14}\,\Delta_m/4$ & Eq.~\eqref{eq:complete-mode-33} & $3\pi+i[-21/5+6\ln(3/2)]$\\
$(3,1)$ & $1/2$ & $i\Delta_m/(12\sqrt{14})$ & Eq.~\eqref{eq:complete-mode-31} & $\pi-i(7/5+2\ln2)$\\
$(3,2)$ & $1$ & $5(1-3\nu)/(3\sqrt{35})$ & Eq.~\eqref{eq:complete-mode-32} & ---\\
$(4,2)$ & $1$ & $\sqrt5(1-3\nu)/63$ & Eq.~\eqref{eq:complete-mode-42} & ---\\
$(4,4)$ & $1$ & $-8\sqrt{5/7}(1-3\nu)/9$ & Eq.~\eqref{eq:complete-mode-corrections} & ---\\
$(4,3)$ & $3/2$ & $9i\Delta_m(2\nu-1)/(4\sqrt{70})$ & --- & ---\\
$(4,1)$ & $3/2$ & $-i\Delta_m(2\nu-1)/(84\sqrt{10})$ & --- & ---\\
$(5,5)$ & $3/2$ & $-625i\Delta_m(2\nu-1)/(96\sqrt{66})$ & --- & ---\\
$(5,3)$ & $3/2$ & $9i\sqrt{3/110}\,\Delta_m(2\nu-1)/32$ & --- & ---\\
$(5,1)$ & $3/2$ & $-i\Delta_m(2\nu-1)/(288\sqrt{385})$ & --- & ---\\
$(5,4)$ & $2$ & $-32P_5/(9\sqrt{165})$ & --- & ---\\
$(5,2)$ & $2$ & $2P_5/(27\sqrt{55})$ & --- & ---\\
$(6,6)$ & $2$ & $54P_5/(5\sqrt{143})$ & --- & ---\\
$(6,4)$ & $2$ & $-128\sqrt{2/39}\,P_5/495$ & --- & ---\\
$(6,2)$ & $2$ & $2P_5/(297\sqrt{65})$ & --- & ---\\
\hline
\end{tabular}
\end{table*}

To compute the QD Fourier amplitude through relative 1PN order, we
retain terms linear in the additional scalar and Maxwell radiation.
We introduce $\epsilon_{\rm rad}$ to track these terms in the product
of the source mode and the frequency-sweep factor,
\begin{equation}
 \mathcal F=\mathcal F_T+\epsilon_{\rm rad}\mathcal F_{s+v},\qquad
 H_{\ell m}=H^C_{\ell m}+\epsilon_{\rm rad}H^X_{\ell m}.
\label{eq:radiative-grading}
\end{equation}
We keep the conservative couplings fixed and set $\epsilon_{\rm rad}=1$
after expansion. $H^C_{\ell m}$ contains the conservative sources and
ordinary mass tails. For example, multiplying the $(2,2)$ tail by
the sweep term $-b/(2x)$ gives $-b\theta_{22}x^{1/2}/2$, which is
linear in the additional radiation. The nonlinear radiative and
radiation-reaction terms from the additional fields in $H^X_{\ell m}$
start at 1.5PN. Their direct contribution is beyond relative 1PN,
and their product with $b/x$ is quadratic in $\epsilon_{\rm rad}$.

The dimensionless mode amplitudes $\mathcal B_{\ell m}(x)$ enter
the Fourier polarizations in Eqs.~\eqref{eq:complete-fourier-polarizations}
and~\eqref{eq:complete-fourier-cross} below. Multiplying $H_{\ell m}$
from Eq.~\eqref{eq:normalized-source-modes} by the sweep factor
$\mathcal S_{\rm QD}$ from Eq.~\eqref{eq:qd-sweep-m} and retaining
the orders specified above, we obtain
\begin{align}
\mathcal B_{22}={}&1-\frac b{2x}+q_0-\frac b2 k_{22}
 \!+\!\left(q_{1/2}-\frac b2\theta_{22}\right)x^{1/2}\nonumber\\
 &+\left[q_1+k_{22}(1+q_0)-\frac b2z_{22}\right]x,\nonumber\\
 \mathcal B_{\ell m}\big|_{p_{\ell m}=1/2}={}&K_{\ell m}\biggl[-\frac b{2\sqrt x}
 \!+\!\left(1+q_0-\frac b2k_{\ell m}\right)\sqrt x\nonumber\\
 &+\left(q_{1/2}-\frac b2\theta_{\ell m}\right)x\biggr],\nonumber\\
 \mathcal B_{\ell m}\big|_{p_{\ell m}=1}={}&K_{\ell m}\left[-\frac b2
              +\left(1+q_0-\frac b2k_{\ell m}\right)x\right],\nonumber\\
 \mathcal B_{\ell m}\big|_{p_{\ell m}=3/2}={}&-\frac b2K_{\ell m}\sqrt x,\nonumber\\
 \mathcal B_{\ell m}\big|_{p_{\ell m}=2}={}&-\frac b2K_{\ell m}x.
\label{eq:complete-spectral-modes}
\end{align}
Here $K_{\ell m}$ and $p_{\ell m}$ are given in
Table~\ref{tab:complete-modes}.
The $-bz_{22}x/2$ term uses the coupled-theory 2PN $(2,2)$ mode
coefficient $z_{22}$ in Eq.~\eqref{eq:complete-tensor-quadrupole}.
The same $z_{22}$ enters $t_2$ and $q_1$; their combined
contribution to $\mathcal B_{22}$ is $bz_{22}x$.

Since the time-domain modes have phase $e^{-im\Phi}$, their
complex conjugates supply the stationary contributions at $f>0$
for $\widetilde h(f)=\int h(t)e^{-2\pi ift}\dd t$.
We sum over the set $\mathbb M$ of mode pairs $(\ell,m)$ in
Table~\ref{tab:complete-modes}. With a superscript $*$ denoting
complex conjugation, the two Fourier polarizations are
\begin{align}
 \begin{aligned}[b]
 \widetilde h_+(f)={}&-2\sqrt{\frac\pi5}\sum_{m=1}^{6}
 \mathcal A_{0,\mathrm{QD},m}e^{-i\Psi_{m,\rm QD}}\\
 &\times\sum_{\ell:(\ell,m)\in\mathbb M}
           Y^+_{\ell m}\mathcal B_{\ell m}(x_m)^*,
 \end{aligned}
 \label{eq:complete-fourier-polarizations}\\
 \begin{aligned}[b]
 \widetilde h_\times(f)={}&2i\sqrt{\frac\pi5}\sum_{m=1}^{6}
 \mathcal A_{0,\mathrm{QD},m}e^{-i\Psi_{m,\rm QD}}\\
 &\times\sum_{\ell:(\ell,m)\in\mathbb M}
           Y^-_{\ell m}\mathcal B_{\ell m}(x_m)^*.
 \end{aligned}
 \label{eq:complete-fourier-cross}
\end{align}
Here $x_m=(2\pi GMgf/m)^{2/3}$,
$\Psi_{m,\rm QD}$ is Eq.~\eqref{eq:qd-phase}, and
$\mathcal A_{0,\mathrm{QD},m}$ is Eq.~\eqref{eq:qd-leading-sweep}.
For each row of Table~\ref{tab:complete-modes}, $p_{\ell m}$ selects
the expression in Eq.~\eqref{eq:complete-spectral-modes},
$K_{\ell m}$ fixes its leading mode factor, and $k_{\ell m}$ gives
the 1PN source correction where retained. For modes with a tail term,
we use the full coefficient $\theta_{\ell m}(x_m)$ from
Eq.~\eqref{eq:source-mode-mass-tail}, evaluated with the tabulated
constant $g\theta^0_{\ell m}$ and the logarithm at $x_m$.
We insert these quantities into
$\mathcal B_{\ell m}(x_m)$ and use its complex conjugate in the
$Y^\pm_{\ell m}$-weighted sums of
Eqs.~\eqref{eq:complete-fourier-polarizations} and~\eqref{eq:complete-fourier-cross}.

Because $b/x$ lowers a source power by one, terms beyond $x^2$
cannot contribute through relative 1PN in the stated radiative grading.
For $p_{\ell m}=1$, a tail correction would first contribute at
$x^{3/2}$; for $p_{\ell m}=3/2,2$, a 1PN source correction would
first contribute at $x^{3/2},x^2$, respectively.
These beyond-1PN coefficients are marked by dashes rather than
assumed to vanish.

Summing the powers of the orthogonal tensor modes gives an independent
expression for the 1PN tensor-luminosity coefficient $t_1$ in
Eq.~\eqref{eq:tensor-coeff-compact},
\begin{equation}
t_1=2k_{22}+\frac{155}{112}(1-4\nu).
\label{eq:tensor-mode-flux-check}
\end{equation}
The $(2,2)$ mode contributes $2k_{22}$. The $(2,1)$, $(3,3)$, and
$(3,1)$ modes supply the second term, as derived in
Appendix~\ref{app:radiative-reduction}. Substituting $k_{22}$ from
Eq.~\eqref{eq:tensor-mode-coefficient} recovers Eq.~\eqref{eq:tensor-coeff-compact}.

The coefficients $\varepsilon_2$ from Appendix~\ref{app:conservative-2pn}
and $\delta_1,t_2$ from the radiative moments in
Appendix~\ref{app:complete-2pn} complete both polarizations at the
stated joint order. Since the time-domain polarizations are real,
their Fourier transforms satisfy
$\widetilde h_P(-f)=\widetilde h_P(f)^*$ for $f>0$ and $P=+,\times$.

In the GR limit, $b=\delta_0=\delta_1=0$,
$\varepsilon_1=-3/4-\nu/12$, and
$t_1=-1247/336-35\nu/12$. The retained equations give
\begin{equation}
 \dot x_{\rm GR}=\frac{64\nu}{5GM}x^5
 \left[1-\left(\frac{743}{336}+\frac{11\nu}{4}\right)x\right].
 \label{eq:gr-chirp-one}
\end{equation}
For $m=2$, Eq.~\eqref{eq:qd-phase} reduces in GR to the
stationary-phase Fourier inspiral phase (TaylorF2), truncated
here at relative 1PN:
\begin{align}
\Psi_{\rm GR}(f)={}&2\pi ft_c-2\Phi_c-\frac\pi4\nonumber\\
 &+\frac{3}{128\nu}x_f^{-5/2}
 \left[1+\left(\frac{3715}{756}+\frac{55\nu}{9}\right)x_f\right].
\label{eq:gr-fourier-phase-one}
\end{align}
Its sweep amplitude is
\begin{equation}
 \mathcal A_{\rm sw}^{\rm GR}
 =\mathcal A_0^{\rm GR}
 \left[1+\left(\frac{743}{672}+\frac{11\nu}{8}\right)x_f\right],
 \label{eq:gr-spa-sweep-one}
\end{equation}
where
$\mathcal A_0^{\rm GR}=\sqrt{5/24}(GM_c)^{5/6}
f^{-7/6}/(\pi^{2/3}D_L)$.
Combining this factor with
Eqs.~\eqref{eq:tensor-gr-plus-amplitude}--\eqref{eq:tensor-gr-amplitude-check}
gives the 1PN GR
Fourier amplitudes, including the $(2,2)$ coefficient
$-323/224+451\nu/168$.
Retaining only the leading tensor and dipole fluxes in these
expressions reproduces the leading-dipole waveform of
Ref.~\cite{DeFelice}. The higher evaluated coefficients above
are required for the present relative-1PN result.

The Einstein--Maxwell limit is obtained by removing the scalar
sector. Then $\Delta_s=\Sigma_s=0$, $g=1-e_Ae_B$, and a difference
$e_A-e_B$ produces an electric dipole.
For two nonextremal RN BHs with equal signed charge-to-mass ratios
$e_A=e_B=e$, $|e|<1$, we have $g=1-e^2>0$ and $b=0$.
The electric quadrupole contributes to $C_Q$. Although the leading
electric dipole vanishes, its 1PN correction is $d_{v1}=e\Delta_m/5$
[Eq.~\eqref{eq:circular-radiative-dipoles}]. For unequal masses its
square contributes to $\delta_1$ in Eq.~\eqref{eq:delta1-complete}.
The coefficients of the finite-quadrupole solution reduce to
\begin{align}
C_Q&=1+\frac{e^2}{4},\qquad
k_{22}=\frac{55\nu-37}{42}-\frac{5}{3g},\nonumber\\
k_Q&=\frac{3360+(5180\nu-637)g+(249-1484\nu)g^2}
            {336g(5-g)}.
\label{eq:RN-equal-charge-coefficients}
\end{align}
For example, these follow from
$\varepsilon_1=-(1+\nu)/12-2/(3g)$,
$t_1=-127/336-35\nu/12-10/(3g)$, and
$\delta_1=e^2[-f_\gamma+139/448-71\nu/48]$ in
Eq.~\eqref{eq:finite-Q-defs}, where
$f_\gamma=(1-2\nu)/6+5/(6g)$.
We evaluate the $m=2$ Fourier phase for comparison with the Schwarzschild
result in Eq.~\eqref{eq:gr-fourier-phase-one}. For the $(2,2)$ mode
amplitude, we combine the RN frequency-sweep factor with the source
correction $k_{22}x_f$, as in the GR calculation following
Eq.~\eqref{eq:gr-spa-sweep-one}. This gives
\begin{align}
\Psi_{2,\rm RN}={}&2\pi ft_c-2\Phi_c-\frac\pi4\nonumber\\
 &+\frac{3g}{128\nu C_Q}x_f^{-5/2}
                 \left(1+\frac{20}{9}k_Qx_f\right),
\label{eq:RN-equal-charge-phase}\\
|\widetilde h_{22,\rm RN}|={}&
4\sqrt{\frac\pi5}\frac{\mathcal A_{0,\mathrm{QD},2}}{\sqrt{C_Q}}
 \left[1+\left(k_{22}+\frac{k_Q}{2}\right)x_f\right].
\label{eq:RN-equal-charge-amplitude}
\end{align}
The positive-frequency coefficient uses the conjugate of the
$e^{-2i\Phi}$ time-domain mode, as in
Eq.~\eqref{eq:complete-fourier-polarizations}.
Through relative 1PN, $k_{22}$ and the sweep correction $k_Q/2$
enter only the $(2,2)$ amplitude. The other modes use their leading
source amplitudes and the common factor $C_Q^{-1/2}$ in
Eq.~\eqref{eq:finite-Q-spectral-modes}.
At $e=0$, $k_Q=743/336+11\nu/4$, and the amplitude coefficient
becomes $-323/224+451\nu/168$, recovering the Schwarzschild formulas.
These expressions require small PN corrections, including
$|k_Qx_f|\ll1$ and $|k_{22}x_f|\ll1$.
At fixed masses, distance, and physical frequency, the leading
phase and amplitude ratios to Schwarzschild are
$g^{-2/3}/C_Q$ and $g^{1/3}/\sqrt{C_Q}$.
Thus equal like-signed charges weaken attraction, slow the leading
sweep, and increase the phase while reducing the spectral amplitude.
Equations~\eqref{eq:RN-equal-charge-phase} and~\eqref{eq:RN-equal-charge-amplitude}
assume $b=0$. For $e_A\ne e_B$, Eq.~\eqref{eq:b} gives
$b=5(e_A-e_B)^2/48>0$. The dipole term $b/x$ in Eq.~\eqref{eq:qd-flux}
then contributes to the frequency sweep and hence to both the Fourier
phase and amplitude. We retain this term as a correction in the
general QD waveform when the additional luminosity is perturbative
[Eq.~\eqref{eq:qd-condition}]. When dipole radiation dominates, we
use the DD phase and sweep in Eqs.~\eqref{eq:SPA} and~\eqref{eq:dipole-SPA-amplitude}.

Charged-binary inspiral waveforms have already been studied in
Refs.~\cite{Gupta:2021rod,Zhang:2026chargedwaveforms}.
The $x^4$ and $x^5$ luminosities in the Einstein--Maxwell limit
agree with Ref.~\cite{Placidi:2026radiation}. For arbitrary $e_A,e_B$
with $g>0$, the instantaneous Maxwell term $\mathcal F_0\delta_1x^6$
from Eq.~\eqref{eq:delta1-complete} agrees, after conversion to our
$x$, with the $N^2$LO vector-flux coefficient supplied in the
ancillary file for Eq.~(73) of that reference.\footnote{In
arXiv:2609.02825v2 the coefficient printed in Eq.~(A1b) is $1/\nu$
times the coefficient in the ancillary file.}
Reference~\cite{Zhang:2026chargedwaveforms} explicitly distinguishes
its retained electric contribution from a complete quadrupole-relative
1PN result.

\section{Angular radiation and null gravitational memory}
\label{sec:leading-memory}

We obtain the secular tensor null displacement
memory through relative 1PN in the DD and controlled QD regimes. The integrated results are
Eqs.~\eqref{eq:circle-memory-integrated-nlo} and~\eqref{eq:memory-QD-final};
the QD result retains first order in additional radiation at fixed
conservative couplings. Equation~\eqref{eq:memory-b0-final} also covers
vanishing leading dipoles with finite additional quadrupole flux.

We write $h_P=h_P^{\rm osc}+h_P^{\rm mem}$ ($P=+,\times$) and
$\Delta h_P=h_P^{\rm mem}(t_{\rm fin})-h_P^{\rm mem}(t_{\rm ini})$
for the memory change between the initial and final retarded times
of a chosen PN inspiral interval; $\dot h_P$ denotes the derivative
of the memory alone.
After a complete radiation episode, memory leaves a permanent
relative displacement of freely falling test masses
\cite{Christodoulou1991,Favata}. The absolute offset and postmerger
memory are outside this inspiral calculation.

The source is the outgoing energy flux per solid angle at infinity.
For an observer in direction $\bm N$, we integrate over emission
directions $\bm N'$, with Cartesian components $N'_i$ and
solid-angle element $\dd\Omega'$. Primes on these angular variables
label emission directions, not derivatives.
The tensor memory between two retarded times is
\cite{Thorne1992,BieriGarfinkle2014}
\begin{equation}
 \Delta h_{ij}^{\rm TT}(\bm N)=\frac{4G}{D_L}
 \int\dd t\int\dd\Omega'\,
 \frac{\dd E_{\rm rad}}{\dd t\dd\Omega'}
 \left[\frac{N'_iN'_j}{1-\bm N'\cdot\bm N}\right]^{\rm TT}.
 \label{eq:memory-integral}
\end{equation}
Here $E_{\rm rad}$ is radiated energy, distinct from the binding
energy $E(x)$, and the TT projection is along $\bm N$. Tensor radiation supplies nonlinear
memory, while scalar and Maxwell stress add matter null memory to
the Einstein-gravity kernel~\cite{BieriGarfinkle2014}.

\subsection{Leading displacement memory}
\label{sec:memory-circular-leading}

For each of the five radiation channels $i$ in
Eqs.~\eqref{eq:leading-dipole-fluxes}--\eqref{eq:leading-fluxes}, we define
$\mathcal P_i(c')\,\dd\Omega'$ as the fraction of its orbit-averaged
luminosity $\mathcal F_i$ emitted into solid angle $\dd\Omega'$ about
$\bm N'$. Here $c'=\cos\theta'$, where $\theta'$ is the angle between
$\bm N'$ and the orbital angular momentum. Writing $E_i$ for the energy radiated in channel $i$, its power per
unit solid angle is
\begin{equation}
 \frac{\dd E_i}{\dd t\dd\Omega'}=\mathcal F_i \mathcal P_i(c'),
 \qquad \int \mathcal P_i\dd\Omega'=1.
\label{eq:memory-angular-distribution}
\end{equation}
The second column of Table~\ref{tab:leading-angular-patterns} lists the
five angular patterns obtained by averaging the leading scalar, transverse
Maxwell, and TT tensor radiation of Sec.~\ref{sec:angular-completion}
over one orbit at fixed $x$. The third column gives the signed weight
$W_i$ with which each channel's radiated energy enters $\Delta h_+$
in Eq.~\eqref{eq:memory-all} after extracting the common factor
$G\sin^2\iota/D_L$.
\begin{center}
\begin{minipage}{\columnwidth}
\makeatletter\def\@captype{table}\makeatother
\centering\small\setlength{\tabcolsep}{1.25pt}
\caption{Normalized leading angular patterns and plus-memory
weights in the polarization basis of
Eqs.~\eqref{eq:tensor-polarizations0}--\eqref{eq:tensor-polarizations}.}
\label{tab:leading-angular-patterns}
\begin{tabular}{|l|l|l|}
\hline
Channel&$\mathcal P_i(c')$&$W_i(\cos\iota)$\\
\hline
Scalar dipole&$3(1-c'^2)/(8\pi)$&$W_{sD}=-1/2$\\
Maxwell dipole&$3(1+c'^2)/(16\pi)$&$W_{vD}=1/4$\\
Tensor quadrupole&$5(1+6c'^2+c'^4)/(64\pi)$&$(17+\cos^2\iota)/24$\\
Scalar quadrupole&$15(1-c'^2)^2/(32\pi)$&$-(3-\cos^2\iota)/4$\\
Maxwell quadrupole&$5(1-c'^4)/(16\pi)$&$-(2+\cos^2\iota)/6$\\
\hline
\end{tabular}
\end{minipage}
\end{center}
The phase-averaged flux from a circular orbit is
axisymmetric about $\bm L_{\rm orb}$. Reflection in the plane spanned
by $\bm N$ and $\bm L_{\rm orb}$ leaves the angular power unchanged
but reverses its cross-memory projection, which therefore vanishes
in this basis. We denote the energy radiated in channel $i$ between the two retarded
times by $\Delta E_i$ [Eq.~\eqref{eq:channel-balance}]. The angular
projection in Appendix~\ref{app:memory-completion} gives
\begin{equation}
 \Delta h_+=\frac{G\sin^2\iota}{D_L}
       \sum_i W_i(\cos\iota)\,\Delta E_i,\qquad
 \Delta h_\times=0 .
 \label{eq:memory-all}
\end{equation}
The part of $\Delta h_+$ sourced by the leading dipoles alone is
\begin{equation}
 \Delta h_+^D=\frac{G\sin^2\iota}{4D_L}
             (\Delta E_{vD}-2\Delta E_{sD}).
 \label{eq:memory-dipole}
\end{equation}
The scalar dipole radiates most strongly in the orbital plane and the
electric dipole along the orbital axis. Their plus-memory weights are
$-1/2$ and $1/4$, respectively (Table~\ref{tab:leading-angular-patterns}).
Differentiating Eq.~\eqref{eq:memory-dipole} gives
$\dot h_+^D\propto\mathcal F_{vD}-2\mathcal F_{sD}$.
In Eq.~\eqref{eq:leading-dipole-fluxes}, the coefficient of $\Delta_v^2$
in $\mathcal F_{vD}$ is twice that of $\Delta_s^2$ in $\mathcal F_{sD}$,
so $\dot h_+^D\propto\Delta_v^2-\Delta_s^2$.
The leading dipole memory therefore cancels when $\Delta_v^2=\Delta_s^2$.
The two dipole luminosities add in the chirp through
$\cD=\Delta_s^2+2\Delta_v^2$ [Eq.~\eqref{eq:radiative-charge-combinations}],
and other channels can still contribute to the memory.

We compare accumulated memories between orbital parameters
$x_{\rm ini}$ and $x_{\rm fin}$, distinct from the Fourier parameter
$x_f$ of Sec.~\ref{sec:fourier-waveform}.
For an uncharged vacuum-GR binary, the tensor channel alone gives
the leading result~\cite{Favata}
\begin{equation}
 \Delta h_+^{\rm GR}=\frac{G\mu_r}{48D_L}(x_{\rm fin}-x_{\rm ini})
          \sin^2\iota(17+\cos^2\iota).
 \label{eq:memory-gr}
\end{equation}
This memory is of leading waveform-amplitude order in GR.
The scalar and Maxwell channels change its angular dependence and
accumulation through the same orbital balance used for the phase.

For the equal-ratio RN pair of
Eqs.~\eqref{eq:RN-equal-charge-coefficients}--\eqref{eq:RN-equal-charge-amplitude},
only the tensor and electric quadrupoles contribute at leading order.
Their luminosity ratio is $e^2/4$ and the released binding energy is
$\mu_r(x_{\rm fin}-x_{\rm ini})/2$.
Using their two weights in Table~\ref{tab:leading-angular-patterns},
\begin{align}
\Delta h_+^{\rm RN}={}&\frac{G\mu_r\sin^2\iota}{48D_LC_Q}
 (x_{\rm fin}-x_{\rm ini})\nonumber\\
 &\times[17+\cos^2\iota-e^2(2+\cos^2\iota)],\qquad
 \Delta h_\times^{\rm RN}=0.
\label{eq:RN-leading-memory}
\end{align}
Here $C_Q=1+e^2/4$ and $x=(GMg\Omega)^{2/3}$, so identical
physical-frequency endpoints imply
$x_{\rm ini,fin}=g^{2/3}x_{\rm ini,fin}^{\rm GR}$.
The factor $g^{2/3}/C_Q$ and the negative electric-quadrupole
projection reduce the leading accumulated plus memory relative to
Schwarzschild. Setting $e=0$ gives Eq.~\eqref{eq:memory-gr}.
This displayed expression is leading order; its relative-1PN
completion is specified below after Eq.~\eqref{eq:memory-b0-final}.
For unequal electric ratios, the leading electric dipole must also
be retained with the channel balance~\eqref{eq:channel-balance}.

The secular, zero-frequency memory considered here is distinct from
the oscillatory electromagnetic memory terms calculated in
Ref.~\cite{Placidi:2026radiation}, whose Sec.~IV explicitly leaves
the DC contribution for future work.
To our knowledge, the balance-consistent secular null memory of
circular RN binaries through the relative-1PN orders specified here
has not previously been given.

For each channel, the radiated energy must use the same orbital
balance as the phase evolution:
\begin{equation}
 \Delta E_i=\int_{x_{\rm ini}}^{x_{\rm fin}}\frac{\mathcal F_i(x)}{\dot x}\dd x
 =-\int_{x_{\rm ini}}^{x_{\rm fin}}E'(x)\frac{\mathcal F_i(x)}{\mathcal F_{\rm tot}(x)}\dd x.
 \label{eq:channel-balance}
\end{equation}
The coefficients $\mathcal L_{Q,T}$, $\mathcal L_{Q,s}$, and
$\mathcal L_{Q,v}$ weight the leading tensor, scalar, and electric
quadrupole powers, respectively. Their sum is $\mathcal L_Q$:
\begin{align}
\mathcal L_Q&=\mathcal L_{Q,T}+\mathcal L_{Q,s}+\mathcal L_{Q,v},
\label{eq:quadrupole-channel-weights}\\
\mathcal L_{Q,T}&=\frac{96}{5},\quad
 \mathcal L_{Q,s}=\frac{16}{5}\Sigma_s^2,\quad
 \mathcal L_{Q,v}=\frac{24}{5}\Sigma_v^2.
\label{eq:quadrupole-channel-components}
\end{align}
Keeping the leading power of each channel gives
$\mathcal F_{\rm tot}=\nu^2x^4(\cD+\mathcal L_Qx)/(3Gg^2)$,
where $\cD=\Delta_s^2+2\Delta_v^2$ is the dipole coefficient
defined in Eq.~\eqref{eq:radiative-charge-combinations}.
With only these leading channel fluxes and $-E'=\mu_r/2$,
the integrated dipole energy is
\begin{equation}
\Delta E_{\rm dip}\equiv\Delta E_{sD}+\Delta E_{vD}
=\frac{\mu_r\cD}{2\mathcal L_Q}
\ln\frac{\cD+\mathcal L_Qx_{\rm fin}}
        {\cD+\mathcal L_Qx_{\rm ini}}.
\label{eq:leading-integrated-dipole-energy}
\end{equation}
It approaches
$\mu_r(x_{\rm fin}-x_{\rm ini})/2$ for $\cD\gg\mathcal L_Qx$, and
$[\mu_r\cD/(2\mathcal L_Q)]\ln(x_{\rm fin}/x_{\rm ini})$
for $\cD\ll\mathcal L_Qx$.
These scalings show why a larger luminosity need not produce
a larger accumulated memory.
This leading-channel illustration is not uniformly 1PN accurate
across the dipole--quadrupole transition. The higher-order memory
below uses the corresponding PN balance.

\subsection{Angular source through dipole-relative 1PN}
\label{sec:angular-completion}

To obtain the secular memory from the angular power, we differentiate
Eq.~\eqref{eq:memory-integral} and project onto the observer's
polarization tensors. We use $\zeta_N=\bm N'\cdot\bm N$ for the direction cosine of
the emitted radiation relative to the line of sight and $\zeta$ for
its azimuth measured from the plus-polarization axis. With
$\dd\mathcal F/\dd\Omega'=\dd E_{\rm rad}/(\dd t\,\dd\Omega')$,
the rate is
\begin{align}
\begin{pmatrix}\dot h_+\\\dot h_\times\end{pmatrix}
 =\frac{2G}{D_L}\int\dd\Omega'\,(1+\zeta_N)
 \begin{pmatrix}\cos2\zeta\\\sin2\zeta\end{pmatrix}
 \frac{\dd\mathcal F}{\dd\Omega'}.
\label{eq:memory-rate-nlo}
\end{align}
We average the angular source over the orbital phase at fixed $x$
and integrate the projected rate along the same inspiral as the
Fourier waveform. The phase average retains interference between
moments with a common orbital harmonic.

The scalar contribution to the memory rate in Eq.~\eqref{eq:memory-rate-nlo}
comes from the power emitted per unit solid angle in direction $\bm N'$.
To compute it, we expand the scalar news, the retarded-time derivative
of the radiative scalar field, as
$\dot\chi_{\rm rad}=-(G/D_L)(\mathcal N_0+\mathcal N_{1/2}+\mathcal N_1)$
through 1PN order relative to the leading dipole.
Here $\mathcal N_0$ is the leading dipole term, $\mathcal N_{1/2}$ is
the leading quadrupole term, and $\mathcal N_1$ contains both the
1PN dipole correction $\delta\ddot{\bm D}_s$ and the leading octupole.
In terms of the scalar moments, these three contributions are
\begin{align}
 \mathcal N_0&=N'_i\ddot D_{s0}^i,\\
 \mathcal N_{1/2}&=\frac{1}{2}N'_iN'_j\Psi_{ij}^{(3)},\\
 \mathcal N_1&=N'_i(\delta\ddot D_s)^i+\frac{1}{6}N'_iN'_jN'_k\Psi_{ijk}^{(4)}.
\end{align}
Here $\Psi_{ij}$ is the scalar quadrupole of
Eq.~\eqref{eq:channel-quadrupole-moments}, and the leading scalar
octupole is
\begin{align}
\Psi_{ijk}&=\mu_r B_{\alpha} r_{\langle i}r_jr_{k\rangle}.
\label{eq:leading-scalar-octupole}
\end{align}
Expanding the scalar angular power
$D_L^2\dot\chi_{\rm rad}^2/(4\pi G)$ through the same order gives
\begin{equation}
 \frac{\dd\mathcal F_s}{\dd\Omega'}=
 \frac G{4\pi}\left[\mathcal N_0^2+2\mathcal N_0\mathcal N_{1/2}
          +\mathcal N_{1/2}^2+2\mathcal N_0\mathcal N_1\right].
 \label{eq:scalar-pattern-nlo}
\end{equation}
At fixed harmonic separation, the 1PN correction to the
dipole acceleration in channel $\sigma=s,v$ is
\begin{equation}
\delta\ddot{\bm D}_\sigma
=\lambda_\sigma\Delta_\sigma\bm a_{1\rm PN}
 +\left.\frac{\dd^2}{\dd t^2}
 (\bm D_\sigma-\bm D_{\sigma0})\right|_{\bm a=\bm a_N}.
\label{eq:memory-dipole-acceleration-correction}
\end{equation}
The first term accounts for the 1PN orbital acceleration of the leading
dipole, where $\bm a_{1\rm PN}$ is the 1PN part of
$-r\Omega^2\bm n$ from Eq.~\eqref{eq:energy}. The second differentiates
the explicit 1PN source in Eqs.~\eqref{eq:circular-scalar-dipole}
and~\eqref{eq:circular-vector-dipole} with Newtonian motion.
After conversion to $x$, the term proportional to $d_{\sigma1}x$
in Eq.~\eqref{eq:circular-radiative-dipoles} includes both contributions.

For the Maxwell contribution to Eq.~\eqref{eq:memory-rate-nlo},
we use the radiative part of the electric field $E_i^{\rm G}=F_{i0}^{\rm G}$,
written as $E_i^{\rm G,rad}=P_{ij}(\mathcal E_0^j+\mathcal E_{1/2}^j+
\mathcal E_1^j)/D_L$. Here $P_{ij}=\delta_{ij}-N'_iN'_j$ projects
transverse to the emission direction $\bm N'$ [Eq.~\eqref{eq:tensor-tt-projector}].
Before projection, $\mathcal E_0^i$ is the leading electric dipole term
and $\mathcal E_{1/2}^i$ is the electric quadrupole term at relative
0.5PN. At relative 1PN, $\mathcal E_1^i$ contains the corrected dipole,
the electric octupole, and the magnetic quadrupole. In terms of the
source moments, we have
\begin{align}
 \mathcal E_0^i&=\ddot D_{v0}^i,\qquad
 \mathcal E_{1/2}^i=\frac{1}{2}N'_j Q_{ij}^{(3)},
 \label{eq:memory-electric-dipole-quadrupole-amplitudes}\\
 \mathcal E_1^i&=(\delta\ddot D_v)^i+\frac{1}{6}N'_jN'_k Q_{ijk}^{(4)}
            -\frac{1}{3}\epsilon_{iab}N'_aN'_j\mathcal M_{bj}^{(3)},
 \label{eq:memory-electric-amplitude-1pn}\\
 Q_{ijk}&=\sqrt G\mu_r B_{e} r_{\langle i}r_jr_{k\rangle},
\label{eq:leading-electric-octupole}\\
 \mathcal M_{ij}&=\sqrt G\mu_r B_{e} r_{\langle i}h_{j\rangle},\qquad
 \bm h=\bm r\times\bm v.
\label{eq:leading-magnetic-quadrupole}
\end{align}
Here $Q_{ij}$ is given in
Eq.~\eqref{eq:channel-quadrupole-moments}; $Q_{ijk}$ and
$\mathcal M_{ij}$ are the Gaussian electric octupole and magnetic
quadrupole, and $\bm h$ is the specific kinetic angular momentum.
We retain the magnetic quadrupole; the leading magnetic dipole
is constant on a Newtonian orbit.
For $\sigma=v$, Eq.~\eqref{eq:memory-dipole-acceleration-correction}
includes the field-source term of Eq.~\eqref{eq:maxwell-bulk-dipole}.
We write $\bm{\mathcal E}_j$ for the vector with Cartesian components
$\mathcal E_j^i$ defined in Eqs.~\eqref{eq:memory-electric-dipole-quadrupole-amplitudes}
and~\eqref{eq:memory-electric-amplitude-1pn}, with $j=0,1/2,1$.
For any two such vectors, $\bm uP\bm v=u_iP_{ij}v_j$ denotes
their contraction with the transverse projector.
Squaring the transverse electric field and retaining terms
through relative 1PN gives the Maxwell angular power
\begin{equation}
 \frac{\dd\mathcal F_v}{\dd\Omega'}=\frac1{4\pi}
 [\bm{\mathcal E}_0P\bm{\mathcal E}_0+2\bm{\mathcal E}_0P\bm{\mathcal E}_{1/2}
       +\bm{\mathcal E}_{1/2}P\bm{\mathcal E}_{1/2}+2\bm{\mathcal E}_0P\bm{\mathcal E}_1].
 \label{eq:vector-pattern-nlo}
\end{equation}
Only the Newtonian mass quadrupole $I_{ij}^{\rm N}=\mu_r S_{ij}$
of Sec.~\ref{sec:tensor-waveform} is needed for the tensor power at
this order. With the TT projection along $\bm N'$,
\begin{equation}
 \frac{\dd\mathcal F_T}{\dd\Omega'}=
 \frac G{8\pi}(I_{ij}^{\mathrm{N}(3),\mathrm{TT}})^2.
 \label{eq:tensor-pattern-nlo}
\end{equation}
In Eqs.~\eqref{eq:scalar-pattern-nlo} and~\eqref{eq:vector-pattern-nlo},
the first term in each bracket is the leading dipole square ($x^4$).
The second is the dipole--quadrupole interference ($x^{9/2}$),
which averages to zero over a circular period. The third and fourth
terms are the quadrupole square and the interference of the leading
dipole with the relative-1PN amplitude, respectively. Both scale as
$x^5$, as does the tensor quadrupole power in Eq.~\eqref{eq:tensor-pattern-nlo}.
At $x^5$, parts of the dipole--octupole
and electric-dipole--magnetic-quadrupole interferences survive that
average. They integrate to zero in the total luminosity, but their
angular dependence contributes to the projected memory.
The octupole and magnetic-quadrupole squares first enter at $x^6$.
Section~\ref{sec:memory-circular-pn} includes the additional sources
and propagation tails required for QD memory.

\subsection{Secular memory through relative 1PN}
\label{sec:memory-circular-pn}
\label{sec:memory-qd-full}
In a DD interval, orbital energy loss is dominated by
$\mathcal F_D=\mathcal F_{sD}+\mathcal F_{vD}$, the sum of the leading
scalar and electric dipole luminosities in Eq.~\eqref{eq:leading-dipole-fluxes}.
We define $\mathscr T_j$ and $\mathscr R_j$ by applying the plus-memory
projection~\eqref{eq:memory-rate-nlo} to the orbit-averaged angular
powers. After extracting $\nu^2/(D_Lg^2)$ from $\dot h_+$,
$\mathscr T_j$ is the coefficient of $x^{5+j}$ from tensor radiation,
and $\mathscr R_j$ is the coefficient of $x^{4+j}$ from scalar and
Maxwell radiation together. The full expansion appears below in
Eq.~\eqref{eq:memory-rate-qd-plus}. Through $x^5$ it involves only
$\mathscr T_0$ and $\mathscr R_0$ from
Eq.~\eqref{eq:memory-leading-projection-coefficients} and
$\mathscr R_1=\mathscr R_{s1}+\mathscr R_{v1}$ from
Eq.~\eqref{eq:memory-R01}. At this order the rate is
\begin{equation}
 \dot h_+=\frac{\nu^2}{D_Lg^2}
       [\mathscr R_0x^4+(\mathscr T_0+\mathscr R_1)x^5],
 \qquad\dot h_\times=0.
 \label{eq:circle-memory-complete}
\end{equation}
The cross rate vanishes by reflection symmetry in the basis of
Sec.~\ref{sec:memory-circular-leading}.
The coefficient $\mathscr R_1$ includes the scalar dipole--octupole
and electric dipole--octupole/magnetic-quadrupole interferences.
Their sky integrals vanish, but their memory projections do not.
For $\cD>0$ in the controlled DD interval of
Sec.~\ref{sec:fourier-waveform}, division by the chirp gives the full DD memory through relative 1PN,
\begin{align}
\Delta h_+^{\rm D}={}&\frac{3G\mu_r}{2D_L\cD}\biggl[
 \mathscr R_0(x_{\rm fin}-x_{\rm ini})\nonumber\\
 &+\frac{\mathscr T_0+\mathscr R_1-\lambda\mathscr R_0}{2}
          (x_{\rm fin}^2-x_{\rm ini}^2)\biggr].
\label{eq:circle-memory-integrated-nlo}
\end{align}
Here $\lambda=\mathcal H/(5\cD)-2\varepsilon_1$, with $\mathcal H$
given in Eq.~\eqref{eq:total-flux-coefficient}.
The order here is measured relative to the leading dipole power.
If $\Delta_v^2=\Delta_s^2$ with $\cD>0$, its plus-memory projection
$\mathscr R_0$ vanishes: the displayed quadratic endpoint term is then
the first possible nonzero increment. Relative accuracy with respect
to that increment would require higher orders. The DD expansion also
loses validity as $\cD\to0$ at fixed $x$.

For QD memory through relative 1PN, higher angular-source orders
are required: the factor $b/x$ in the balance kernel
\eqref{eq:qd-kernel} promotes the tensor source at relative 2PN,
and the additional fields are needed through absolute order $x^6$.
This includes angular interferences absent from the total luminosity.
In particular, scalar and electric moments of ranks four and five
are needed for quadrupole--rank-four and dipole--rank-five products.
For $\ell=4,5$, their leading source definitions are
\begin{align}
\Psi_{i_1\cdots i_\ell}
 & =\sum_{I=A,B}m_I\ah_I
       x_I^{\langle i_1}\cdots x_I^{i_\ell\rangle},
\label{eq:memory-leading-higher-scalar-source}\\
Q_{i_1\cdots i_\ell}
 & =\sum_{I=A,B}\qG{I}
       x_I^{\langle i_1}\cdots x_I^{i_\ell\rangle}.
\label{eq:memory-leading-higher-electric-source}
\end{align}
Appendix~\ref{app:memory-completion} evaluates these moments and
their contributions to the memory projections.
We retain first order in $\epsilon_{\rm rad}$, defined in
Eq.~\eqref{eq:radiative-grading}, at fixed conservative couplings.

Including the higher orders required for QD memory, we obtain
the orbit-averaged rate
\begin{subequations}
\label{eq:memory-rate-qd-full}
\begin{align}
\dot h_+={}&\frac{\nu^2}{D_Lg^2}x^5
 \biggl[\mathscr T_0+\mathscr T_1x
       +\mathscr T_{3/2}x^{3/2}+\mathscr T_2x^2\nonumber\\
 &+\epsilon_{\rm rad}\left(
       \frac{\mathscr R_0}{x}+\mathscr R_1
       +\mathscr R_{3/2}x^{1/2}+\mathscr R_2x\right)\biggr],
 \label{eq:memory-rate-qd-plus}\\
 \dot h_\times={}&0.
 \label{eq:memory-rate-qd-cross}
\end{align}
\end{subequations}
The dependence on $\iota$ is included in $\mathscr T_j,\mathscr R_j$;
there is no additional overall $\sin^2\iota$ in this equation.
In particular,
\begin{align}
\mathscr T_0&=\frac4{15}\sin^2\iota(17+\cos^2\iota),\nonumber\\
 \mathscr R_0&=\frac16\sin^2\iota(\Delta_v^2-\Delta_s^2),\nonumber\\
 \mathscr T_{3/2}&=t_{3/2}\mathscr T_0,
 \qquad \mathscr R_{3/2}=\frac{2\pi}{g}\mathscr R_0.
\label{eq:memory-leading-projection-coefficients}
\end{align}
Here $t_{3/2}$ is the mass-tail coefficient of
Eq.~\eqref{eq:tensor-mass-tail-coefficient}.
The remaining additional-field coefficients $\mathscr R_1,\mathscr R_2$
are given in Eqs.~\eqref{eq:memory-R01}--\eqref{eq:memory-R2};
$\mathscr T_1,\mathscr T_2$ are given in
Eqs.~\eqref{eq:memory-T01} and~\eqref{eq:memory-T2}.
We expand the ratio of the normalized binding-energy derivative
$N_E(x)=-2E'(x)/\mu_r$ [Eq.~\eqref{eq:qd-energy-slope}] to the
normalized tensor luminosity $T(x)$ [Eq.~\eqref{eq:qd-tensor-series}].
With $t_1$ from Eq.~\eqref{eq:tensor-coeff-compact} and $t_2$ from
Eq.~\eqref{eq:complete-tensor-flux}, the coefficients of $x$ and $x^2$
in this ratio are, respectively,
\begin{equation}
 k_E=2\varepsilon_1-t_1,\qquad
 \ell_E=3\varepsilon_2-2\varepsilon_1t_1+t_1^2-t_2.
\label{eq:memory-energy-flux-combinations}
\end{equation}
Multiplying the memory rate $\dot h_+$ in Eq.~\eqref{eq:memory-rate-qd-plus}
by $\dd t/\dd x$ in Eq.~\eqref{eq:qd-kernel} gives
$\dd h_+/\dd x=[5G\mu_r/(64D_L)]\sum_j L_j x^j$ through the retained
orders. The four coefficients are
\begin{align}
L_{-1}&=\mathscr R_0-b\mathscr T_0,\nonumber\\
 L_0&=a_0\mathscr T_0-b\mathscr T_1
                 +k_E\mathscr R_0+\mathscr R_1,\nonumber\\
 L_{1/2}&=a_{1/2}\mathscr T_0-b\mathscr T_{3/2}
                 -t_{3/2}\mathscr R_0+\mathscr R_{3/2},\nonumber\\
 L_1&=a_1\mathscr T_0+a_0\mathscr T_1-b\mathscr T_2\nonumber\\
    &\quad+\ell_E\mathscr R_0+k_E\mathscr R_1+\mathscr R_2.
\label{eq:memory-L-coefficients}
\end{align}
Here $a_0,a_{1/2},a_1$ are the balance-kernel coefficients of
Eq.~\eqref{eq:qd-kernel-coefficients}, and $b$ is the dipole strength of Eq.~\eqref{eq:b}.
The tensor coefficient $z_{22}$ in Eq.~\eqref{eq:complete-tensor-quadrupole}
contributes $2z_{22}\mathscr T_0$ to $\mathscr T_2$ and
$-2z_{22}L_{-1}$ to $L_1$. Products $b\mathscr R_j$ are excluded
as second radiative order.

We integrate $\dd h_+/\dd x$ term by term from $x_{\rm ini}$ to
$x_{\rm fin}$ using the coefficients in Eq.~\eqref{eq:memory-L-coefficients}.
The $L_{-1}/x$ term yields the logarithm. For
$0<x_{\rm ini}<x_{\rm fin}$ satisfying Eq.~\eqref{eq:qd-condition}
throughout the interval, the accumulated memory is
\begin{align}
 &\Delta h_+^{\rm QD}=\frac{5G\mu_r}{64D_L}\biggl[
 L_{-1}\ln\frac{x_{\rm fin}}{x_{\rm ini}}
       +L_0(x_{\rm fin}-x_{\rm ini})\nonumber\\
 &\quad+\frac23L_{1/2}(x_{\rm fin}^{3/2}-x_{\rm ini}^{3/2})
       +\frac12L_1(x_{\rm fin}^2-x_{\rm ini}^2)\biggr],
 \label{eq:memory-QD-final}\\
 &\Delta h_\times^{\rm QD}=0.
 \label{eq:memory-QD-cross}
\end{align}
For $b>0$, the QD condition excludes $x_{\rm ini}=0$.
The mass tails provide the useful check
$L_{1/2}=-2\pi L_{-1}/g$.

In GR, $L_{-1}=L_{1/2}=0$ and
$L_0=\mathscr T_0$, while
$L_1=\mathscr T_1+(2\varepsilon_1-t_1)\mathscr T_0$.
Equation~\eqref{eq:memory-QD-final} therefore gives the leading GR
memory~\eqref{eq:memory-gr} plus its 1PN correction.
Using $\varepsilon_1=-3/4-\nu/12$ and
$t_1=-1247/336-35\nu/12$ gives
\begin{align}
\Delta h_{+,1}^{\rm GR}={}&\frac{2G\mu_r}{D_L}
  (x_{\rm fin}^2-x_{\rm ini}^2)\sin^2\iota\biggl[
  -\frac{354241}{2064384}\nonumber\\
 &-\frac{62059}{1032192}\cos^2\iota-\frac{4195}{688128}\cos^4\iota\nonumber\\
 &+\nu\left(\frac{15607}{73728}
             +\frac{9373}{36864}\cos^2\iota+\frac{215}{8192}\cos^4\iota\right)\biggr].
\end{align}
This agrees with Eq.~(4.6c) of Ref.~\cite{Favata2009Memory}, after
matching polarization conventions. Replacing the memory projection
by the sky integral gives $L_{-1}=L_{1/2}=0$, $L_0=32/5$, and
$L_1=64\varepsilon_1/5$, reproducing the binding-energy loss through 1PN.

For $b=0$, we use $C_Q,k_Q$ from Eq.~\eqref{eq:finite-Q-defs}.
The leading and relative 1PN coefficients of the projected memory
source are, respectively,
\begin{equation}
 A_Q=\mathscr T_0+\mathscr R_1,\qquad B_Q=\mathscr T_1+\mathscr R_2.
\label{eq:finite-Q-memory-defs}
\end{equation}
Here $C_Q=1+\Sigma_s^2/6+\Sigma_v^2/4=(5/96)\mathcal L_Q$, with $\mathcal L_Q$ from
Eq.~\eqref{eq:quadrupole-channel-weights}; $\delta_1$ is given in
Eq.~\eqref{eq:delta1-complete}.
The finite-quadrupole result is
\begin{align}
\Delta h_+^{Q}={}&\frac{5G\mu_r}{64D_L C_Q}\biggl[
   A_Q(x_{\rm fin}-x_{\rm ini})\nonumber\\
 &+\frac{B_Q+k_QA_Q}{2}
          (x_{\rm fin}^2-x_{\rm ini}^2)\biggr],\nonumber\\
 \Delta h_\times^{Q}={}&0.
\label{eq:memory-b0-final}
\end{align}
The quantities $\mathscr R_2$ and $\delta_1^{(b=0)}$ retain the
squares of the 1PN dipoles even when their leading parts vanish.
We recover the $b=0$ limit of Eq.~\eqref{eq:memory-QD-final}
by expanding this expression to first radiative order.

For the RN binary, Eq.~\eqref{eq:memory-b0-final} gives the full
relative-1PN memory with $C_Q$ and $k_Q$ from
Eq.~\eqref{eq:RN-equal-charge-coefficients}. In the convention
of Eq.~\eqref{eq:e-convention}, each BH has a signed charge-to-mass
ratio $e_I=q_I/(\sqrt{4\pi G}\,m_I)$ [Eq.~\eqref{eq:electric-charge-to-mass-ratio}].
Setting $e_A=e_B=e$, we obtain
\begin{align}
\frac{A_Q}{\sin^2\iota}={}&\frac4{15}
 [17+\cos^2\iota-e^2(2+\cos^2\iota)],\nonumber\\
\frac{B_Q}{\sin^2\iota}={}&\frac8{15}(17+\cos^2\iota)k_{22}\nonumber\\
&+\frac1{8064}\bigl[(10836\nu-2517)\cos^4\iota\nonumber\\
&+(93432\nu-18622)\cos^2\iota+34579-108876\nu\bigr]\nonumber\\
&+e^2\biggl[\frac{16f_\gamma}{15}(2+\cos^2\iota)\nonumber\\
&+\frac2{21}(1-3\nu)(11-2\cos^2\iota-\cos^4\iota)\nonumber\\
&+\frac{1-4\nu}{13440}
       (5475\cos^4\iota+842\cos^2\iota-29901)\biggr].
\label{eq:RN-memory-1pn-inputs}
\end{align}
Here $f_\gamma$ and $k_{22}$ are the functions of $e,\nu$ specified
with Eq.~\eqref{eq:RN-equal-charge-coefficients}. The right-hand sides
give the continuous limits of the ratios on the orbital axis, where
$A_Q=B_Q=0$ and the memory vanishes.
The $A_Q$ term reproduces Eq.~\eqref{eq:RN-leading-memory};
the term $(B_Q+k_QA_Q)(x_{\rm fin}^2-x_{\rm ini}^2)/2$
adds its relative-1PN correction. With $\Delta_v=0$, $\Sigma_v=e$,
and $B_e=-e\Delta_m$, the tensor and electric terms in $A_Q$ follow
from Eqs.~\eqref{eq:memory-leading-projection-coefficients}
and~\eqref{eq:memory-R01}. Those in $B_Q$ follow from
Eqs.~\eqref{eq:memory-T01} and~\eqref{eq:memory-R2}, including the
squared 1PN electric dipole in the latter.

\section{Application to scalarized BH binaries}
\label{sec:nlo-example}
We evaluate the Fourier phase, spectral amplitude, and accumulated
memory for matched binaries with vanishing, dominant, and small
nonzero leading dipoles. GW200115 motivates constraints from inspiral
phasing~\cite{Takeda:2023wqn}, but its NS scalar-charge bound does
not directly apply here: both scalar and electric radiation modify
the ESM tensor waveform and memory.

For the $\beta_{\rm ESM}=-5$ binaries we use the matched $\ah_I,\bh_I$
in Table~\ref{tab:scalar-response}. The third response $c_I$ enters
the nonzero-dipole QD example at $\beta_{\rm ESM}=-10$ in
Sec.~\ref{sec:application-weak-dipole}. Unless otherwise stated,
$X_A=0.3$, $\nu=0.21$, and $\cos\iota=0.6$. The GR comparison uses
the same component masses, distance, orientation, and physical
frequencies as the ESM signal.

For the dominant harmonic, $f=\Omega/\pi$. We express both signals
in terms of the same dimensionless frequency $y_f$,
\begin{align}
y_f&=(\pi GMf)^{2/3},\qquad x_f=g^{2/3}y_f,\nonumber\\
g&=1+\ah_A\ah_B-e_Ae_B>0.
\label{eq:application-frequency-map}
\end{align}
Redshifted masses are understood if a source redshift is present.
Equal $x_f$ would compare different physical frequencies.
We compare the intrinsic Fourier phase, the dominant tensor-mode
amplitude, and the accumulated plus memory. For the amplitude comparison,
we use the positive-frequency Fourier coefficient of the conjugate
$(2,2)$ mode,
\begin{equation}
\widetilde h_{22}(f)\equiv
\int h_{22}(t)^*e^{-2\pi ift}\dd t,\qquad f>0.
\label{eq:application-positive-frequency-mode}
\end{equation}
The superscript $*$ takes the complex conjugate, changing the phase factor $e^{-2i\Phi}$ of Eq.~\eqref{eq:tensor-h22} to $e^{2i\Phi}$,
so the Fourier integrand has stationary phase at $2\Omega=2\pi f$.
For the phase comparison, we take the $m=2$ Fourier phase
$\Psi_2(f)$ of Eq.~\eqref{eq:spa-harmonics} and define its intrinsic
part as $\Psi_2^{\rm int}(f)\equiv\Psi_2(f)-(2\pi ft_c-2\Phi_c-\pi/4)$.
Using this phase and the spectral amplitude $|\widetilde h_{22}(f)|$
at the same frequency $f$ in both theories, we define the ratios to GR as
\begin{equation}
R_\Psi=\frac{\Psi_2^{\rm int}}{\Psi_{2,\rm GR}^{\rm int}}\,,
\qquad R_{22}=\frac{|\widetilde h_{22}|}
{|\widetilde h_{22}^{\rm GR}|}.
\label{eq:application-observable-ratios}
\end{equation}
Both the ESM and GR waveforms include their retained relative-1PN
corrections. The fractional intrinsic-phase departure from GR is
$R_\Psi-1$: positive and negative values indicate larger and
smaller phases, respectively. Thus unity denotes agreement with GR
for the ratios, and, for example,
$R_{22}=0.7$ means a $30\%$ smaller Fourier amplitude at the same
frequency. The tables quote these ratios at $y_f=10^{-3}$; the
figures show their frequency dependence. These intrinsic-phase
ratios compare the specified models before fitting GR parameters.
Shifting the coalescence time and orbital phase by constants
$\delta t_c$ and $\delta\Phi_c$ adds $2\pi f\,\delta t_c-2\delta\Phi_c$
to $\Psi_2(f)$. This added term has zero second derivative with
respect to $f$. Since the SPA gives $\dd^2\Psi_2/\dd f^2=2\pi/\dot f$,
the chirp rate $\dot f=\dd f/\dd t$ at a given frequency is
independent of these choices of origin. Thus $R_\Psi$ is a model diagnostic, not a directly
observable dephasing or a residual after fitting coalescence time,
phase, and intrinsic parameters.
We define the ratio of the accumulated plus memories by
\begin{equation}
R_{\rm mem}=\frac{\Delta h_+^{\rm mem}}
{\Delta h_{+,\rm GR}^{\rm mem}}.
\label{eq:application-memory-ratio}
\end{equation}
In both the ESM numerator and the GR denominator, we subtract the
plus memory at $y_f=5\times10^{-4}$ from its value at $y_f=2\times10^{-3}$.
For the ESM numerator, we use Eq.~\eqref{eq:memory-b0-final} when the
leading dipoles vanish, Eq.~\eqref{eq:circle-memory-integrated-nlo} in
the DD regime, and Eq.~\eqref{eq:memory-QD-final} for the small
nonzero-dipole QD example. In the plots, we set the memory to zero
at the lower endpoint.

\subsection{Inspiral phase and amplitude}
\label{sec:application-circular-GR}
In the perturbative QD expansion, $\Delta\Psi_{2,\rm dip}$ denotes
the leading dipole correction to the Fourier phase of the second
harmonic. It is
\begin{equation}
\Delta\Psi_{2,\rm dip}
 =-\frac{5(\Delta_s^2+2\Delta_v^2)}{7168\nu g^{4/3}}
       y_f^{-7/2}.
\label{eq:application-dipole-phase}
\end{equation}

Here $\Delta_s=\ah_A-\ah_B$, $\Delta_v=e_A-e_B$; the scalar
and electric contributions $b_s,b_v$ are defined in
Eqs.~\eqref{eq:dipole-scalar-matching}--\eqref{eq:dipole-vector-matching},
with their sum $b$ defined in Eq.~\eqref{eq:total-dipole-strength}. The leading dipole phase correction is generated by unequal scalar
or electric charge-to-mass ratios. For DD intervals we use the formulas below.

\subsubsection{Vanishing or weak leading dipoles}
\label{sec:application-weak-dipole}
For same-branch BHs with $e_A=e_B=e$ and $\ah_A=\ah_B$,
Eq.~\eqref{eq:application-dipole-phase} vanishes; conservative and
quadrupolar effects remain. The label $Q$ denotes this $b=0$
finite-quadrupole inspiral. Its phase and complex spectral mode are
given in Eqs.~\eqref{eq:finite-Q-time-phase}
and~\eqref{eq:finite-Q-fourier-mode}. For $m=2$, we substitute
$x_f=g^{2/3}y_f$ from Eq.~\eqref{eq:application-frequency-map}
and use $C_Q,k_Q$ from Eq.~\eqref{eq:finite-Q-defs}.
At the same physical frequency, the phase and amplitude ratios
of Eq.~\eqref{eq:application-observable-ratios} are
\begin{align}
R_\Psi
 &=\frac{1/(g^{2/3}C_Q)+[20k_Q/(9C_Q)]y_f}
 {1+(\frac{3715}{756}+\frac{55\nu}{9})y_f},
\label{eq:application-phase-frequency}\\
R_{22}
 &=\frac{g^{1/3}}{\sqrt{C_Q}}\,
 \frac{1+(k_{22}+\frac{k_Q}{2})g^{2/3}y_f}
 {1+(-\frac{323}{224}+\frac{451\nu}{168})y_f}.
\label{eq:application-finite-Q-comparison}
\end{align}
For the mass comparison below, we write the numerator of
Eq.~\eqref{eq:application-phase-frequency} as $P_0^Q+P_1^Qy_f$.
Its constant term is $P_0^Q\equiv 1/(g^{2/3}C_Q)$, and its
relative-1PN coefficient is $P_1^Q\equiv 20k_Q/(9C_Q)$.
The denominator of Eq.~\eqref{eq:application-finite-Q-comparison}
includes the GR source and frequency-sweep corrections discussed
below Eq.~\eqref{eq:gr-spa-sweep-one}; $k_{22}$ is defined in
Eq.~\eqref{eq:tensor-mode-coefficient}.

\begin{figure*}[t]
\centering
\includegraphics[width=0.99\textwidth]{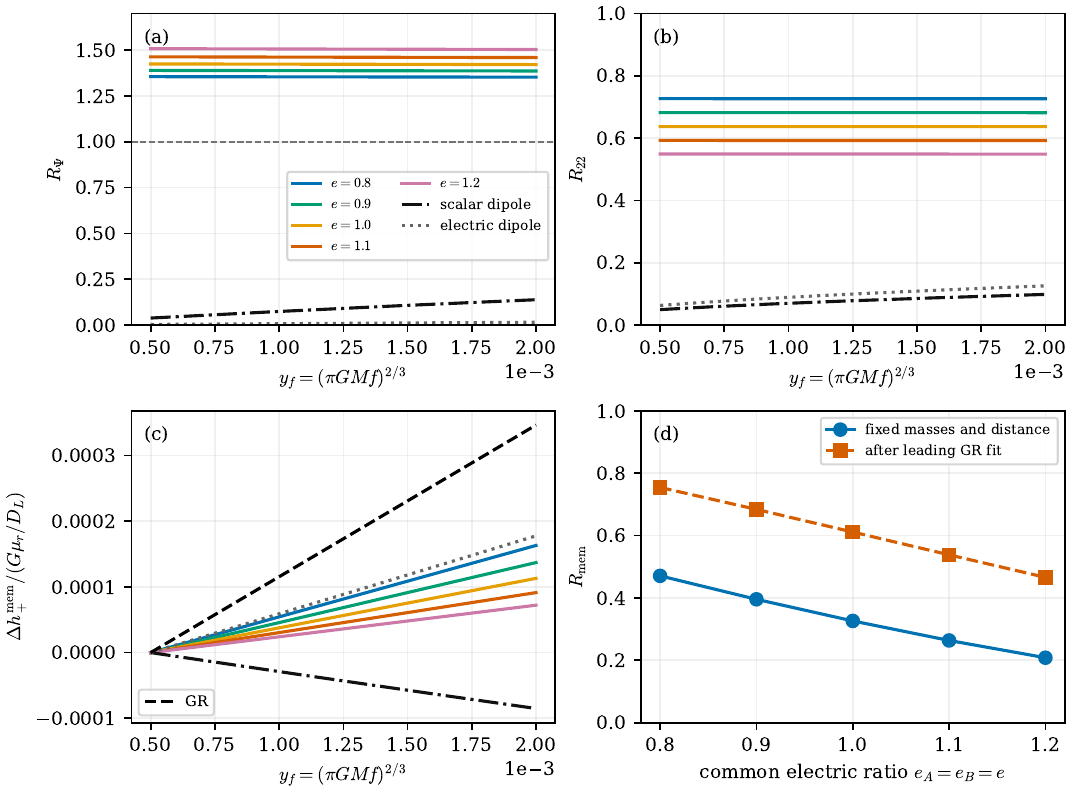}
\caption{Phase, amplitude, and memory for the binaries in Table~\ref{tab:application-circular-GR}.
Colored curves increase the equal electric ratios on the same scalar
branch; black dash-dotted and gray dotted curves isolate leading
scalar and electric dipoles. Panels (a,b) show $R_\Psi$ and $R_{22}$ defined
in Eq.~\eqref{eq:application-observable-ratios}; unity is GR.
Panel (c) shows accumulated memory (GR dashed), and (d) the
same-branch ratio $R_{\rm mem}$ [Eq.~\eqref{eq:application-memory-ratio}]
before and after the leading GR
mass and distance fit. All use their applicable relative-1PN expansion.}
\label{fig:application-circular-GR}
\end{figure*}

The first five rows of Table~\ref{tab:application-circular-GR}
follow the matched sequence from $e=0.8$ to $1.2$, along which
$|\ah_I|$ increases from $0.3645$ to $0.8595$.
At $y_f=10^{-3}$, $R_\Psi$ increases from $1.354$ to $1.506$,
corresponding to an intrinsic Fourier phase $35.4\%$ to $50.6\%$
larger than in GR at the same masses and frequency.
At the same time, $R_{22}$ decreases from $0.7263$ to $0.5488$,
so the spectral amplitude is $27.4\%$ to $45.1\%$ smaller.
These are the colored curves above and below unity in
Figs.~\ref{fig:application-circular-GR}(a)
and~\ref{fig:application-circular-GR}(b), respectively.

\begin{table*}[t]
\centering
\caption{Comparison with GR at $\beta_{\rm ESM}=-5$,
$X_A=0.3$, $\nu=0.21$, and $\cos\iota=0.6$. The first five rows
have equal charge-to-mass ratios on the same scalar branch. The last
two reverse body $B$'s scalar branch or electric charge, leaving
$b_v=0$ or $b_s=0$, respectively.
We evaluate $R_\Psi$ and $R_{22}$ at $y_f=10^{-3}$ and use the
memory accumulated over $5\times10^{-4}\leq y_f\leq2\times10^{-3}$
to compute $R_{\rm mem}$. The masses, distance, and physical frequencies
are the same in ESM and GR.}
\label{tab:application-circular-GR}
\begin{tabular}{|l|c|c|c|c|c|c|}
\hline
Configuration & $(e_A,e_B)$ & $|\ah_I|$ & $g$ & $R_\Psi$ & $R_{22}$ & $R_{\rm mem}$\\
\hline
Same scalar branch & $(0.8,0.8)$ & $0.3645$ & $0.4928$ & $1.354$ & $0.7263$ & $0.4709$\\
Same scalar branch & $(0.9,0.9)$ & $0.4997$ & $0.4397$ & $1.388$ & $0.6816$ & $0.3957$\\
Same scalar branch & $(1.0,1.0)$ & $0.6242$ & $0.3897$ & $1.423$ & $0.6368$ & $0.3263$\\
Same scalar branch & $(1.1,1.1)$ & $0.7434$ & $0.3427$ & $1.462$ & $0.5925$ & $0.2637$\\
Same scalar branch & $(1.2,1.2)$ & $0.8595$ & $0.2987$ & $1.506$ & $0.5488$ & $0.2083$\\
Scalar dipole & $(0.8,0.8)$ & $0.3645$ & $0.2272$ & $0.07479$ & $0.07026$ & $-0.2456$\\
Electric dipole & $(0.8,-0.8)$ & $0.3645$ & $1.7728$ & $0.008173$ & $0.08942$ & $0.5130$\\
\hline
\end{tabular}
\end{table*}

The condition $b=0$ removes the leading dipoles, while nonzero
individual charges can still produce scalar and electric quadrupoles.
These depend on the mass-weighted sums $\Sigma_s,\Sigma_v$ in
Eq.~\eqref{eq:radiative-charge-combinations}, which do not vanish
for the present same-branch binaries. Equations~\eqref{eq:total-flux-coefficient}
and~\eqref{eq:finite-Q-defs} then give
$C_Q=1+\ah_I^2/6+e^2/4$. Across the first five binaries in
Table~\ref{tab:application-circular-GR}, both the common electric
charge-to-mass ratio $e=e_A=e_B$ and the matched scalar coupling
$|\ah_I|$ increase. Thus $C_Q$ rises from $1.1821$ at
$(e,|\ah_I|)=(0.8,0.3645)$ to $1.4831$ at $(1.2,0.8595)$.
The unit term is the leading tensor quadrupole, while $C_Q-1$
is the scalar-plus-electric quadrupole luminosity divided by that
tensor luminosity for the same binary.
The additional quadrupole radiation increases the loss at fixed $x$.
At fixed physical frequency, the dominant-harmonic chirp rate
$\dot f=\dot\Omega/\pi$ relative to its GR value is
$\dot f/\dot f_{\rm GR}\simeq g^{2/3}C_Q=(P_0^Q)^{-1}<1$
because the attraction is weaker. The slower sweep raises $R_\Psi$, while
the weaker tensor source reduces the amplitude. The quoted results
include the source and sweep corrections.

For $b=0$, the leading--corrected dipole interference vanishes.
The corrected-dipole squares in Eq.~\eqref{eq:delta1-complete}
then contribute at $x^6$, one PN order beyond the additional
quadrupole power at $x^5$. Along this same-branch sequence, the
combined power radiated by
the corrected scalar and electric dipoles is at most
$2.2\times10^{-5}$ of that radiated by the leading scalar and
electric quadrupoles over the plotted frequency interval.
We retain them for the relative-1PN accuracy of the waveform.

At leading order, an ESM binary can have the same phase and
dominant tensor-mode amplitude as a GR binary with different masses
and distance. This agreement between the two waveform models is
the ESM--GR degeneracy considered here. One such GR reference
keeps the same mass ratio $\nu$ and has
\begin{equation}
 M_c^{\rm GR,lead}=M_c g^{2/5}C_Q^{3/5},\qquad
 D_L^{\rm GR,lead}=C_QD_L,
\label{eq:application-leading-degeneracy}
\end{equation}
where $M_c=M\nu^{3/5}$ and the superscript $\mathrm{GR,lead}$
labels the GR reference chosen to match the leading ESM waveform.
Along this sequence, that GR reference has a chirp mass $16.7\%$
to $21.9\%$ smaller and a distance $18.2\%$ to $48.3\%$ larger
than the ESM input values. The ratios $R_\Psi$ and $R_{22}$ quoted
above compare the theories at identical masses and distance;
Eq.~\eqref{eq:application-leading-degeneracy} instead allows the
GR parameters to change so that the leading terms agree.

The 1PN phase supplies a second coefficient: the leading phase
term scales as $f^{-5/3}$, while the 1PN term scales as $f^{-1}$.
Matching the leading term fixes the GR chirp mass. We now also
allow the GR mass ratio $\nu_{\rm GR}$ to differ from $\nu$ and
vary it to try to match the 1PN coefficient.
After this leading match, the relevant dimensionless combination
is $P_1^Q/[(P_0^Q)^{3/5}\nu^{2/5}]$, which decreases from
$10.3410$ to $9.2995$ along the ESM sequence. In GR it equals
$(3715/756+55\nu_{\rm GR}/9)/\nu_{\rm GR}^{2/5}$ and cannot be
smaller than $11.2158$ for any physical mass ratio
$0<\nu_{\rm GR}\leq1/4$.
This minimum is analytic: the derivative of
$(3715/756+55\nu_{\rm GR}/9)\nu_{\rm GR}^{-2/5}$ has the sign of
$3(55/9)\nu_{\rm GR}-2(3715/756)<0$ on that interval,
so the minimum occurs at equal masses.
With the ESM coefficients used here, therefore no GR mass pair can reproduce
both phase coefficients for these ESM binaries: the 1PN phase
lifts their leading ESM--GR degeneracy. This comparison concerns
agreement between the two waveform models; parameter correlations
within each theory and distinguishability in data require a separate
inference analysis.

A small charge difference on the same scalar branch can leave the
inspiral quadrupole driven. For $\beta_{\rm ESM}=-10$, $e_A=0.5200$,
and $e_B=0.5210$, we find $b=4.02\times10^{-7}$ and
$b/x<9.81\times10^{-4}$ throughout the interval. The general QD
waveform gives $R_\Psi\simeq1.13$ and $R_{22}\simeq0.87$ at
$y_f=10^{-3}$. Section~\ref{sec:application-GR-memory-connection}
gives the accumulated memory for this pair. The phase and amplitude each differ from GR
by about $13\%$, compared with $35.4$--$50.6\%$ and $27.4$--$45.1\%$,
respectively, for the five $b=0$ binaries in
Table~\ref{tab:application-circular-GR}. These examples differ in
both $\beta_{\rm ESM}$ and the individual charges. The leading dipole
term in the phase bracket~\eqref{eq:qd-phase} is only
$-4b/(7x_f)=-2.8\times10^{-4}$ at this frequency.
Appendix~\ref{app:qd-integration} gives the matched inputs and examines
the sensitivity of the phase to truncating the radiative expansion for this pair.

\subsubsection{A scalarized BH and a Schwarzschild companion}
For each of the first five binaries in Table~\ref{tab:application-circular-GR}
($\beta_{\rm ESM}=-5$), we keep body $A$ and replace body $B$ with
an uncharged, nonspinning BH.
Its isolated Schwarzschild mass at fixed horizon area is independent
of the asymptotic scalar: $e_B=\ah_B=\bh_B=0$, with all higher
scalar mass derivatives zero. These are intrinsic properties of the
isolated companion; external fields from body $A$ remain present
in the binary. Thus $g=1$ and $b=5(\ah_A^2+2e_A^2)/96>0$.
Because the scalarized BH carries both scalar and electric charges
whereas its Schwarzschild companion carries neither, the binary as
a whole emits both scalar and electric dipole radiation. Its charge
contrasts are $\Delta_s=\ah_A$ and $\Delta_v=e_A$
[Eq.~\eqref{eq:radiative-charge-combinations}]. At $e_A=0.8$,
$b_s=0.006919$ and $b_v=0.066667$, so electric radiation supplies
$90.6\%$ of the leading dipole loss. A bound on the leading dipole
phase contribution therefore constrains $b=b_s+b_v$, the sum of
the scalar and electric dipole strengths.

This sequence remains in the DD regime throughout our frequency
interval. We denote the corresponding solution by the subscript $D$.
Writing $\lambda=(1+\delta_0)/b-2\varepsilon_1$, its phase and
amplitude ratios to the 1PN GR waveform are
\begin{align}
R_\Psi
 &=\frac{20y_f}{9b}\,
       \frac{1-\frac92\lambda g^{2/3}y_f}
       {1+(\frac{3715}{756}+\frac{55\nu}{9})y_f},
\label{eq:application-DD-comparison}\\
R_{22}
 &=g^{2/3}\sqrt{\frac{y_f}{b}}\,
       \frac{1+(k_{22}-\frac\lambda2)g^{2/3}y_f}
       {1+(-\frac{323}{224}+\frac{451\nu}{168})y_f}.
\label{eq:application-DD-amplitude}
\end{align}
These follow from Eqs.~\eqref{eq:SPA}
and~\eqref{eq:dipole-SPA-amplitude} using
$x_f=g^{2/3}y_f$ and the GR normalization of
Eq.~\eqref{eq:application-finite-Q-comparison}.
For a Schwarzschild companion, $e_B=\ah_B=0$ and $g=1$.
When both BHs are scalarized, we use the same expressions for
$R_\Psi$ and $R_{22}$ with $g=1+\ah_A\ah_B-e_Ae_B$
[Eq.~\eqref{eq:application-frequency-map}]. In the last two rows of
Table~\ref{tab:application-circular-GR}, this gives $g=0.2272$ for
the scalar-dipole case and $g=1.7728$ for the electric-dipole case.

\begin{figure*}[t]
\centering
\includegraphics[width=0.99\textwidth]{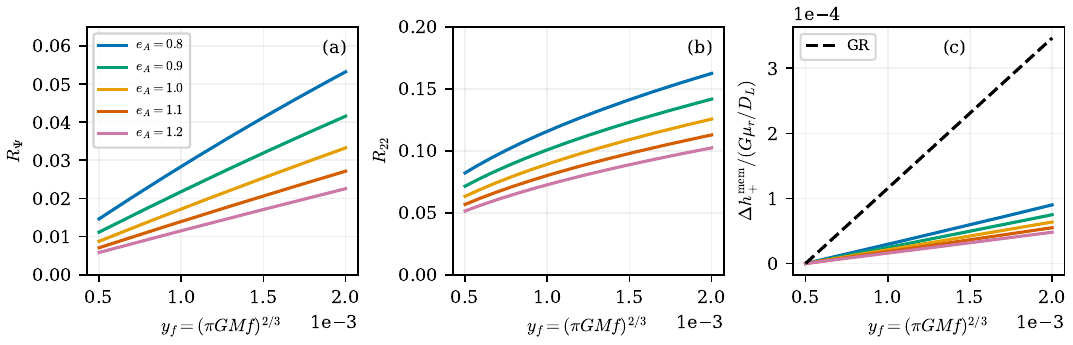}
\caption{A scalarized BH with a Schwarzschild companion
(Table~\ref{tab:application-single-scalarized}). Increasing $e_A$
increases its matched scalar charge, with $e_B=\ah_B=0$.
Panels (a,b) show $R_\Psi$ and $R_{22}$ of
Eq.~\eqref{eq:application-observable-ratios}, and (c) accumulated
memory (GR dashed), through relative 1PN in the DD regime.
Panels (a,b) zoom into the DD values; the GR references
$R_\Psi=R_{22}=1$ lie above both displayed ranges.}
\label{fig:application-single-scalarized}
\end{figure*}

In Table~\ref{tab:application-single-scalarized}, the five rows list
$b$, the phase and amplitude ratios at $y_f=10^{-3}$, and the memory
ratio accumulated over the stated interval for the matched $e_A$ values.
As $e_A$ increases from $0.8$ to $1.2$, $b$ grows from $0.07359$
to $0.18847$, while $R_\Psi$ falls from $0.02839$ to $0.01153$
and $R_{22}$ from $0.1157$ to $0.07259$ at $y_f=10^{-3}$.
Since $R_\Psi<1$
here, $|R_\Psi-1|=1-R_\Psi$ increases from $0.9716$ to $0.9885$:
the ratio decreases, but its departure from GR grows. The intrinsic
phase is $97.16\%$ to $98.85\%$ smaller than GR, and the spectral
amplitude is $88.43\%$ to $92.74\%$ smaller.
Figures~\ref{fig:application-single-scalarized}(a)
and~\ref{fig:application-single-scalarized}(b) show these strong
suppressions. Both panels zoom into the DD values, so the GR
levels $R_\Psi=R_{22}=1$ lie above their vertical ranges.
Since $g=1$, the leading time-domain tensor source at fixed
frequency has its GR normalization. The much smaller Fourier
amplitude primarily reflects the faster sweep: the binary spends
less time near each frequency and accumulates less orbital phase.

\begin{table*}[t]
\centering
\caption{A scalarized BH $A$ with a Schwarzschild companion,
$e_B=\ah_B=0$. The matched $A$ charges and comparison parameters
are those of Table~\ref{tab:application-circular-GR}.
$R_\Psi$ and $R_{22}$ use $y_f=10^{-3}$; $R_{\rm mem}$ compares
memory accumulated from $y_f=5\times10^{-4}$ to $2\times10^{-3}$.
All entries use the relative-1PN DD expansion.}
\label{tab:application-single-scalarized}
\begin{tabular}{|c|c|c|c|c|}
\hline
$e_A$ & $b$ & $R_\Psi$ & $R_{22}$ & $R_{\rm mem}$\\
\hline
$0.8$ & $0.07359$ & $0.02839$ & $0.1157$ & $0.2599$\\
$0.9$ & $0.09738$ & $0.02179$ & $0.1007$ & $0.2163$\\
$1.0$ & $0.12446$ & $0.01723$ & $0.08921$ & $0.1838$\\
$1.1$ & $0.15483$ & $0.01396$ & $0.08004$ & $0.1587$\\
$1.2$ & $0.18847$ & $0.01153$ & $0.07259$ & $0.1387$\\
\hline
\end{tabular}
\end{table*}

Energy balance determines the chirp rate $\dot f=\dd f/\dd t$ of
the dominant harmonic, whose frequency is $f=\Omega/\pi$.
At leading order, $E\propto-x$ and $f\propto x^{3/2}$. In the DD
regime the dipole power $\mathcal F_D\propto bx^4$ therefore gives
$\dot f\propto bf^3$. In GR the quadrupole power
$\mathcal F_{\rm GR}\propto x^5$ gives $\dot f\propto f^{11/3}$. The leading time-domain tensor
amplitude is proportional to $f^{2/3}$ in both cases. The SPA
relations $\dd^2\Psi_2^{\rm int}/\dd f^2=2\pi/\dot f$ and
$|\widetilde h_{22}|\propto f^{2/3}/\sqrt{\dot f}$ then give
the leading DD phase and spectral-amplitude powers $f^{-1}$ and
$f^{-5/6}$, compared with $f^{-5/3}$ and $f^{-7/6}$ in GR.
The corrections to these leading powers are retained in
Eqs.~\eqref{eq:application-DD-comparison}
and~\eqref{eq:application-DD-amplitude}.

For the Schwarzschild companion ($g=1$), the leading DD ratios are $R_\Psi\simeq20y_f/(9b)$ and
$R_{22}\simeq\sqrt{y_f/b}$. Along the matched sequence, increasing
$e_A$ also increases $|\ah_A|$ and hence the dipole strength $b$.
At fixed frequency, the factors $1/b$ and $1/\sqrt b$ therefore
make the ratios smaller. At fixed $e_A,\ah_A$, both ratios instead
rise with frequency, as shown in
Fig.~\ref{fig:application-single-scalarized}(a,b). A constant change
of GR masses or distance cannot remove the different frequency
powers across the interval.
For the five scalarized--Schwarzschild binaries in
Table~\ref{tab:application-single-scalarized} over the plotted interval,
the largest ratio
of the full $x^5$ power to the leading dipole power is
$|(1+\delta_0)x_f/b|\leq0.0213$, or $2.13\%$.
This $x^5$ term includes both the leading quadrupoles and the 1PN
dipole corrections [Eq.~\eqref{eq:qd-delta0}]. The leading tensor,
scalar and electric quadrupoles alone have power relative to the
leading dipoles given by $(1+\Sigma_s^2/6+\Sigma_v^2/4)x_f/b$.
This ratio reaches its maximum at $e_A=0.8$ and $y_f=2\times10^{-3}$,
where it is approximately $0.0296$ ($2.96\%$).
The first ratio is smaller because the dipole correction is negative
here and partly offsets the quadrupole power. These small ratios
confirm dipole dominance over the chosen interval.
All examples satisfy $|\varepsilon_1x_f|<0.0044$ and
$x_f/g<0.0033$, within early adiabatic inspiral.

The last two rows of Table~\ref{tab:application-circular-GR} provide
separate DD comparisons with two scalarized BHs and $g\ne1$.
They isolate a scalar or electric leading dipole channel, using the
general-$g$ ratios in Eqs.~\eqref{eq:application-DD-comparison}
and~\eqref{eq:application-DD-amplitude}. Their values
$R_\Psi=0.07479$ and $0.008173$ correspond to the black and gray
curves near zero in Fig.~\ref{fig:application-circular-GR}(a);
their amplitude ratios are shown in panel (b).

\subsection{Memory and complementary charge information}
\label{sec:application-GR-memory-connection}
We accumulate memory using the same orbital-energy balance law as
for the phase. The integration limits $x_{\rm ini}$ and $x_{\rm fin}$
are obtained by evaluating $x_f=g^{2/3}y_f$ in
Eq.~\eqref{eq:application-frequency-map} at $y_f=5\times10^{-4}$
and $y_f=2\times10^{-3}$, respectively.
For these binaries, the secular memory in our adapted
polarization basis has a nonzero plus component
$\Delta h_+^{\rm mem}$, while $\Delta h_\times^{\rm mem}=0$.
We report $R_{\rm mem}$ from Eq.~\eqref{eq:application-memory-ratio}
at the same masses, distance, and physical frequency endpoints in ESM
and GR. In Figs.~\ref{fig:application-circular-GR}(c)
and~\ref{fig:application-single-scalarized}(c), we plot the accumulated
plus memory in units of $G\mu_r/D_L$.

For two scalarized BHs with equal same-branch charge-to-mass ratios,
Eq.~\eqref{eq:memory-b0-final} gives $R_{\rm mem}=0.4709$ at
$e=0.8$ and $0.2083$ at $e=1.2$
[the first five rows of Table~\ref{tab:application-circular-GR}].
The accumulated plus memory is therefore $52.9\%$ to $79.2\%$
smaller than GR over the same physical-frequency interval.
Figure~\ref{fig:application-circular-GR}(c) shows the colored memory
curves below the dashed GR curve, while the blue circles in
panel (d) give their endpoint ratios. Reduced attraction decreases
the binding energy released between these frequencies; additional
quadrupole channels change both its partition and its angular
projection. In particular, scalar and electric quadrupoles have
negative plus-memory projection weights in this basis.

For the same-branch $b=0$ sequence, we denote the GR total mass and
distance obtained from Eq.~\eqref{eq:application-leading-degeneracy}
at fixed $\nu$ by $M^{\rm lead}$ and $D_L^{\rm lead}$, respectively.
We define the memory comparison after this leading fit by
\begin{equation}
R_{\rm mem}^{\rm lead\,fit}
=\frac{\Delta h_+^{\rm mem}(M,\nu,D_L;f_{\rm ini},f_{\rm fin})}
{\Delta h_{+,\rm GR}^{\rm mem}(M^{\rm lead},\nu,D_L^{\rm lead};
 f_{\rm ini},f_{\rm fin})}.
\label{eq:application-memory-leading-fit}
\end{equation}
Here $f_{\rm ini}$ and $f_{\rm fin}$ are the initial and final GW
frequencies, $M^{\rm lead}=Mg^{2/5}C_Q^{3/5}$, and
$D_L^{\rm lead}=C_QD_L$. We keep the physical endpoints fixed and
evaluate $y_f=(\pi G M^{\rm lead}f)^{2/3}$ at each endpoint
for the fitted GR reference. This ratio is $0.7545$ to $0.4661$,
shown by the orange squares in Fig.~\ref{fig:application-circular-GR}(d). Even after absorbing the leading oscillatory phase and
amplitude changes, the memory remains $24.5\%$ to $53.4\%$ smaller
than that GR prediction. It therefore supplies a further diagnostic
alongside the 1PN phase-coefficient mismatch.

For the weak-dipole pair in Sec.~\ref{sec:application-weak-dipole}
($e_A=0.5200$, $e_B=0.5210$), the tensor quadrupole still drives
the inspiral. Over the frequency interval specified above,
Eq.~\eqref{eq:memory-QD-final} gives $R_{\rm mem}\simeq0.73$.
This is the combined tensor, scalar, and Maxwell memory, about
$27\%$ smaller than in GR at the same masses and distance.

To isolate the dipole contribution when $b>0$, we write the energy
radiated in the leading dipoles as
$\Delta E_{\rm dip}=\Delta E_{sD}+\Delta E_{vD}$
[Eq.~\eqref{eq:channel-balance}]. Equation~\eqref{eq:memory-dipole} gives
\begin{equation}
 \Delta h_{+,\rm dip}^{\rm mem}
 =\frac{G\sin^2\iota}{4D_L}\Delta E_{\rm dip}
       \left(3\frac{b_v}{b}-2\right).
\label{eq:application-dipole-memory-composition}
\end{equation}
The leading dipole power in the orbital balance depends on $b_s+b_v$.
Its contribution to the plus memory also depends on the fraction
$b_v/b$ carried by the electric dipole.
In a strongly DD interval,
$\Delta E_{\rm dip}\simeq\mu_r(x_{\rm fin}-x_{\rm ini})/2$ at
leading order. Increasing $b$ accelerates the inspiral, but the
leading dipole memory over fixed frequency endpoints depends on
$b_v/b$ through Eq.~\eqref{eq:application-dipole-memory-composition}.
The pure scalar and electric weights are $-2$ and $+1$.
The last two rows of Table~\ref{tab:application-circular-GR} still
contain two scalarized BHs, with only one leading dipole channel
active. Their conservative and quadrupole effects are retained.
The DD memory in Eq.~\eqref{eq:circle-memory-integrated-nlo} gives
$R_{\rm mem}=-0.2456$ for the scalar-dipole case and $+0.5130$ for
the electric-dipole case, corresponding to the black and gray curves in
Fig.~\ref{fig:application-circular-GR}(c). The negative scalar-case
ratio denotes a reversal of the accumulated plus-memory increment
relative to GR in the same polarization basis.

We now return to the binary with only body $A$ scalarized and body
$B$ Schwarzschild, so $e_B=\ah_B=0$. Both scalar and electric
radiation contribute to the leading dipole memory of this binary.
Equation~\eqref{eq:application-dipole-memory-composition} assigns
weights $-2$ and $+1$ to their radiated energies. Its dipole memory
is therefore positive when $b_v>2b_s$, which here is equivalent to
$e_A^2>\ah_A^2$. This condition holds along the matched sequence.
As $e_A$ increases from $0.8$ to $1.2$, the scalar fraction
$\mathcal F_{sD}/(\mathcal F_{sD}+\mathcal F_{vD})=b_s/b$ of the
leading dipole power increases from $9.4\%$ to $20.4\%$, reducing
the positive dipole-memory weight.

The full accumulation in Eq.~\eqref{eq:circle-memory-integrated-nlo}
adds tensor radiation and the retained 1PN angular corrections.
In Table~\ref{tab:application-single-scalarized}, the final column
lists the resulting ratio $R_{\rm mem}$ over the stated frequency
interval. It decreases from $0.2599$ at $e_A=0.8$ to $0.1387$ at
$e_A=1.2$: the total memory remains positive but is $74.0\%$ to
$86.1\%$ smaller than GR. Figure~\ref{fig:application-single-scalarized}(c)
shows the corresponding accumulated-memory curves, with the tabulated
ratios referring to their final values relative to GR.
The memory suppression depends on the radiation-channel weights
as well as the orbital evolution, so it cannot be inferred from the
phase or spectral-amplitude ratio alone.

Joint parameter inference and merger lie beyond these
fixed-parameter inspiral comparisons;
the quoted departures illustrate waveform signatures rather than
observational charge bounds.

\section{Conclusions}
\label{sec:conclusions}
We have constructed the relative-1PN tensor waveforms and secular
null memory for the adiabatic quasi-circular inspiral of nonrotating,
spontaneously scalarized charged BHs in ESM theory with an even
exponential gauge coupling. Isolated-BH
matching supplies the masses and scalar charges on a chosen branch.
The higher scalar responses require varying the asymptotic scalar
field at fixed electric charge and horizon area. Scalar charges
calculated only at $\phi_\infty=0$ do not determine these derivatives.
We consider binaries for which the combined gravitational, scalar,
and electric force is attractive at Newtonian order.

The binding energy and the tensor, scalar, and Maxwell
luminosities determine the frequency evolution. When leading dipoles
are present, their $b/x$ factor promotes higher energy and source
coefficients into the QD waveform and memory. The calculation
includes the noncompact Maxwell dipole source and the
2PN tensor quadrupole. In a controlled QD interval, the relative-1PN
Fourier phase and
both tensor amplitudes retain terms of total first order in the
additional radiative flux and nonlinear radiative source corrections.
At each retained PN order, the conservative dynamics keeps its full
dependence on the matched scalar and electric charges and
scalar-response coefficients.
Products with the leading dipole factor $b/x$ also require mass tails
and orbital harmonics through $m=6$, with frequencies $m\Omega/(2\pi)$.
Separate formulas describe DD inspirals and the finite-quadrupole
case with vanishing leading dipoles. The memory is
computed with the same balance law and accuracy, including angular
interferences that vanish from the luminosity. GR limits and the
sky-integrated energy balance check the source and accumulation.

For the matched $\beta_{\rm ESM}=-5$ binaries on the same scalar
branch with $e_A=e_B=e$ and $\ah_A=\ah_B$, the leading dipoles
vanish while additional quadrupole radiation remains. At the same masses, distance, and physical frequency, increasing the common electric charge-to-mass ratio $e$
from $0.8$ to $1.2$ raises $R_\Psi$ from $1.354$ to $1.506$ at
$y_f=10^{-3}$, while $R_{22}$ falls from $0.7263$ to $0.5488$.
The accumulated plus-memory ratio to GR, $R_{\rm mem}$ of
Eq.~\eqref{eq:application-memory-ratio}, decreases from $0.4709$
to $0.2083$ over the chosen frequency interval.

A GR reference with shifted masses and distance can match the leading
phase and amplitude. For this sequence, however, no physical GR mass
pair also matches the 1PN phase coefficient, lifting that leading
ESM--GR waveform degeneracy. Even after the leading adjustment at
fixed mass ratio, the memory is $24.5\%$ to $53.4\%$ smaller than the
GR reference. Assessing whether GW data can distinguish these
waveforms from GR
requires jointly inferring masses, charges, distance, and orientation,
while accounting for detector noise and parameter correlations.

In the $\beta_{\rm ESM}=-5$ sequence with a scalarized charged BH
and an uncharged Schwarzschild companion, the charge contrasts give both scalar and electric leading
dipole radiation to the binary as a whole. The leading DD phase and spectral amplitude
have different frequency
dependences from their GR counterparts. Changing the GR masses or
distance cannot remove these differences in the leading frequency powers. Increasing $e_A$ from
$0.8$ to $1.2$ lowers $R_\Psi$ from $0.02839$ to $0.01153$ and
$R_{22}$ from $0.1157$ to $0.07259$ at the same masses and $y_f=10^{-3}$.
Because these ratios lie below unity, their decreases mean growing
departures from GR. The faster frequency sweep explains the phase and
Fourier-amplitude suppression.

The relative plus-memory weights of the leading scalar and electric
dipoles are $-2$ and $+1$, respectively. Leading dipole phasing depends
on their total radiated power, while dipole memory also probes how
that power is shared between the two fields. The leading dipole
memory is positive when the electric contribution outweighs the
negatively weighted scalar contribution. The full calculation,
including tensor radiation and 1PN angular corrections, also gives
positive memory along this sequence. The accumulated plus-memory ratio
$R_{\rm mem}$ decreases from $0.2599$ to $0.1387$ over the chosen frequency
interval.

The Fourier waveforms and memory formulas derived here apply
to weak-field, slow-motion, adiabatic inspiral before coalescence on
a chosen matched branch. Dynamical scalarization, merger, and ringdown
require further calculations. Extending these results to general gauge
kinetic functions $\mu(\phi)$ is future work. For
$\mu_{,\phi}(\phi_\infty)=0$, the local PN expressions retain
$\mu_{,\phi\phi}(\phi_\infty)$ explicitly, but the isolated BH solutions
and their scalar responses must be recomputed for each function.
If $\mu_{,\phi}(\phi_\infty)\ne0$, additional scalar--Maxwell interactions
contribute to the conservative dynamics and radiation already at 1PN.

Using the 1PN inspiral waveforms derived here to constrain
the electric and scalar charges with LIGO--Virgo--KAGRA data is left
for future work.

\begin{acknowledgments}
P.K.G. is partially supported by the Polish National Science Centre (NCN) 
through Grant No.~2021/43/B/ST9/01714.
S.T. acknowledges support from JSPS KAKENHI Grant Nos.~26K07090 
and 26H00847 and Waseda University
Special Research Projects (No.~2026C-486).
\end{acknowledgments}

\appendix
\renewcommand{\theequation}{\Alph{section}.\arabic{equation}}

\section{Compact-coordinate integration and scalar response}
\label{app:numerical}

We describe the numerical integration used for the isolated-BH
solutions in Sec.~\ref{sec:isolated-numerics} and the mass responses
in Sec.~\ref{sec:response-completion}. We first extract the mass and
charges from the asymptotic fields, and then compute the scalar
derivatives at fixed electric charge and horizon area.

We use the compact radial coordinate $\xi$ of
Sec.~\ref{sec:isolated-numerics} and the dimensionless quantities
$\bar m=\mathfrak m/r_H$ and $\bar Q=\mathcal Q/r_H$.
The metric function $\delta$ is defined in Eq.~\eqref{eq:static-metric}.
The radial field profiles below are expressed in $\xi$, so their
argument $0$ denotes spatial infinity. The change of variable gives
$\dd/\dd r=-(\xi^2/r_H)\dd/\dd\xi$.
We turn the second-order scalar equation~\eqref{eq:background}
into two first-order equations by introducing
$\Xi_\phi=N\phi_{,\xi}=-r^2N\phi'/r_H$.
The background equations then take the form
\begin{align}
 \phi_{,\xi}&=\frac{\Xi_\phi}{N},\qquad N=1-2\xi\bar m,
 \label{eq:compact-scalar}\\
 \bar m_{,\xi}&=-\frac{1}{2}
 \left(\frac{\Xi_\phi^2}{N}+\bar Q^2e^{\alpha_{\rm H}\phi^2}\right),
 \label{eq:compact-mass}\\
 \delta_{,\xi}&=\xi\left(\frac{\Xi_\phi}{N}\right)^2,
 \label{eq:compact-delta}\\
 \Xi_{\phi,\xi}&=\delta_{,\xi}\Xi_\phi
 +\alpha_{\rm H}\bar Q^2\phi e^{\alpha_{\rm H}\phi^2}.
 \label{eq:compact-momentum}
\end{align}
After fixing the asymptotic time normalization as described below,
the electrostatic potential $V=\mathcal A_t$, defined in
Eq.~\eqref{eq:static-potential}, is reconstructed from
$V_{,\xi}=\bar Qe^{-\delta+\alpha_{\rm H}\phi^2}$ with
$V(\xi=0)=0$ at spatial infinity.
We choose a fractional radial offset $\epsilon_H$ and begin just
outside the horizon at
\begin{equation}
 r=r_H(1+\epsilon_H),\qquad \xi=(1+\epsilon_H)^{-1},\qquad 0<\epsilon_H\ll1 .
 \label{eq:integration-starting-offset}
\end{equation}
We set $r_H=1$, initialize the fields with the horizon series
\eqref{eq:horizon-mass}--\eqref{eq:horizon}, and integrate to
$\xi=0$ with DOP853, an explicit eighth-order Dormand--Prince method.
Our default settings are $\epsilon_H=10^{-6}$, relative tolerance
$2\times10^{-10}$, and absolute tolerance $2\times10^{-12}$.
For response convergence, we tighten these to $\epsilon_H=10^{-7}$,
$2\times10^{-12}$, and $2\times10^{-14}$, respectively.
For each $\phi_H>0$, we adjust $\bar Q>0$ so that
$\phi(\xi=0)=0$ at spatial infinity. 
We retain the nodeless branch,
with $\phi(r)>0$ and $N(r)>0$ for all $r>r_H$. 
For response matching we use a different continuation: we vary
$\phi_H$ at fixed $\bar Q,r_H$, so both the conserved charge
$\mathcal Q=r_H\bar Q$ and area $4\pi r_H^2$ stay fixed.
Along this family $\phi(\xi=0)=\phi_\infty$ varies, as required by
the response derivatives in Sec.~\ref{sec:response-completion}.

We normalize the asymptotic time by
$\delta(\xi)\to\delta(\xi)-\delta(0)$.
The equation for $V$ is then integrated with this normalized $\delta$
and the gauge condition $V(0)=0$.
The endpoint values determine
\begin{equation}
 \frac{M_{\rm BH}}{r_H}=\bar m(0),\qquad
 \phi_\infty=\phi(0),\qquad
 \frac{Q_s}{r_H}=\Xi_\phi(0).
 \label{eq:compact-endpoints}
\end{equation}
These endpoint relations follow directly from
$\phi=\phi_\infty+(Q_s/r_H)\xi+\ord{\xi^2}$ and $N(0)=1$;
in particular, $\Xi_\phi(0)=\phi_{,\xi}(0)$.
Multiplying Eq.~\eqref{eq:compact-momentum} by $e^{-\delta}$
and integrating between the horizon and infinity gives the
independent charge check
\begin{equation}
 \frac{Q_s}{r_H}=-\alpha_{\rm H}\bar Q^2
 \int_0^1\phi e^{-\delta+\alpha_{\rm H}\phi^2}\dd \xi,
 \label{eq:compact-charge-check}
\end{equation}
where $\Xi_\phi(1)=0$ for a regular nonextremal horizon and
$\delta(0)=0$. We evaluate the contribution from the interval
between the horizon and the numerical starting point using
the horizon expansion.

Table~\ref{tab:reference-integration-convergence} shows the convergence
of $e$ and $D$ at fixed horizon data for the reference BH with
$\beta_{\rm ESM}=-5$ and $e=0.8$. The horizon data are given in
Eq.~\eqref{eq:complete-response-example}.

\begin{center}
\begin{minipage}{\columnwidth}
\makeatletter
\def\@captype{table}
\makeatother
\centering
\caption{Integration convergence for the $e=0.8$ reference BH used in
the waveform comparisons. The integration begins at
$r=r_H(1+\epsilon_H)$ [Eq.~\eqref{eq:integration-starting-offset}].}
\label{tab:reference-integration-convergence}
\small\setlength{\tabcolsep}{4pt}
\begin{tabular}{|r|r|r|r|}
\hline
$\epsilon_H$&Relative tolerance&$e$&$D$\\
\hline
$10^{-5}$&$2\times10^{-10}$&0.7999999998&0.3644734312\\
$10^{-6}$&$2\times10^{-10}$&0.8000000000&0.3644734322\\
$10^{-7}$&$2\times10^{-12}$&0.8000000000&0.3644734323\\
\hline
\end{tabular}
\end{minipage}
\end{center}

On the fixed-charge, fixed-area family, neighboring solutions have
different $\phi_\infty$, masses, and scalar charges. For the BH
identified with body $I$ in the binary, we fit
$\ah_I=-Q_s/M_{\rm BH}$ [Eq.~\eqref{eq:scalar-map}] as a function of
$\phi_\infty$. Its first and second derivatives give $\bh_I$ and $c_I$.
The independent fit to $\ln(M_{\rm BH}/r_H)$ gives the same mass
responses, because $r_H$ and $G$ are fixed and
$M_{\rm BH}=Gm_I$.
The horizon value $\phi_H$ parametrizes the numerical family, but
the fit variable and differentiation variable are $\phi_\infty$:
\begin{equation}
\bh_I=\left.\frac{\partial\ah_I}{\partial\phi_\infty}\right|_0,
\qquad
c_I=\left.\frac{\partial^2\ah_I}{\partial\phi_\infty^2}\right|_0.
\label{eq:fixed-area-charge-responses}
\end{equation}
Here the subscript $0$ denotes the reference solution
$\phi_\infty=0$ on the fixed-charge, fixed-area family.
We check the fixed-area first law~\eqref{eq:fixed-area-first-law}
by verifying that $\partial M_{\rm BH}/\partial\phi_\infty+Q_s$
approaches zero as numerical errors decrease.
The step $\Delta\phi_H$ below is the difference between adjacent
horizon-scalar values used in these fits.

The mass varies along this family, so $e=\mathcal Q/M_{\rm BH}$
also varies. For the positive-branch reference solution at $e=0.8$
and $\beta_{\rm ESM}=-5$, the first line gives the horizon data.
The remaining lines give the mass responses in Eq.~\eqref{eq:mass-expansion}:
\begin{align}
\phi_H&=0.310185060838,\quad \bar Q=0.490494082140,\nonumber\\
 \ah_I&=-0.36447343233,\quad \bh_I=-2.2034205098,\nonumber\\
 c_I&=32.47638288.
\label{eq:complete-response-example}
\end{align}
For this check, we use nine solutions at
$\phi_H+j\Delta\phi_H$ ($j=-4,\ldots,4$), centered on the reference
horizon value above. We fit sixth-degree polynomials in $\phi_\infty$
to $\ah_I=-Q_s/M_{\rm BH}$ and $\ln(M_{\rm BH}/r_H)$.
Their derivatives give $c_I=\partial^2\ah_I/\partial\phi_\infty^2$
and the independent estimate
$\partial^3\ln(M_{\rm BH}/r_H)/\partial\phi_\infty^3$.
Horizon-scalar steps $\Delta\phi_H=0.002$, $0.001$, and $0.0005$ give
$c_I=32.47636$, $32.47638$, and $32.47638$, respectively.
At the smallest step, the two estimates agree within $10^{-5}$.
The opposite branch has $(-\ah_I,\bh_I,-c_I)$.
The charge integral, fixed-area first law, and step convergence
provide independent numerical diagnostics.

\section{Conservative two-body dynamics}
\label{app:unreduced}

The worldline action determines two inputs to the waveform: the
1PN relative Lagrangian~\eqref{eq:Lrelative} and the 2PN coefficients
$\varepsilon_2,h_\gamma$ in Eq.~\eqref{eq:circular-2pn-preparation}.
We first derive the individual interactions at 1PN. We then
evaluate the 2PN action on the sequence of circular orbits.

\subsection{Worldline action and 1PN relative Lagrangian}

In the harmonic coordinates of Sec.~\ref{sec:conservative}, we write
the near-zone metric $g_{\mu\nu}$ of Eq.~\eqref{eq:action} as
$\dd s^2=-e^{2U}(\dd t-\omega_i\dd x^i)^2
+e^{-2U}\tilde g_{ij}\dd x^i\dd x^j$.
At leading order $U$ is the Newtonian potential. Here $\omega_i$
is the gravitomagnetic potential and $\tilde g_{ij}$ the spatial
metric after factoring out $e^{-2U}$ in this parametrization.
The scalar perturbation $\chi=\phi-\phi_\infty$ enters the mass
expansion~\eqref{eq:mass-expansion}.
The potentials $\Phi^{\rm G}=A_0^{\rm G}$ and $A_i^{\rm G}$ are the
temporal and spatial components of the Gaussian-normalized Maxwell
potential in Eq.~\eqref{eq:gaussian-normalization}.

For prescribed trajectories we fix harmonic coordinates, solve the
near-zone field equations, and substitute their conservative
solutions into the gauge-fixed action. After removing constant
rest masses, self-energies, and boundary terms, the resulting
orbital (Fokker) action is
\begin{equation}
\left.S_{\rm total}^{\rm(gauge\ fixed)}\right|_{\rm field\ solutions}
=\int\dd t\,[L_N+L_{1\rm PN}+\ord{Mv^6}].
\label{eq:unreduced-Fokker}
\end{equation}
Here $L_N$ and $L_{1\rm PN}$ are the Newtonian orbital Lagrangian and
its 1PN correction, and $M=m_A+m_B$. The near-zone counting is
$U,\chi\sim v^2$, $\omega_i\sim v^3$, and
$\tilde g_{ij}-\delta_{ij}\sim v^4$; the latter couples to particle
velocities only from 2PN order.

The integrand for body $I$ in the point-particle
action~\eqref{eq:point-particle} is
$-m_I(\phi_\infty+\chi)\dd\tau_I/\dd t
-\qG{I}(\Phi^{\rm G}+v_I^iA_i^{\rm G})$ in Gaussian normalization.
The potentials $U_I,\chi_I,\Phi_I^{\rm G}$ are the regular fields
$U,\chi,\Phi^{\rm G}$ evaluated at $\bm x_I$ with the self-field
removed. The same prescription applies to the vector potentials.
Expanding the proper-time factor in these fields through $v^4$ gives
\begin{align}
\frac{\dd\tau_I}{\dd t}={}&1+U_I-\frac{v_I^2}{2}
 +\frac{U_I^2}{2}+\frac32U_Iv_I^2-\frac{v_I^4}{8}\nonumber\\
&-\omega_i(\bm x_I)v_I^i+\ord{v^6}.
\label{eq:worldline-proper-time-expansion}
\end{align}
Multiplying this expression by the expanded $-m_I(\phi_\infty+\chi_I)$
gives the gravitational and scalar couplings, while the Maxwell
current supplies the electric and magnetic couplings. The resulting
worldline Lagrangian for body $I$, with its constant rest mass
removed, is
\begin{equation}
\begin{aligned}[b]
L_{{\rm wl},I}={}&m_I\left(\frac{v_I^2}{2}+\frac{v_I^4}{8}
                       -U_I-\ah_I\chi_I\right)\\
 &+m_I\left(\omega_i(\bm x_I)v_I^i-\frac32U_Iv_I^2
                       +\frac12\ah_I\chi_Iv_I^2\right)\\
 &-\frac{m_I}{2}\left[U_I^2+2\ah_IU_I\chi_I
                       +(\ah_I^2+\bh_I)\chi_I^2\right]\\
 &-\qG{I}\left(\Phi_I^{\rm G}+v_I^i A_i^{\rm G}(\bm x_I)
 \right).
\end{aligned}
\label{eq:unreduced-worldline}
\end{equation}
These local vertices are supplemented by bulk propagators,
retardation, and nonlinear Einstein--Maxwell terms.

With $f_I=|\bm y-\bm x_I|^{-1}$, the Newtonian fields are
\begin{align}
U^{[0]}&=-G(m_Af_A+m_Bf_B),
\label{eq:unreduced-leading-U}\\
 \chi^{[0]}&=-G(m_A\ah_Af_A+m_B\ah_Bf_B),
\label{eq:unreduced-leading-scalar}\\
 \Phi^{\rm G[0]}&=\qG{A}f_A+\qG{B}f_B.
\label{eq:unreduced-leadingfields}
\end{align}
On shell, the quadratic field action cancels half of the linear
source coupling, so each pair interaction is counted once. The Newtonian orbital
Lagrangian is therefore
$L_N=(m_Av_A^2+m_Bv_B^2)/2+Gm_Am_B(1+\ah_A\ah_B)/r
-\qG{A}\qG{B}/r$.
Its kinetic and gravitational, scalar, and electric terms reduce to
$L_N=\mu_r(v^2/2+\kappa/r)$ in the center-of-mass frame, the
leading part of Eq.~\eqref{eq:Lrelative}.

We group the velocity-dependent 1PN corrections into three terms.
The term $L_{v^2}$ comes from the local $U_Iv_I^2$ and
$\chi_Iv_I^2$ couplings in Eq.~\eqref{eq:unreduced-worldline};
$L_{\omega}$ comes from exchange of the gravitomagnetic
potential $\omega_i$; and $L_{\rm ret}$ is the conservative
correction for the finite propagation time of the gravitational
and scalar potentials. With $v_I^r=\bm n\cdot\bm v_I$, they are
\begin{align}
L_{v^2}&=\frac{Gm_Am_B(3-\ah_A\ah_B)}{2r}(v_A^2+v_B^2),
\label{eq:unreduced-local-velocity}\\
 L_{\omega}&=-\frac{4Gm_Am_B}{r}\bm v_A\cdot\bm v_B,
\label{eq:unreduced-gravitomagnetic}\\
 L_{\rm ret}&=\frac{Gm_Am_B(1+\ah_A\ah_B)}{2r}
       (\bm v_A\cdot\bm v_B-v_A^r v_B^r).
\label{eq:unreduced-velocitypieces}
\end{align}
The static quadratic worldline terms use the leading companion
fields $U_I=-Gm_J/r$ and $\chi_I=-Gm_J\ah_J/r$, with $J\ne I$.
Their contribution is
$-G^2m_Im_J^2[(1+\ah_I\ah_J)^2+\bh_I\ah_J^2]/(2r^2)$
for each $I$. The term proportional to $\bh_I$ encodes the
fixed-charge, fixed-area response defined in
Eq.~\eqref{eq:betahat-definition}.

The electromagnetic interaction contributes two additional 1PN
terms. The transverse Maxwell field sourced by the spatial-current
coupling $-\qG{I}v_I^iA_i^{\rm G}$ in
Eq.~\eqref{eq:unreduced-worldline} produces the velocity-dependent
electromagnetic interaction, called the Darwin term,
$\qG{A}\qG{B}(\bm v_A\cdot\bm v_B+v_A^r v_B^r)/(2r)$.
This contribution includes magnetic exchange. We evaluate it in
Coulomb gauge, which gives the same two-body interaction as a
covariant Maxwell gauge up to a total derivative.
A separate 1PN term comes from the metric dependence of the
bulk Maxwell action: expanding the static factor
$e^{-2U}(\nabla\Phi^{\rm G})^2/(8\pi)$ gives
$-(4\pi)^{-1}\int\dd^3y\,
U(\nabla\Phi^{\rm G})^2$.
Inserting Eqs.~\eqref{eq:unreduced-leading-U} and
\eqref{eq:unreduced-leadingfields} and removing local
self-energy pieces yields the finite two-body contribution
$G\qG{A}\qG{B}(m_A+m_B)/r^2
-G[m_B(\qG{A})^2+m_A(\qG{B})^2]/(2r^2)$.
For example, the needed finite parts are
$\mathrm{FP}\!\int\dd^3y\,f_B|\nabla f_A|^2=-2\pi/r^2$
and
$\int\dd^3y\,f_B\nabla f_A\cdot\nabla f_B=2\pi/r^2$.
The analogous bulk term quadratic in the magnetic field first
contributes at higher order. The condition $\mu_{,\phi}(0)=0$
excludes a linear $\chi F^2$ coupling at 1PN.

The 1PN correction $L_{1\rm PN}$ in Eq.~\eqref{eq:unreduced-Fokker}
is the sum of the kinetic correction $(m_Av_A^4+m_Bv_B^4)/8$,
Eqs.~\eqref{eq:unreduced-local-velocity}--\eqref{eq:unreduced-velocitypieces},
the quadratic worldline terms, and both electromagnetic contributions:
\begin{align}
L_{1\rm PN}={}&\frac{m_Av_A^4+m_Bv_B^4}{8}\nonumber\\
&+\frac{Gm_Am_B}{2r}\biggl[(3-\ah_A\ah_B)(v_A^2+v_B^2)\nonumber\\
&-(7-\ah_A\ah_B)\bm v_A\cdot\bm v_B
 -(1+\ah_A\ah_B)v_A^rv_B^r\biggr]\nonumber\\
&-\frac{G^2m_Am_B}{2r^2}\biggl[
 m_A\{(1+\ah_A\ah_B)^2+\ah_A^2\bh_B\}\nonumber\\
&+m_B\{(1+\ah_A\ah_B)^2+\ah_B^2\bh_A\}\biggr]\nonumber\\
&+\frac{\qG{A}\qG{B}}{2r}(\bm v_A\cdot\bm v_B+v_A^rv_B^r)\nonumber\\
&+\frac{G\qG{A}\qG{B}}{r^2}(m_A+m_B)\nonumber\\
&-\frac{G}{2r^2}\bigl[m_B(\qG{A})^2+m_A(\qG{B})^2\bigr].
\label{eq:unreduced-L}
\end{align}
This correction is expressed in the individual variables of the two
bodies. Combining it with $L_N$
and using $\bm v_A=X_B\bm v$ and $\bm v_B=-X_A\bm v$ in the
1PN terms gives the relative Lagrangian~\eqref{eq:Lrelative}.
In particular, $v_A^2+v_B^2=(1-2\nu)v^2$,
$\bm v_A\cdot\bm v_B=-\nu v^2$, and $v_A^rv_B^r=-\nu\dot r^2$.
Together with $\qG{A}\qG{B}=Gm_Am_Be_Ae_B$, these identities
give the velocity coefficients $\cC$ and $\nu g$ in
Eq.~\eqref{eq:Lrelative}. The $r^{-2}$ terms combine into $\cK$
in Eq.~\eqref{eq:CK}. This yields the action before variation.
On the sequence used for $E(x)$ the radial-velocity terms vanish.
The pure-gravity limit reproduces the Einstein--Infeld--Hoffmann
Lagrangian; the scalar-only limit agrees with
Ref.~\cite{Almeida:2024uph}, and the charge-dependent terms agree
with Eq.~(4.8) of Ref.~\cite{Gupta:2022spq}. The full matched response determines
$\ah_I,\bh_I$ for the chosen microscopic coupling.

\subsection{Binding energy and separation through 2PN}
\label{app:conservative-2pn}

To obtain $\varepsilon_2$ and $h_\gamma$ in
Eq.~\eqref{eq:circular-2pn-preparation}, we evaluate the two-body
Lagrangian on a circular orbit of fixed $r,\Omega$. We denote it by
$L_{\rm hel}$ because the configuration has helical symmetry: a time
translation $\Delta t$ accompanied by a rotation $\Omega\Delta t$
leaves the orbit invariant. We set $w=r^2\Omega^2$ and
$\gamma=\kappa/r$. All masses and responses are matched at
$\phi_\infty=0$. A term followed by $\pm(A\leftrightarrow B)$
is added or subtracted again with all body labels exchanged.
The Newtonian and 1PN terms are Eq.~\eqref{eq:Lrelative} with
$\dot r=0$, $v^2=w$; adding the 2PN terms gives
\begin{align}
\frac{L_{\rm hel}}{\mu_r}={}&\frac w2+\gamma
 +\frac{1-3\nu}{8}w^2+\frac{\cC}{2g}\gamma w
 -\frac{\cK}{2g^2}\gamma^2\nonumber\\
&+\frac{1-5\nu+5\nu^2}{16}w^3\nonumber\\
&+B_6\gamma w^2+C_6\gamma^2w+D_6\gamma^3.
\label{eq:complete-helical-lagrangian}
\end{align}
The coefficients $B_6,C_6,D_6$ multiply the interaction terms
$\gamma w^2$, $\gamma^2w$, and $\gamma^3$, respectively.
Since $w\sim\gamma\sim v^2$, all three terms are of order $v^6$,
which is 2PN relative to the Newtonian Lagrangian of order $v^2$.
The subscript 6 denotes this velocity order. The separate $w^3$
term follows from the 2PN expansion of the free-particle action.
The explicit expressions for $B_6,C_6,D_6$, including the mixed
ESM interactions, are given below in
Eqs.~\eqref{eq:complete-linear-potential}--\eqref{eq:complete-static-gauge}.
The gravitational--scalar and electric contributions were evaluated
from the unreduced 2PN Lagrangians of
Refs.~[\citealp{Almeida:2024uph}, \citealp{Placidi:2025xyi}], respectively,
using the acceleration
$\ddot{\bm x}_I=-\Omega^2\bm x_I$.
The neutral-gravity contribution common to the two Lagrangians
is included once.

At fixed $\Omega$, $r\partial_r=2w\partial_w-\gamma\partial_\gamma$.
Radial stationarity and the energy on this sequence can be written as
\begin{align}
0&=2w\frac{\partial L_{\rm hel}}{\partial w}
       -\gamma\frac{\partial L_{\rm hel}}{\partial\gamma},
\label{eq:complete-circular-stationarity}\\
E&=2w\frac{\partial L_{\rm hel}}{\partial w}-L_{\rm hel}.
\label{eq:complete-helical-energy}
\end{align}
The orbital phase $\Phi$ is cyclic. Its conjugate momentum is the
conserved $L_{\rm orb}$, equal to $|\bm r\times\bm p|$ for the
1PN Lagrangian of Sec.~\ref{sec:conservative}. On the circular
sequence, $\dot r=0$ and $\dot\Phi=\Omega$, so
\begin{align}
L_{\rm orb}&=\left(\frac{\partial L_{\rm hel}}{\partial\Omega}\right)_r,
\label{eq:complete-orbital-angular-momentum}\\
E&=\Omega L_{\rm orb}-L_{\rm hel}.
\label{eq:complete-circular-legendre-transform}
\end{align}
These identities also hold for the unreduced, acceleration-dependent
Lagrangian. In the orbital coordinates $r,\Phi$, a uniform circular
solution has $\ddot r=\ddot\Phi=0$; the derivatives of the Lagrangian
with respect to these accelerations are constant, so their time
derivatives in the generalized momenta vanish. The nonzero Cartesian
acceleration $\ddot{\bm x}_I=-\Omega^2\bm x_I$ is already included
in $L_{\rm hel}$. At fixed $r$, $\gamma$ is constant and
$\Omega(\partial L_{\rm hel}/\partial\Omega)_r
=2w\,\partial L_{\rm hel}/\partial w$, which gives
Eq.~\eqref{eq:complete-helical-energy}.
To determine $h_\gamma$, we insert the expansion
$\gamma=x(1+f_\gamma x+h_\gamma x^2)+\ord{x^4}$ from
Eq.~\eqref{eq:circular-2pn-preparation} into $w=x^3/\gamma^2$.
Expanding the inverse square gives
\begin{equation}
w=x\left[1-2f_\gamma x+(3f_\gamma^2-2h_\gamma)x^2\right]
 +\ord{x^4}.
\label{eq:complete-circular-w-expansion}
\end{equation}
Evaluating the derivatives in the radial stationarity condition
\eqref{eq:complete-circular-stationarity} gives, through 2PN,
\begin{align}
0={}&w-\gamma+\frac{1-3\nu}{2}w^2
 +\frac{\cC}{2g}\gamma w+\frac{\cK}{g^2}\gamma^2\nonumber\\
&+\frac{3(1-5\nu+5\nu^2)}{8}w^3
 +3B_6\gamma w^2-3D_6\gamma^3.
\label{eq:complete-radial-condition-expanded}
\end{align}
The $C_6\gamma^2w$ term cancels between the two derivatives.
Substituting the expansions of $\gamma$ and $w$, the coefficient
of $x^2$ reproduces $f_\gamma$ in Eq.~\eqref{eq:energy}.
The coefficient of $x^3$ must also vanish, giving
\begin{align}
0={}&-3h_\gamma+3f_\gamma^2\nonumber\\
&+f_\gamma\left[-2(1-3\nu)-\frac{\cC}{2g}
                         +\frac{2\cK}{g^2}\right]\nonumber\\
&+\frac{3(1-5\nu+5\nu^2)}8+3(B_6-D_6).
\label{eq:complete-radius-coefficient-condition}
\end{align}
This equation determines $h_\gamma$ in terms of the already known
$f_\gamma$ and the 2PN interaction coefficients.

To obtain $\varepsilon_2$, we evaluate
Eq.~\eqref{eq:complete-helical-energy} explicitly:
\begin{align}
\frac{E}{\mu_r}={}&\frac w2-\gamma
 +\frac{3(1-3\nu)}8w^2
 +\frac{\cC}{2g}\gamma w+\frac{\cK}{2g^2}\gamma^2\nonumber\\
&+\frac{5(1-5\nu+5\nu^2)}{16}w^3\nonumber\\
&+3B_6\gamma w^2+C_6\gamma^2w-D_6\gamma^3.
\label{eq:complete-energy-w-gamma}
\end{align}
Substitution of the same expansions, followed by elimination of
$h_\gamma$ using the radial condition above, gives
\begin{align}
E(x)={}&-\frac{\mu_r x}{2}\biggl\{1+\varepsilon_1x
+\biggl[3f_\gamma^2-\frac{1-5\nu+5\nu^2}{8}\nonumber\\*
&-2(B_6+C_6+D_6)\biggr]x^2\biggr\}
 +\ord{\mu_r x^4}.
\label{eq:complete-circular-energy-expanded}
\end{align}
Comparison with Eq.~\eqref{eq:circular-2pn-preparation} identifies
the coefficient of $x^2$ inside the braces as $\varepsilon_2$.
Finally, substituting $f_\gamma$ from Eq.~\eqref{eq:energy} into
this coefficient and the radial condition yields
\begin{align}
\varepsilon_2={}&\frac13\left[\frac{1-3\nu}{2}
                  +\frac{\cC}{2g}+\frac{\cK}{g^2}\right]^2\nonumber\\
&-\frac{1-5\nu+5\nu^2}{8}-2(B_6+C_6+D_6),
\label{eq:complete-energy}\\
h_\gamma={}&\frac{1-3\nu-3\nu^2}{24}
 -\frac{(1-3\nu)\cC}{12g}
 +\frac{\cC\cK}{6g^3}\nonumber\\
&+\frac{\cK^2}{3g^4}+B_6-D_6.
\label{eq:complete-radius-conversion}
\end{align}
These are the two conservative inputs used in the QD balance law
and in converting the source amplitudes to $x$.

The coefficient $B_6$ of $\gamma w^2$ in the Lagrangian
\eqref{eq:complete-helical-lagrangian} is
\begin{align}
B_6={}&\frac1{8g}\bigl[7-\ah_A\ah_B-33\nu
 +7\ah_A\ah_B\nu\nonumber\\
&-(1+\ah_A\ah_B)\nu^2+e_Ae_B\nu(3+\nu)\bigr].
\label{eq:complete-linear-potential}
\end{align}
The coefficient $C_6$ of $\gamma^2w$ in
Eq.~\eqref{eq:complete-helical-lagrangian} is the sum of
gravitational--scalar and electric contributions,
$C_6=C_{6,\rm sc}+C_{6,\rm em}$.
In the explicit 2PN terms the leading center-of-mass positions give
$v_A^2=X_B^2w$, $v_B^2=X_A^2w$,
$\bm v_A\cdot\bm v_B=-\nu w$, and
$r\bm n\cdot\ddot{\bm x}_B=X_Aw$.
Substitution into the $G^2/r^2$ terms gives
\begin{align}
C_{6,\rm sc}={}&\frac1{4g^2}\biggl\{X_B\biggl[
 \bigl(7-6\ah_A\ah_B+(\ah_A\ah_B)^2\nonumber\\
&+(\bh_A-2)\ah_B^2\bigr)X_B^2\nonumber\\
&+(8-8\ah_A\ah_B-2\ah_B^2)X_A^2\nonumber\\
&+(14-16\ah_A\ah_B-4\ah_B^2)\nu\nonumber\\
&+(4\ah_A\ah_B+2(\ah_A\ah_B)^2
                     +2\bh_A\ah_B^2)X_A\biggr]\nonumber\\
&+(A\leftrightarrow B)\biggr\},
\label{eq:complete-PQ}\\
C_{6,\rm em}={}&\frac1{2g^2}\biggl\{
 X_Ae_A^2(-3\nu-2X_B^2)-\frac12X_B^3e_B^2\nonumber\\
&+X_Ae_Ae_B(2\nu+X_B^2)+(A\leftrightarrow B)\biggr\}.
\label{eq:complete-electric-quadratic-potential}
\end{align}
The four terms in the scalar square bracket come from $v_A^2$,
$v_B^2$, $\bm v_A\cdot\bm v_B$, and radial acceleration,
respectively. The unreduced scalar--tensor Lagrangian of
Ref.~\cite{Almeida:2024uph} [Eq.~(79) in arXiv:2402.13996v2]
and the charged Lagrangian in Eq.~(18) of
Ref.~\cite{Placidi:2025xyi} both contain explicit accelerations.
Their radial components follow from $\ddot{\bm x}_I=-\Omega^2\bm x_I$
on the orbit used to construct $L_{\rm hel}$.

The coefficient $D_6$ multiplies $\gamma^3$ in
Eq.~\eqref{eq:complete-helical-lagrangian}.
Since $\gamma^3=\kappa^3/r^3$, this term collects the
velocity-independent interactions proportional to $1/r^3$.
To display the origin of these interactions, we write
$D_6=D_{6s}+D_{6v}+D_{6sv}+D_{6\mu}$.
The part $D_{6s}$ contains the gravitational--scalar interactions,
including the pure-gravity terms, and $D_{6v}$ contains the electric
interactions from the Einstein--Maxwell action. The mixed part
$D_{6sv}$ contains products of scalar responses and electric charges.
We list $D_{6\mu}$ separately because it comes from the direct
scalar--Maxwell vertex $\chi^2F^2$ and is explicitly proportional
to $\mu_{,\phi\phi}(0)$. Thus the last two parts both describe mixed
interactions, distinguished by the explicit gauge-coupling derivative.
All four contributions are fixed by the theory and BH parameters
already defined in the main text. Their explicit expressions are
\begin{align}
D_{6s}={}&\frac1{2g^3}\biggl\{X_A^2\biggl[
1+\frac53\ah_A\ah_B+(\ah_A\ah_B)^2
 +\frac13(\ah_A\ah_B)^3\nonumber\\
&+(\bh_B+\frac23)\ah_A^2(1+\ah_A\ah_B)
 +\frac13c_B\ah_A^3\biggr]\nonumber\\
&+\nu\bigl[3+7\ah_A\ah_B+5(\ah_A\ah_B)^2
 +(\ah_A\ah_B)^3\nonumber\\
&+2\bh_A\ah_B^2(1+\ah_A\ah_B)
       +\bh_A\bh_B\ah_A\ah_B\bigr]\nonumber\\
&+(A\leftrightarrow B)\biggr\},
\label{eq:complete-Z}\\
D_{6v}={}&\frac1{g^3}\biggl[3\nu(e_Ae_B)^2-(1+6\nu)e_Ae_B\nonumber\\
&+\left(\frac12X_A^2+\nu\right)e_A^2
 +\left(\frac12X_B^2+\nu\right)e_B^2\biggr],
\label{eq:complete-static-electric}\\
D_{6sv}={}&\frac1{g^3}\biggl[
 \frac{\ah_A\ah_B}{6}(X_A^2e_A^2+X_B^2e_B^2)
 -6\nu\ah_A\ah_Be_Ae_B\nonumber\\
&-\frac{e_Ae_B}{3}(X_A^2\ah_A^2+X_B^2\ah_B^2)\biggr],
\label{eq:complete-static-mixed}\\
D_{6\mu}={}&\frac{\mu_{,\phi\phi}(0)}{12g^3}\biggl[
2e_Ae_B(X_A^2\ah_A^2+X_B^2\ah_B^2)\nonumber\\
&-\ah_A\ah_B(X_A^2e_A^2+X_B^2e_B^2)\biggr].
\label{eq:complete-static-gauge}
\end{align}
The $X_A^2$ and $\nu$ brackets in $D_{6s}$ collect the static
$G^3m_A^3m_B/(2r^3)$ and $G^3m_A^2m_B^2/(2r^3)$ terms, together
with their exchanged partners, before division by $\mu_r\gamma^3$.
Their mass-response factors come from Eq.~\eqref{eq:mass-expansion}.
For the mixed term $D_{6sv}$, the electrostatic energy shifts $U_A$
by $G[(\qG{B})^2/2-\qG{A}\qG{B}]/r^2$, with the exchanged result
at $B$. Inserting these shifts in the worldline coupling
$-m_I\ah_I U_I\chi_I$ gives
$\ah_A\ah_B[(X_A^2e_A^2+X_B^2e_B^2)/2-2\nu e_Ae_B]$ in
$g^3D_{6sv}$. The remaining terms come from the coupling of the
scalar and electrostatic spatial stresses through $\tilde g_{ij}$.
The direct gauge term follows from the static vertex
\begin{equation}
\mu_r\gamma^3D_{6\mu}=\frac{\mu_{,\phi\phi}(0)}{16\pi}
 \operatorname{FP}\!\int\dd^3y\,(\chi^{[0]})^2
 |\bm\nabla\Phi^{\rm G[0]}|^2 .
\label{eq:static-gauge-vertex}
\end{equation}
For instance, integrating by parts gives
$\mathrm{FP}\int f_A^2\bm\nabla f_A\cdot\bm\nabla f_B\,\dd^3y=4\pi/(3r^3)$
and $\mathrm{FP}\int f_A f_B|\bm\nabla f_A|^2\,\dd^3y=-2\pi/(3r^3)$.
Together with the exchanged terms these yield Eq.~\eqref{eq:complete-static-gauge}.
The last two pieces contribute $-2(D_{6sv}+D_{6\mu})$ to
$\varepsilon_2$ and $-(D_{6sv}+D_{6\mu})$ to $h_\gamma$.
For $\ah_I=\bh_I=c_I=0$, the energy~\eqref{eq:complete-energy}
reproduces Eq.~(85) of Ref.~\cite{AlonzoArtilesKraus:2026review}
for arbitrary masses and electric charge ratios with $g>0$.

\section{Tensor source moments for the instantaneous waveform}
\label{app:tensor-moments}

The instantaneous tensor strain in
Eq.~\eqref{eq:tensor-waveform-1pn} requires the mass quadrupole
$I_{ij}$ through 1PN, the leading mass octupole $I_{ijk}$ and
mass hexadecapole $I_{ijkl}$, and the leading current quadrupole
$J_{ij}$ and current octupole $J_{ijk}$.
Here we obtain their binary expressions in the relative variables
$\bm r,\bm v$ of Sec.~\ref{sec:conservative}.
Our starting points are the Newtonian source density and the
general-rank 1PN mass source~\eqref{eq:mass-moment-general-1pn}
given below. The latter uses the coupled near-zone fields of
Appendix~\ref{app:unreduced}. We differentiate the moments with the
conservative dynamics of Sec.~\ref{sec:conservative} and
project the strain~\eqref{eq:tensor-waveform-1pn} onto the observer's
polarizations. This yields the time-domain polarizations and the
dominant mode coefficient in
Eqs.~\eqref{eq:tensor-pn-polarizations}--\eqref{eq:tensor-mode-coefficient}.

Appendix~\ref{app:complete-2pn} gives the higher tensor orders promoted
by $b/x$ in the QD Fourier waveform and in the QD memory. The Fourier
polarizations use the angular factors in
Eqs.~\eqref{eq:polarization-angular-harmonics}--\eqref{eq:angular-Y22},
and the memory uses the angular projection in
Eq.~\eqref{eq:memory-rate-nlo}.

We use the STF mass and current moments $I_L$ and $J_L$ of
Sec.~\ref{sec:tensor-amplitude-1pn}, with $L=i_1\cdots i_\ell$ and
$\ell\geq2$ for tensor radiation. The STF product $y_{\langle L\rangle}$
of the integration coordinate and its value $x_I^{\langle L\rangle}$
at body $I$ are defined before Eq.~\eqref{eq:stf-cartesian-products}.
At Newtonian order, conservation of the effective source in
Eq.~\eqref{eq:tensor-wave-equation} gives
\begin{align}
I_L^{\rm N}&=\int\dd^3y\,\rho\,y_{\langle L\rangle}
       =\sum_{I=A,B}m_I x_I^{\langle L\rangle},\nonumber\\
 J_L^{\rm N}&=\sum_{I=A,B}m_I x_I^{\langle i_1}\cdots x_I^{i_{\ell-1}}
              (\bm x_I\times\bm v_I)^{i_\ell\rangle},
\label{eq:tensor-leading-stf-definitions}
\end{align}
where $\rho=\sum_I m_I\delta^{(3)}(\bm y-\bm x_I)$.
Using $\bm x_A=X_B\bm r$, $\bm x_B=-X_A\bm r$ and the
corresponding velocities gives
\begin{align}
I_L^{\rm N}&=\mu_r
 \left[X_B^{\ell-1}+(-1)^\ell X_A^{\ell-1}\right]
 r_{\langle L\rangle},\nonumber\\
 J_L^{\rm N}&=\mu_r
 \left[X_B^\ell+(-1)^{\ell-1}X_A^\ell\right]
 r_{\langle i_1}\cdots r_{i_{\ell-1}}h_{i_\ell\rangle}.
\label{eq:tensor-leading-binary-reduction}
\end{align}
Here $h_{i_\ell}$ is the $i_\ell$ component of the specific kinetic
angular momentum $\bm h$ introduced in Sec.~\ref{sec:tensor-amplitude-1pn}.
For $\ell=2$, the first line gives
$I_{ij}^{\rm N}=\mu_r r_{\langle i}r_{j\rangle}$.
For the higher moments, $X_A+X_B=1$ and $X_AX_B=\nu$ give
\begin{align}
 I_{ijk}&=-\mu_r\Delta_m\,r_{\langle i}r_jr_{k\rangle},\quad
 I_{ijkl}=\mu_r(1-3\nu)r_{\langle i}r_jr_kr_{l\rangle},
 \label{eq:tensor-higher-mass}\\
 J_{ij}&=-\mu_r\Delta_m\,r_{\langle i}h_{j\rangle},\quad
 J_{ijk}=\mu_r(1-3\nu)r_{\langle i}r_jh_{k\rangle}.
 \label{eq:tensor-current-moments}
\end{align}
In Eq.~\eqref{eq:tensor-waveform-1pn}, $I_{ijk}^{(3)}$ and
$J_{ij}^{(2)}$ supply the relative-0.5PN terms, while
$I_{ijkl}^{(4)}$ and $J_{ijk}^{(3)}$ supply relative-1PN terms.
Their Newtonian source expressions therefore suffice at this accuracy.

The 1PN mass source contains compact and noncompact field energy,
including the static Maxwell cross-field term.
The Newtonian electric potential $\Phi^{\rm G[0]}$ is given in
Eq.~\eqref{eq:unreduced-leadingfields}. For the harmonic STF
polynomial $y_{\langle L\rangle}$, the finite-part integral is
\begin{align}
\operatorname{FP}\int\dd^3y\,y_{\langle L\rangle}\,
       \frac{|\bm\nabla\Phi^{\rm G[0]}|^2}{4\pi}
 &=\frac{q_A^{\rm G}q_B^{\rm G}}r
       (x_A^{\langle L\rangle}+x_B^{\langle L\rangle}).
\label{eq:review-Maxwell-mass-moment}
\end{align}
Self terms are scaleless in this prescription. Integration by parts,
with $\nabla^2y_{\langle L\rangle}=0$ and
$\nabla^2|\bm y-\bm x_I|^{-1}=-4\pi\delta^{(3)}(\bm y-\bm x_I)$,
proves this identity.
It combines with the compact scalar mass shift and gravitational
source to give the static coupling $g=(1+\ah_A\ah_B)-(e_Ae_B)$ for every rank.
At 1PN the general-rank source is
\begin{align}
I_L=\sum_{I=A,B}m_I\bigg\{&x_I^{\langle L\rangle}
 \left(1+\frac32v_I^2-\frac{Gm_Jg}{r}\right)\nonumber\\
 &+\frac{\dd^2(|\bm x_I|^2x_I^{\langle L\rangle})/\dd t^2}{2(2\ell+3)}\nonumber\\
 &-\frac{4(2\ell+1)}{(\ell+1)(2\ell+3)}
       \frac{\dd}{\dd t}(v_I^ax_I^{\langle aL\rangle})\bigg\}\nonumber\\*
 &\quad+\ord{\mu_r r^\ell v^4},
\label{eq:mass-moment-general-1pn}
\end{align}
Here $J\ne I$ labels the companion, and $\bm x_I$ is the position
of body $I$. The two derivative terms account for retardation and mass
flow. The remainder is measured against the scale $\mu_r r^\ell$,
which also applies when the Newtonian moment vanishes by symmetry.

It remains to calculate the 1PN correction to $I_{ij}$, which
enters the leading term of Eq.~\eqref{eq:tensor-waveform-1pn}.
We set $\ell=2$ in the general-rank source
\eqref{eq:mass-moment-general-1pn}, for which the two derivative
weights become $1/14$ and $-20/21$.
The Newtonian center-of-mass substitutions in the explicit correction
then give
\begin{align}
\frac{I_{ij}}{\mu_r}={}&
 \left[1+\frac32(1-3\nu)v^2
       -(1-2\nu)\frac\kappa r\right]r_{\langle i}r_{j\rangle}\nonumber\\*
 &+\frac{1-3\nu}{14}\frac{\dd^2}{\dd t^2}
                  (r^2r_{\langle i}r_{j\rangle})\nonumber\\*
 &-\frac{20(1-3\nu)}{21}\frac{\dd}{\dd t}
                  (v^a r_{\langle a}r_i r_{j\rangle}).
\label{eq:tensor-mass-quadrupole-before-reduction}
\end{align}
The common 1PN displacement of the worldlines contributes nothing
to $I_{ij}^{\rm N}$ because
$\sum_I m_I\bm x_I^{\rm N}=0$.
The derivatives in Eq.~\eqref{eq:tensor-mass-quadrupole-before-reduction}
already carry 1PN order. We evaluate them at fixed $r$ with
$\bm r\cdot\bm v=0$, $\ddot{\bm r}=-\kappa\bm r/r^3$, and
$v^2=\kappa/r=\gamma$ in the explicit 1PN terms. The result is
\begin{equation}
 \frac{I_{ij}}{\mu_r}=\biggl[1-\frac{1+39\nu}{42}\gamma\biggr]
 r_{\langle i}r_{j\rangle}
 +\frac{11(1-3\nu)}{21}r^2v_{\langle i}v_{j\rangle}.
 \label{eq:tensor-mass-quadrupole}
\end{equation}
This is the 1PN mass quadrupole required by the main-text waveform
\eqref{eq:tensor-waveform-1pn} and tensor luminosity
\eqref{eq:tensor-1pn}.
When differentiating it, we use 1PN motion in its Newtonian term
and Newtonian motion in its explicit 1PN correction.

For $m=2$, the projection of $v_{\langle i}v_{j\rangle}$ is
$-\Omega^2$ times that of $r_{\langle i}r_{j\rangle}$.
Thus the two explicit 1PN terms together contribute $(27\nu-23)x/42$
to the normalized $(2,2)$ mode.
The conversion $r^2\Omega^2=x(1-2f_\gamma x)+\ord{x^3}$
adds $-2f_\gamma x$, giving
$k_{22}=(27\nu-23)/42-2f_\gamma$ in
Eq.~\eqref{eq:tensor-mode-coefficient}.
Together with the higher moments above, the same projection gives
the plus and cross polarizations in
Eqs.~\eqref{eq:tensor-polarization-half-plus}--\eqref{eq:tensor-polarization-coefficients}.

\section{Dipole sources and the 1PN luminosities}
\label{app:radiative-reduction}

The scalar and electric dipoles in Eqs.~\eqref{eq:circular-scalar-dipole}
and~\eqref{eq:circular-vector-dipole} determine both the energy lost
by the binary and the angular distribution of that energy. Here we
derive their 1PN coefficients at fixed harmonic separation $r$, and
then express their power in terms of $x$. We also obtain the tensor
luminosity coefficient $t_1$ from the modes of
Sec.~\ref{sec:tensor-amplitude-1pn}.

In the center-of-mass frame, the two positions receive the same
1PN correction,
\begin{align}
\bm x_A&=X_B\bm r+\delta\bm x_{\rm cm},\qquad
 \bm x_B=-X_A\bm r+\delta\bm x_{\rm cm},\nonumber\\
 \delta\bm x_{\rm cm}&=\frac{\nu\Delta_m}{2}
              \left(v^2-\frac\kappa r\right)\bm r.
\label{eq:cm-shift-1pn}
\end{align}
Newtonian radial balance gives $v^2=\kappa/r$, so this shift
drops out of both dipoles at 1PN.

For the scalar dipole, the normalized compact source
$m_{I,\phi}\,\dd\tau_I/\dd t$ contributes
$-(B_\alpha/2+T_\alpha/g)\gamma\,\bm r$ to $\bm D_s/\mu_r$.
The first part comes from time dilation and the
second from the static field and scalar response. The combinations
$B_\alpha,T_\alpha$ are defined in Eqs.~\eqref{eq:scalar-octupole-weight}
and~\eqref{eq:scalar-potential-weight}. The retardation of the leading
source adds
\begin{equation}
\left.\bm D_s\right|_{\rm ret}
 =\frac{\mu_r B_\alpha}{10}\frac{\dd^2(r^2\bm r)}{\dd t^2}.
\label{eq:scalar-dipole-retardation}
\end{equation}
The factor $1/10$ is the dipole value of the scalar retardation weight
$1/[2(2\ell+3)]$. At fixed $r$,
$\dd^2(r^2\bm r)/\dd t^2=-r^2\Omega^2\bm r=-\gamma\bm r$ at
Newtonian order. Adding the proper-time and retardation contributions
therefore gives the coefficient $-3B_\alpha/5$ in
Eq.~\eqref{eq:circular-scalar-dipole}.

The normalized electric dipole $\bm D_v/(\sqrt G\,\mu_r)$ has a
charge-retardation contribution $-B_e\gamma\bm r/10$. The $i$th
component of its transverse-current contribution is
$-(3B_e/10)\,\dd(r_{\langle i}r_{j\rangle}v^j)/\dd t$.
Since $\bm r\cdot\bm v=0$, $r_{\langle i}r_{j\rangle}v^j=-r^2v_i/3$.
Differentiating gives another $-B_e\gamma\bm r/10$. The field source
\eqref{eq:maxwell-bulk-dipole} adds $-\Delta_v\gamma\bm r/g$.
These three terms yield Eq.~\eqref{eq:circular-vector-dipole}.

Both dipoles obey $\ddot{\bm D}_\sigma=-\Omega^2\bm D_\sigma$,
where $\sigma=s,v$. Replacing $r$ by
$(\kappa/x)(1-f_\gamma x)$ gives $d_{s1},d_{v1}$, the coefficients
of $x$ in the dipole acceleration~\eqref{eq:circular-radiative-dipoles}.
For a dipole acceleration truncated to its leading term
$\ddot{\bm D}_{\sigma0}$ and its 1PN correction
$\delta\ddot{\bm D}_\sigma$, the square is
\begin{equation}
\ddot{\bm D}_\sigma^{\,2}=\ddot{\bm D}_{\sigma0}^{\,2}+2\ddot{\bm D}_{\sigma0}\cdot\delta\ddot{\bm D}_\sigma+(\delta\ddot{\bm D}_\sigma)^2.
\label{eq:dipole-power-expansion}
\end{equation}
The cross term, weighted by $G/3$ or $2/3$ in
Eqs.~\eqref{eq:scalar-multipole-energy-flux}
and~\eqref{eq:vector-multipole-energy-flux}, gives the $x^5$
dipole corrections in Eqs.~\eqref{Fsc1}
and~\eqref{eq:circular-vector-flux-common}. At $x^6$ the squared
1PN term supplies $d_{\sigma1}^2$. The full dipole power at this
order also contains the interference $2\Delta_\sigma d_{\sigma2}$
[Eq.~\eqref{eq:delta1-complete}]. Only the square survives when
$\Delta_\sigma=0$.

The tensor power through $x^6$ follows independently by summing the
mode powers, each proportional to $m^2\Omega^2|h_{\ell m}|^2$.
Interference of the $(2,2)$ amplitude and its 1PN correction contributes
$2k_{22}$ relative to its leading power. The squares of the leading
$(2,1)$, $(3,3)$, and $(3,1)$ amplitudes in
Table~\ref{tab:complete-modes} contribute, in that order,
\begin{equation}
 t_1-2k_{22}
 =\left(\frac1{36}+\frac{1215}{896}+\frac1{8064}\right)\Delta_m^2.
 \label{eq:circular-tensor-flux-from-modes}
\end{equation}
The sum is $155/112$, giving Eq.~\eqref{eq:tensor-mode-flux-check}
since $\Delta_m^2=1-4\nu$. Inserting $k_{22}$ from
Eq.~\eqref{eq:tensor-mode-coefficient} recovers Eq.~\eqref{eq:tensor-coeff-compact}.

\section{Higher radiative moments for the waveform and memory}
\label{app:complete-2pn}

The instantaneous tensor strain and 1PN dipoles follow from
Appendices~\ref{app:tensor-moments} and~\ref{app:radiative-reduction}.
When $b\ne0$, the additional dipole power is proportional to $b/x$
relative to the leading tensor power. Its product with a 2PN tensor
or conservative correction proportional to $x^2$ is of order $bx$,
within the relative-1PN QD waveform and memory.
Table~\ref{tab:pn-input-inventory} lists the source orders this requires.

We use the separation--frequency relation of Appendix~\ref{app:conservative-2pn}
to express the scalar and electric corrections in terms of $x$.
They determine $\delta_1$ in Eq.~\eqref{eq:delta1-complete}. We then
derive the tensor coefficients for the spectral modes
\eqref{eq:complete-spectral-modes} and flux~\eqref{eq:qd-tensor-series}.
The exchange notation follows Appendix~\ref{app:conservative-2pn}.

\subsection{Scalar and electric sources used in the QD flux}
This subsection supplies $d_{s2},d_{v2}$ and
$\mathfrak q_{s1},\mathfrak q_{v1}$ for the luminosity coefficient
$\delta_1$ in Eq.~\eqref{eq:delta1-complete}.
The 2PN dipoles and 1PN radiating quadrupoles both contribute at $x^6$.
The dipoles at fixed separation are given in
Eqs.~\eqref{eq:circular-scalar-dipole} and~\eqref{eq:circular-vector-dipole}.
When differentiating their instantaneous sources, we hold $r,\Omega$
fixed and use $\dot\Phi=\Omega$, so $\ddot{\bm D}_\sigma=-\Omega^2\bm D_\sigma$.
Inverting $\gamma=\kappa/r$ in Eq.~\eqref{eq:circular-2pn-preparation} gives
\begin{equation}
\Omega^2r=\frac{x^2}{\kappa}
 \left[1-f_\gamma x+(f_\gamma^2-h_\gamma)x^2+\ord{x^3}\right].
\label{eq:dipole-radius-factor}
\end{equation}
The term $-f_\gamma x$ corrects each leading dipole. Together
with the fixed-separation source it gives $d_{s1},d_{v1}$ in
Eq.~\eqref{eq:circular-radiative-dipoles}, including the Maxwell
field term~\eqref{eq:maxwell-bulk-dipole}. The $x^2$ term gives the
common conversion proportional to $(f_\gamma^2-h_\gamma)\Delta_\sigma$
in $d_{\sigma2}$ below.

Both $d_{s2}$ and $d_{v2}$ receive a contribution from the common
displacement $\delta\bm x_{\rm cm}$ of the two bodies. The shift
\eqref{eq:cm-shift-1pn} vanishes at 1PN on a circular orbit. At
order $rx^2$, its correction from the 1PN velocity--separation
relation combines with the explicit 2PN position terms to give
$\bm x_A=X_B\bm r+\delta\bm x_{\rm cm}$ and
$\bm x_B=-X_A\bm r+\delta\bm x_{\rm cm}$, so that
$\bm x_A-\bm x_B=\bm r$ is unchanged. The required correction is
\begin{align}
\frac{\delta\bm x_{\rm cm}}{r x^2}={}&\frac{\nu}{g^2}\biggl\{
\frac{\Delta_m}{8}\bigl[g^2+(27-5\ah_A\ah_B-3e_Ae_B)g
\nonumber\\
&-4(1+\ah_A\ah_B)^2\bigr]\nonumber\\
&-\frac12\bigl[X_A^2\ah_A^2\bh_B-X_B^2\ah_B^2\bh_A\nonumber\\
&\quad-X_A(1+X_B)e_A^2+X_B(1+X_A)e_B^2\bigr]\biggr\}\bm n.
\label{eq:complete-com}
\end{align}
The mass-weighted scalar and electric charge ratios are
$S_0=X_A\ah_A+X_B\ah_B$ [Eq.~\eqref{eq:scalar-cm-coefficient}]
and $\bar e=X_Ae_A+X_Be_B$ [Eq.~\eqref{eq:dipole-channel-coefficients}],
respectively. Substituting the shifted positions into the leading
dipole moments gives
\begin{align}
\sum_I m_I\ah_I\bm x_I
 &=\mu_r\Delta_s\bm r+MS_0\delta\bm x_{\rm cm},
\label{eq:complete-scalar-position-shift}\\
\sum_I\qG{I}\bm x_I
 &=\sqrt G\left(\mu_r\Delta_v\bm r
                  +M\bar e\delta\bm x_{\rm cm}\right).
\label{eq:complete-electric-position-shift}
\end{align}
With $\mu_r=M\nu$ and the normalization of
Eq.~\eqref{eq:circular-radiative-dipoles}, the common displacement
contributes $S_0\bm n\cdot\delta\bm x_{\rm cm}/(\nu r x^2)$ to the
scalar dipole coefficient $d_{s2}$ in Eq.~\eqref{eq:complete-dipole-sources}
and $\bar e\bm n\cdot\delta\bm x_{\rm cm}/(\nu r x^2)$ to the electric
dipole coefficient $d_{v2}$ in Eq.~\eqref{eq:complete-radiative-dipoles}.
Setting $\ah_I=e_I=0$ gives
$\delta\bm x_{\rm cm}=3\nu\Delta_m r x^2\bm n$.

The terms in the 2PN dipole coefficients $d_{s2},d_{v2}$ that do not
contain $\delta\bm x_{\rm cm}$ are obtained by expanding the
point-particle source densities and their retardation corrections
through relative 2PN, including the source terms carried by the
gravitational, scalar, and Maxwell fields, and converting the
orbital radius to $x$.
For example, the scalar kinematic factors combine as
$\sqrt{1-v_I^2}(1-v_I^2/10+v_I^4/280)
=1-3v_I^2/5-v_I^4/14+\ord{v_I^6}$;
the electric dipole factor is
$1-v_I^2/5+3v_I^4/280+\ord{v_I^6}$.
The velocity--separation relation
$w=\gamma-3f_\gamma\gamma^2+\ord{\gamma^3}$ also turns the 1PN
velocity terms into the displayed $f_\gamma B_\alpha$ and
$f_\gamma B_e$ contributions. Combining these terms, the mass
responses~\eqref{eq:mass-expansion}, the displacement above, and
the quadratic scalar--Maxwell interaction gives the required
second-order radiative coefficients directly:
\begin{align}
d_{s2}={}&(f_\gamma^2-h_\gamma)\Delta_s
 -\frac{X_B^4\ah_A-X_A^4\ah_B}{14}
 +\frac95f_\gamma B_\alpha\nonumber\\
&+\frac{\Delta_m(\ah_A+\ah_B)+4(X_B\ah_B-X_A\ah_A)}{g}\nonumber\\
&+\frac1{g^2}\biggl[\biggl\{
 gX_B\biggl(\ah_A\Bigl[-2X_A^2+\frac{X_A}{2}
                    -\frac75X_B^2-4\nu\Bigr]\nonumber\\
&+(\ah_A^2+\bh_A)\ah_B
                    \Bigl[\frac{X_A}{2}+\frac35X_B^2\Bigr]\biggr)\nonumber\\
&+\ah_A\Bigl[\frac12X_B^2(1+e_B^2)+\nu g\Bigr]\nonumber\\
&+(\ah_A^2+\bh_A)
 \bigl[\nu\{(\ah_B^2+\bh_B)\ah_A+\ah_B\}+X_B^2\ah_B\bigr]\nonumber\\
&+\frac12(\ah_A^3+3\ah_A\bh_A+c_A)X_B^2\ah_B^2
 \biggr\}-(A\leftrightarrow B)\biggr]\nonumber\\
&+\frac{S_0}{\nu}\frac{\bm n\cdot\delta\bm x_{\rm cm}}{r x^2}
 +\frac{\mu_{,\phi\phi}(0)}{4g^2}\biggl[
 X_B\ah_Ae_B^2(1+X_A)\nonumber\\
&-X_A\ah_Be_A^2(1+X_B)+2\nu e_Ae_B\Delta_s\biggr],
\label{eq:complete-dipole-sources}
\\
d_{v2}={}&(f_\gamma^2-h_\gamma)\Delta_v
 +\frac3{280}(X_B^4e_A-X_A^4e_B)+\frac35f_\gamma B_e\nonumber\\
&-\frac1g\biggl[\frac{87+24\nu}{40}\Delta_v
                  +\frac58\Delta_m(e_A+e_B)\biggr]\nonumber\\
&+\frac{\bar e}{\nu}\frac{\bm n\cdot\delta\bm x_{\rm cm}}{r x^2}
 +\frac{\mu_{,\phi\phi}(0)}{2g^2}S_0(\ah_Ae_B-\ah_Be_A).
\label{eq:complete-radiative-dipoles}
\end{align}
Here $-(A\leftrightarrow B)$ subtracts the entire preceding braced
expression after exchanging the body labels. \mbox{The term}
$(1/2)(\ah_A^3+3\ah_A\bh_A+c_A)X_B^2\ah_B^2$
inside the $g^{-2}$ bracket of Eq.~\eqref{eq:complete-dipole-sources},
together with its subtracted exchanged counterpart, gives the direct
$c_I$ contribution
$[c_AX_B^2\ah_B^2-c_BX_A^2\ah_A^2]/(2g^2)$.
The mass expansion~\eqref{eq:mass-expansion} gives the identity
\begin{equation}
\frac{1}{m_I}\frac{\partial^3m_I}{\partial\phi_\infty^3}
=\ah_I^3+3\ah_I\bh_I+c_I.
\label{eq:complete-third-mass-response}
\end{equation}
Here the derivatives are taken with respect to the asymptotic scalar
$\phi_\infty$ at fixed electric flux $\mathcal Q_I$, horizon area
$A_{H,I}$, and microscopic coupling $\beta_{\rm ESM}$, and are
evaluated at $\phi_\infty=0$. The orbital-conversion term
$(f_\gamma^2-h_\gamma)\Delta_s$ also depends on $c_I$ through
$h_\gamma$. These formulas remain finite when
$\Delta_s$ or $\Delta_v$ vanishes, and therefore also cover binaries
whose leading dipoles vanish.

At the matching vacuum,
$\mu(\phi_\infty+\chi)=1+\mu_{,\phi\phi}(0)\chi^2/2+\cdots$.
This term generates the displayed scalar--Maxwell contributions.
In the electric effective density it is a spatial divergence,
\mbox{$\mu_{,\phi\phi}(0)\bm\nabla\cdot(\chi^2\bm\nabla\Phi^{\rm G})/(8\pi)$}.
Its volume integral is a vanishing surface term, so it modifies the
dipole without changing the conserved charge. Taking the dipole moment and integrating by parts leaves
$-\mu_{,\phi\phi}(0)\int\chi^2\bm\nabla\Phi^{\rm G}\,\dd^3y/(8\pi)$.
With the fields of Appendix~\ref{app:unreduced} and
$\mathrm{FP}\int f_A^2\bm\nabla f_B\,\dd^3y=-4\pi\bm n/r$,
this gives the factor $S_0(\ah_Ae_B-\ah_Be_A)$ displayed in
Eq.~\eqref{eq:complete-radiative-dipoles}. In the scalar source the
same vertex gives the density
$-\mu_{,\phi\phi}(0)\chi|\bm\nabla\Phi^{\rm G}|^2/(8\pi)$.
Its first spatial moment yields the final bracket of
Eq.~\eqref{eq:complete-dipole-sources}. The separate metric correction to the electric density
is already included at 1PN in Eq.~\eqref{eq:maxwell-effective-density}.
The BH mass responses used here are $\ah_I,\bh_I,c_I$, defined in
Sec.~\ref{sec:response-completion}. The additional scalar--Maxwell
source is fixed by $\mu_{,\phi\phi}(0)$, the second derivative of
the gauge kinetic function with respect to the geometric scalar
$\phi$. Writing this function as
$\mu(\phi)=e^{-\alpha_{\rm H}\phi^2}$, as in
Eq.~\eqref{eq:geometric-action}, gives
$\mu_{,\phi\phi}(0)=-2\alpha_{\rm H}=-4\beta_{\rm ESM}$.

The quadrupole inputs in Eq.~\eqref{eq:delta1-complete} are obtained
from the scalar and electric moments normalized in
Eq.~\eqref{eq:channel-quadrupole-moments}. At fixed $r$, the scalar
proper-time correction and the retardation correction contribute
$-1/2$ and $-2/7$, respectively, to the coefficient multiplying
$X_B^3\ah_A+X_A^3\ah_B$ in $\mathfrak q_{s1}$
[Eq.~\eqref{eq:complete-scalar-quadrupole}]. Their sum is $-11/14$.
The third powers refer to the mass fractions $X_A,X_B$; the scalar
responses $\ah_A,\ah_B$ enter linearly in this combination.
For the electric quadrupole, retardation and the transverse-current
term contribute $-2/7$ and $-4/21$, respectively, to the coefficient
multiplying $X_B^3e_A+X_A^3e_B$ in $\mathfrak q_{v1}$
[Eq.~\eqref{eq:complete-quadrupoles}], giving $-10/21$.
The companion potentials generate the two $g^{-1}$ terms in
$\mathfrak q_{s1}$ and the term $\Delta_m\Delta_v/g$ in
$\mathfrak q_{v1}$. Finally, converting the orbital radius using
$r^2=(\kappa/x)^2[1-2f_\gamma x+\cdots]$ adds
$-2f_\gamma\Sigma_s$ and $-2f_\gamma\Sigma_v$ to
$\mathfrak q_{s1}$ and $\mathfrak q_{v1}$, respectively.
The resulting quadrupole corrections are
\begin{align}
\mathfrak q_{s1}={}&-2f_\gamma\Sigma_s
 -\frac{11}{14}(X_B^3\ah_A+X_A^3\ah_B)\nonumber\\
&-\frac{(1+\ah_A\ah_B)(X_B^2\ah_A+X_A^2\ah_B)}{g}\nonumber\\
&-\frac{X_B^2\bh_A\ah_B+X_A^2\bh_B\ah_A}{g},
\label{eq:complete-scalar-quadrupole}\\
\mathfrak q_{v1}={}&-2f_\gamma\Sigma_v
 -\frac{10}{21}(X_B^3e_A+X_A^3e_B)
 +\frac{\Delta_m\Delta_v}{g}.
\label{eq:complete-quadrupoles}
\end{align}
They enter the luminosity through
$2\Sigma_\sigma\mathfrak q_{\sigma1}x$, as specified before
Eq.~\eqref{eq:delta1-complete}.

We next evaluate the scalar octupole, electric octupole, and magnetic
quadrupole powers already present in
Eq.~\eqref{eq:circular-extra-field-fluxes-x6}. Their leading moments
are $\Psi_{ijk}=\mu_r B_\alpha r_{\langle i}r_jr_{k\rangle}$,
$Q_{ijk}=\sqrt G\mu_r B_e r_{\langle i}r_jr_{k\rangle}$, and
$\mathcal M_{ij}=\sqrt G\mu_r B_e r_{\langle i}h_{j\rangle}$
[Sec.~\ref{sec:angular-completion}]. For
$\bm r=r(\cos\Phi,\sin\Phi,0)$ and
$\bm h=r^2\Omega(0,0,1)$, the required contractions are
\begin{align}
\left[(r_{\langle i}r_jr_{k\rangle})^{(4)}\right]^2
 &=\frac{8202}{5}r^6\Omega^8,
\label{eq:complete-octupole-contraction}\\
\left[(r_{\langle i}h_{j\rangle})^{(3)}\right]^2
 &=\frac12r^6\Omega^8.
\label{eq:complete-magnetic-contraction}
\end{align}
The scalar octupole, electric octupole, and magnetic quadrupole
enter Eq.~\eqref{eq:circular-extra-field-fluxes-x6} with weights
$G/630$, $2/945$, and $1/45$, respectively. Inserting the two
contractions above and using $r^6\Omega^8=x^6/\kappa^2$ at leading
order yields their contribution to the dimensionless flux coefficient,
\begin{equation}
\left.\delta_1\right|_{\Psi_{ijk},Q_{ijk},\mathcal M_{ij}}
=\frac{1367}{3360}\left(B_\alpha^2+\frac43B_e^2\right)
 +\frac{B_e^2}{576}.
\label{eq:complete-higher-multipole-power}
\end{equation}
This is the last line of Eq.~\eqref{eq:delta1-complete}. Its last
term comes from the magnetic quadrupole.

\subsection{Tensor amplitudes and tensor flux used in the waveform}
\label{sec:tensor-source-completion}
We now give the tensor inputs to the spectral amplitudes in
Eq.~\eqref{eq:complete-spectral-modes} and the luminosity series
$T(x)$ in Eq.~\eqref{eq:qd-tensor-series}.
The dominant mode is the tensor $(\ell,m)=(2,2)$ strain $h_{22}$
defined in Eq.~\eqref{eq:tensor-h22}. Extending its instantaneous
contribution through relative 2PN order gives
\begin{equation}
\left.h_{22}\right|_{\rm inst}=-8\sqrt{\frac{\pi}{5}}\,
 \frac{G\mu_r x}{D_L}e^{-2i\Phi}
 \left[1+k_{22}x+z_{22}x^2\right].
\label{eq:complete-instantaneous-quadrupole-mode}
\end{equation}
The bracket defines the instantaneous part of $H_{22}$ in
Eq.~\eqref{eq:normalized-source-modes}. Its 1PN coefficient $k_{22}$
is given in Eq.~\eqref{eq:tensor-mode-coefficient}. At 2PN the
source correction and conversion from $r$ to $x$ give
\begin{align}
z_{22}={}&3f_\gamma^2-2h_\gamma
          +\frac{72\nu-17}{21}f_\gamma\nonumber\\
&+\frac1{g^2}\biggl[
 \frac{3271\nu^2-26431\nu-2461}{1512}\nonumber\\
&+\frac{\ah_A\ah_B(3271\nu^2-13327\nu-781)}{756}\nonumber\\
&+\frac{(\ah_A\ah_B)^2(3271\nu^2-223\nu+395)}{1512}
\nonumber\\
&-\frac{X_A\ah_A^2+X_B\ah_B^2}{3}\nonumber\\
&+\frac14\ah_A^2\bh_B[1-\nu-\Delta_m(3\nu-1)]\nonumber\\
&+\frac14\ah_B^2\bh_A[1-\nu+\Delta_m(3\nu-1)]\nonumber\\
&+\frac32(X_A^3e_A^2+X_B^3e_B^2)\nonumber\\
&-\frac{e_Ae_B(3271\nu^2-19627\nu+689)}{756}\nonumber\\
&+\frac{(e_Ae_B)^2(3271\nu^2-6019\nu+1571)}{1512}\nonumber\\
&-\frac{\ah_A\ah_Be_Ae_B(3271\nu^2-2743\nu+605)}{756}
\biggr].
\label{eq:complete-tensor-quadrupole}
\end{align}
The $3f_\gamma^2-2h_\gamma$ term is the 2PN radius conversion;
the remaining $f_\gamma$ term includes iteration of the lower-order
source on the 1PN circular orbit. The square bracket contains the
instantaneous GR, scalar, electric, and mixed source contributions.
This is the $z_{22}$ used both in the tensor amplitude and in $t_2$
below, as required by the balance law.

The relative-1PN amplitude corrections for the subdominant tensor
modes in Table~\ref{tab:complete-modes} are
\begin{align}
k_{21}={}&\frac1{28g}\bigl[(67-8\nu)(1+\ah_A\ah_B)
                   -84\ah_A\ah_B\nonumber\\
&\quad-4e_Ae_B(1-2\nu)\bigr]-3f_\gamma,
\label{eq:complete-mode-21}\\
k_{33}={}&\nu-1-3f_\gamma,
\label{eq:complete-mode-33}\\
k_{31}={}&\frac{1-5\nu}{3}-3f_\gamma,
\label{eq:complete-mode-31}\\
k_{32}={}&\frac1g\biggl[
 \frac{(1+\ah_A\ah_B)(167-475\nu-5\nu^2)}{90(1-3\nu)}\nonumber\\
&-\frac83\ah_A\ah_B
 +\frac{e_Ae_B(13-65\nu+5\nu^2)}{90(1-3\nu)}\biggr]-4f_\gamma,
\label{eq:complete-mode-32}\\
k_{42}={}&\frac{3-125\nu+345\nu^2}{110(1-3\nu)}-4f_\gamma,
\label{eq:complete-mode-42}\\
k_{44}={}&\frac{-153+655\nu-435\nu^2}{110(1-3\nu)}-4f_\gamma.
\label{eq:complete-mode-corrections}
\end{align}
The positive-mass range in Eq.~\eqref{eq:symmetric-mass-ratio}
gives $1-3\nu\geq1/4$ in these normalization denominators.
For the mass octupole, we use the general-rank source
\eqref{eq:mass-moment-general-1pn} derived in Appendix~\ref{app:tensor-moments}.
At $\ell=3$, the two derivative weights are $1/18$ and $-7/9$.
Because $\bm x_I\cdot\bm v_I=0$, the STF identity
\begin{equation}
 v_I^a x_I^{\langle aijk\rangle}
 =-\frac{|\bm x_I|^2}{7}\frac{\dd}{\dd t}
                   x_I^{\langle ijk\rangle}
\end{equation}
reduces their sum to
$(|\bm x_I|^2/6)\,\dd^2(x_I^{\langle ijk\rangle})/\dd t^2$.
The intrinsic mass-octupole factor is
$(3/2-m^2/6)(1-2\nu)-(1-\nu)$.
Adding the radius conversion $-3f_\gamma$ gives $k_{33}$ for $m=3$
and $k_{31}$ for $m=1$ above.
The cross term between the two Coulomb fields in
Eq.~\eqref{eq:review-Maxwell-mass-moment} contributes
$e_Ae_B(1-\nu)/g$ to both coefficients.

The main-text tensor series~\eqref{eq:qd-tensor-series} has
$t_1=97/336-17\nu/4-4f_\gamma$ and the mass tail
$t_{3/2}=4\pi/g$ [Eq.~\eqref{eq:tensor-mass-tail-coefficient}].
Adding the mode powers gives its 2PN coefficient
\begin{align}
t_2={}&2z_{22}+k_{22}^2
 +\frac{\Delta_m^2}{2}
       \left(\frac{k_{21}}9+\frac{1215k_{33}}{224}
                            +\frac{k_{31}}{2016}\right)\nonumber\\
 &+\frac{9280}{3969}(1-3\nu)^2.
\label{eq:complete-tensor-flux}
\end{align}
We use one finite-part prescription for the compact and field
sources, including the contact terms in derivatives of the
Newtonian potentials. The electric terms in the mass quadrupole
that determines $z_{22}$ in Eq.~\eqref{eq:complete-tensor-quadrupole}
combine the Maxwell energy density,
momentum density and stress with the field corrections to the
compact sources. Direct integration at fixed harmonic separation
reproduces the static matching to the neutral GR quadrupole and to the
exact Majumdar--Papapetrou family~\cite{Lucietti2021MP}. In the
latter the nonlinear static quadrupole correction vanishes.
Terms proportional to $(\gamma/g)(w-\gamma)$ can be redistributed
among unreduced source pieces without changing the 2PN circular
combination. The subsequent conversion to frequency requires the
attractive regime $g>0$.

When $e_A=e_B=0$, conversion to the Einstein-frame body parameters
of Appendix~A of Ref.~\cite{Sennett:2016klh} reproduces the
instantaneous $z_{22}$ and all seven $k_{\ell m}$ from its Eq.~(67).
This comparison retains arbitrary scalar responses and mass ratio.
In GR the binding energy and tensor flux give
\begin{align}
\varepsilon_2&=-\frac{27}{8}+\frac{19\nu}{8}-\frac{\nu^2}{24},\nonumber\\
 t_2&=-\frac{44711}{9072}+\frac{9271\nu}{504}+\frac{65\nu^2}{18}.
\end{align}
In the Einstein--Maxwell limit, $k_{33}$, $k_{31}$, $z_{22}$,
and hence $t_2$ differ in general from the values obtained from the
ancillary file of Ref.~\cite{Placidi:2026radiation} (arXiv:2609.02825v2)
after conversion to our frequency variable and mode normalization.
The instantaneous Maxwell luminosity agrees through $x^6$ for arbitrary
charge-to-mass ratios with $g>0$ (Sec.~\ref{sec:fourier-waveform}).

For $b\ne0$, the leading dipole term $b/x$ in Eq.~\eqref{eq:qd-flux}
promotes the 2PN tensor-flux term $t_2 x^2$ to relative 1PN
in the QD balance. The equal-ratio RN binary has $b=0$,
so its waveform and memory in Secs.~\ref{sec:fourier-waveform}
and~\ref{sec:memory-qd-full} require only the lower tensor orders.

\section{Integration of the QD balance kernel}
\label{app:qd-integration}

This appendix derives the harmonic Fourier phase
\eqref{eq:qd-phase} by integrating the time and orbital-phase
balance equations~\eqref{eq:waveform-balance-kernel}.
The dimensionless functions $T(x)$ and $S(x)$ are the tensor and
scalar-plus-Maxwell luminosities after division by
$\mathcal F_0x^5$, defined in
Eqs.~\eqref{eq:qd-tensor-series} and~\eqref{eq:qd-flux}.
We use $N_E=-2E'(x)/\mu_r$ from Eq.~\eqref{eq:qd-energy-slope}.
The kernel~\eqref{eq:qd-kernel} is $N_E/T-SN_E/T^2$ to first order
in $S/T$ at fixed conservative parameters. The two factors needed
in this product have different PN truncations:
\begin{align}
\frac{N_E}{T}&=1+(2\varepsilon_1-t_1)x+\ord{x^{3/2}},\nonumber\\
\frac{N_E}{T^2}&=1+2(\varepsilon_1-t_1)x-2t_{3/2}x^{3/2}\nonumber\\
&\quad+(3\varepsilon_2-4\varepsilon_1t_1+3t_1^2-2t_2)x^2
+\ord{x^{5/2}}.
\label{eq:qd-time-kernel-expansion}
\end{align}
Multiplication by $S=b/x+\delta_0+\tau_D\sqrt{x}+\delta_1 x+\cdots$
and collection of $x^{-1},1,\sqrt{x},x$ yield the four $a_j$ of
Eq.~\eqref{eq:qd-kernel-coefficients}. In particular, the displayed
$x^2$ term contributes to $a_1$ through $-b/x$. Below we first
integrate these powers and give the finite-quadrupole waveform for
$b=0$. We then quantify the effect of truncating the radiative
expansion for the weak-dipole binary of
Sec.~\ref{sec:application-weak-dipole}.

For a single term $a_jx^j$, the equations to integrate are
\begin{equation}
\frac{\dd t}{\dd x}=\frac{5GMg^2}{64\nu}a_jx^{j-5},\qquad
\frac{\dd\Phi}{\dd x}=\frac{5g}{64\nu}a_jx^{j-7/2}.
\label{eq:qd-monomial-balance}
\end{equation}
The second follows from $\dot\Phi=\Omega=x^{3/2}/\kappa$.
Their contributions to time and orbital phase are
\begin{align}
t-t_c&=-\frac{5GMg^2}{64\nu}
             \frac{a_jx^{j-4}}{4-j},
\label{eq:QD-time}\\
 \Phi-\Phi_c&=-\frac{5g}{32\nu}
             \frac{a_jx^{j-5/2}}{5-2j}.
\label{eq:QD-time-phase}
\end{align}
The full solutions are sums over the four retained powers;
$t_c,\Phi_c$ are integration constants.
Inserting these expressions into the SPA phase
$\Psi_m=2\pi ft(x_m)-m\Phi(x_m)-\pi/4$ and using
$2\pi f=mx_m^{3/2}/\kappa$, the contribution from $a_j$ becomes
\begin{equation}
\left.\Psi_m\right|_{a_j}=
\frac{3mg}{256\nu}x_m^{-5/2}
 \frac{20a_jx_m^j}{(4-j)(5-2j)}.
\label{eq:qd-phase-single-power}
\end{equation}
The factor $20/[(4-j)(5-2j)]$ converts a kernel coefficient
into the coefficient inside the Fourier-phase bracket.
For $j=-1,0,1/2,1$, the four bracket terms are explicitly
$-4b/(7x_m)$, $a_0$, $10a_{1/2}\sqrt{x_m}/7$, and
$20a_1x_m/9$. Their sum gives Eq.~\eqref{eq:qd-phase}.
The stationary-point relation cancels the derivatives of $x_m(f)$
between the time and orbital-phase terms, leaving
$\dd\Psi_m/\dd f=2\pi t(x_m)$.

For $b=0$, positivity of the dipole squares implies
$\Delta_s=\Delta_v=0$.
We now keep the leading additional quadrupole flux unexpanded,
using $C_Q,k_Q$ from Eq.~\eqref{eq:finite-Q-defs}.
The total flux begins with
$\mathcal F_0x^5[C_Q+(t_1+\delta_1^{(b=0)})x]$.
Dividing $-E'(x)$ by this flux gives
\begin{equation}
\frac{\dd t}{\dd x}
 =\frac{5GMg^2}{64\nu C_Q}x^{-5}(1+k_Qx).
\label{eq:finite-Q-balance}
\end{equation}
This balance law determines both phase and amplitude.
For the phase, the $j=0,1$ integrations above yield
\begin{align}
\Psi_{m,Q}={}&2\pi ft_c-m\Phi_c-\frac\pi4\nonumber\\
 &+\frac{3mg}{256\nu C_Q}x_m^{-5/2}
          \left(1+\frac{20}{9}k_Qx_m\right).
\label{eq:finite-Q-time-phase}
\end{align}
Here $\Psi_{m,Q}$ is the harmonic SPA phase of the finite-quadrupole
$b=0$ solution introduced in the main text.
For the amplitude, $\dot\Omega=3\sqrt{x}\dot x/(2\kappa)$ in
Eq.~\eqref{eq:spa-sweep-amplitude} gives the sweep factor
\begin{equation}
\mathcal S_Q(x)=C_Q^{-1/2}\left(1+\frac{k_Qx}{2}\right),
\label{eq:finite-Q-sweep}
\end{equation}
relative to $\mathcal A_{0,\mathrm{QD},m}$ of
Eq.~\eqref{eq:qd-leading-sweep}.
Multiplying the normalized source mode $H_{\ell m}$ by
$\mathcal S_Q$ and retaining relative 1PN defines
$\mathcal B^Q_{\ell m}$ below.

For $m>0$ and $f>0$, we define $\widetilde h_{\ell m,Q}$ as the
SPA coefficient of the conjugate time-domain mode $h_{\ell m}^*$
on this $b=0$ inspiral, using the Fourier convention of
Sec.~\ref{sec:fourier-waveform}.
With the same common mode normalization as in the main text,
\begin{gather}
\widetilde h_{\ell m,Q}
 =-4\sqrt{\frac\pi5}\,\mathcal A_{0,\mathrm{QD},m}
       e^{-i\Psi_{m,Q}}[\mathcal B^Q_{\ell m}(x_m)]^*,
\label{eq:finite-Q-fourier-mode}\\
\begin{aligned}[b]
\mathcal B^Q_{22}&=C_Q^{-1/2}
        [1+(k_{22}+k_Q/2)x],\\
 \mathcal B^Q_{\ell m}\big|_{p_{\ell m}=1/2}
     &=C_Q^{-1/2}K_{\ell m}\sqrt x,\\
 \mathcal B^Q_{\ell m}\big|_{p_{\ell m}=1}
     &=C_Q^{-1/2}K_{\ell m}x.
\end{aligned}
\label{eq:finite-Q-spectral-modes}
\end{gather}
Thus $k_Q/2$ is the sweep correction added to the dominant source
correction $k_{22}$. The leading orders $p_{\ell m}$ and constants
$K_{\ell m}$ are those in Table~\ref{tab:complete-modes}.
The $b/x$ promotion is absent, so harmonics five and six do not
contribute through relative 1PN.
We reconstruct the polarizations as
\begin{subequations}
\label{eq:finite-Q-fourier-polarizations}
\begin{align}
\widetilde h_+&=\frac12\sum_{\ell,m>0}Y^+_{\ell m}\widetilde h_{\ell m,Q},
\label{eq:finite-Q-fourier-plus}\\
\widetilde h_\times&=-\frac i2\sum_{\ell,m>0}Y^-_{\ell m}\widetilde h_{\ell m,Q},
\label{eq:finite-Q-fourier-cross}
\end{align}
\end{subequations}
where both sums run over the retained modes. Equivalently, we obtain
these polarizations from Eqs.~\eqref{eq:complete-fourier-polarizations}
and~\eqref{eq:complete-fourier-cross} by replacing $\Psi_{m,\rm QD}$
with $\Psi_{m,Q}$ and $\mathcal B_{\ell m}$ with $\mathcal B^Q_{\ell m}$.
The $(2,2)$ mode yields the amplitude ratio
\eqref{eq:application-finite-Q-comparison} used in the applications.
Its Newtonian GR normalization is
$|\widetilde h_{22,N}^{\rm GR}|=4\sqrt{\pi/5}\,\mathcal A_0^{\rm GR}$.

The finite-quadrupole solution assumes $b=0$, $C_Q>0$, and small
PN corrections. It retains the squared 1PN dipoles in
$\delta_1^{(b=0)}$. Expanding it to first order in additional
radiation recovers the $b=0$ limit of the QD formulas.

For the weak-dipole binary in Sec.~\ref{sec:application-weak-dipole},
Table~\ref{tab:application-general-QD} lists the responses matched
at fixed electric charge and horizon area. Here $\beta_{\rm ESM}=-10$
gives $\mu_{,\phi\phi}(0)=-4\beta_{\rm ESM}=40$ for the geometric
scalar $\phi$. We obtain $g=0.7428364$ and $b=4.02113\times10^{-7}$.
Throughout the stated frequency interval,
$0.0701<\epsilon_{\rm QD}<0.0709$,
$|\varepsilon_1x|<0.00173$, and $|\varepsilon_2x^2|<1.15\times10^{-5}$.

\begin{center}
\begin{minipage}{\columnwidth}
\makeatletter\def\@captype{table}\makeatother
\centering\small\setlength{\tabcolsep}{3pt}
\caption{Matched positive-scalar-branch inputs for the nonzero-dipole
QD example at $\beta_{\rm ESM}=-10$. The responses $c_I$ are defined
in Eq.~\eqref{eq:third-response-definition}.}
\label{tab:application-general-QD}
\begin{tabular}{|c|c|r|r|r|}\hline
Body&$e_I$&$\ah_I$&$\bh_I$&$c_I$\\\hline
$A$&0.5200&$-0.11609785$&$-8.29729765$&1579.4381\\
$B$&0.5210&$-0.11848963$&$-8.01714974$&1440.1616\\\hline
\end{tabular}
\end{minipage}
\end{center}

Although the third responses $c_I$ are large near the bifurcation,
the regular scalar perturbation entering the mass expansion
\eqref{eq:mass-expansion} is small for this pair. At body $I$ the
companion $J\ne I$ produces $\chi_I=-Gm_J\ah_J/r+\ord{v^4}$
[Appendix~\ref{app:unreduced}]. Over the stated interval the largest
value of $|\bh_I\chi_I|$ is $0.00152$.
Halving the continuation step in the horizon scalar value $\phi_H$,
from $2.5\times10^{-4}$ to $1.25\times10^{-4}$, changes $c_A,c_B$
by less than $3\times10^{-5}$.

The radiative expansion is independent of PN counting. Here
$\epsilon_{\rm QD}\simeq0.07$, so the omitted second radiative order
has the nominal scale $\epsilon_{\rm QD}^2\simeq5\times10^{-3}$;
this is an order estimate, not an error bound. At $y_f=10^{-3}$,
the leading dipole terms in the phase bracket~\eqref{eq:qd-phase} and
the sweep factor~\eqref{eq:qd-sweep-m} are, respectively,
$-4b/(7x_f)=-2.8\times10^{-4}$ and $-b/(2x_f)=-2.5\times10^{-4}$.
The complete relative-1PN term in the phase bracket is $5.1\times10^{-3}$.
At fixed remaining inputs, setting $c_I$ or $\mu_{,\phi\phi}(0)$ to zero changes
$R_\Psi$ by $4.6\times10^{-6}$ or $1.2\times10^{-7}$, respectively;
omitting the $b$ times 2PN contribution to $a_1$ changes it by
$4.4\times10^{-8}$. These changes at fixed inputs are smaller than
the nominal second radiative order.

Energy balance gives
$\dd t/\dd x=-E'(x)/[\mathcal F_0x^5(T+S)]$, so the reciprocal
$1/(T+S)$ sets the time spent in a frequency interval and hence the
accumulated phase. The QD waveform expands this factor to first order
in $S/T$. Here the constant term $\delta_0=0.06985$ accounts for most
of $S$. To assess the sensitivity of the phase to this truncation,
we keep $\delta_0$ in the denominator and expand only in the remainder
$S-\delta_0$, using the same luminosities,
\begin{align}
\frac1{T+S}
 &=\frac1{T+\delta_0}-\frac{S-\delta_0}{(T+\delta_0)^2}
 +\mathcal{O}\!\left(\frac{(S-\delta_0)^2}{(T+\delta_0)^3}\right).
\label{eq:qd-constant-flux-comparison}
\end{align}
At $y_f=10^{-3}$, $|S-\delta_0|/(T+\delta_0)=2.4\times10^{-4}$.
Keeping $\delta_0$ in the denominator changes $R_\Psi$ from $1.1329$
to $1.1386$ at the same PN order, with the dipole retained in both
cases. The reported observables use the radiative expansion of
Sec.~\ref{sec:fourier-waveform}.

\section{Angular sources for the 1PN displacement memory}
\label{app:memory-completion}
We calculate the angular source coefficients $\mathscr R_j$
and $\mathscr T_j$ defined by the memory rate~\eqref{eq:memory-rate-qd-plus}
and used in its QD integral~\eqref{eq:memory-QD-final}.
We project the angular power with Eq.~\eqref{eq:memory-rate-nlo},
retaining interferences that integrate to zero in the luminosity.
In the orbital average, $\dd/\dd t=\Omega\partial_\Phi$ acts at fixed
$r,\Omega$. Their slow evolution enters through the balance law in
Sec.~\ref{sec:memory-qd-full}.

\subsection{Source moments beyond those required by the luminosity}
The projected scalar and Maxwell source $\mathscr R_j$ requires
the 1PN dipoles $d_{s1},d_{v1}$ in Eq.~\eqref{eq:circular-radiative-dipoles},
the 2PN dipoles $d_{s2},d_{v2}$ in Eqs.~\eqref{eq:complete-dipole-sources}
and~\eqref{eq:complete-radiative-dipoles}, and the 1PN quadrupoles
$\mathfrak q_{s1},\mathfrak q_{v1}$ in Eqs.~\eqref{eq:complete-scalar-quadrupole}
and~\eqref{eq:complete-quadrupoles}. We use $f_\gamma$ from
Eq.~\eqref{eq:energy} throughout. The factors $\Sigma_s,\Sigma_v$ in
Eq.~\eqref{eq:radiative-charge-combinations} weight the leading
quadrupoles, and $B_\alpha,B_e$ in
Eqs.~\eqref{eq:scalar-octupole-weight}--\eqref{eq:circular-octupole-weights}
weight the leading octupoles. Together with the mass-weighted
ratios $S_0,\bar e$ in
Eqs.~\eqref{eq:scalar-cm-coefficient}--\eqref{eq:dipole-channel-coefficients},
these combinations also express the rank-four moments in
Eqs.~\eqref{eq:memory-scalar-rank-four}--\eqref{eq:memory-electric-rank-four}.

We use the separation direction $\bm n=\bm r/r$ defined in
Sec.~\ref{sec:conservative} and its symmetric trace-free product
$n_{ijk}\equiv n_{\langle i}n_jn_{k\rangle}$.
For the 1PN correction to the scalar octupole from the companion
gravitational and scalar potentials, we define the weight
\begin{equation}
V_{s3}=X_B^3[\ah_A+(\ah_A^2+\bh_A)\ah_B]-(A\leftrightarrow B).
\label{eq:memory-new-weights}
\end{equation}
This weight enters $\Psi_{ijk}$ below and $\mathscr R_{s2}$ in
Eq.~\eqref{eq:memory-Rs2}. Extending the leading scalar and electric
octupoles $\Psi_{ijk}$ and $Q_{ijk}$ of
Eqs.~\eqref{eq:leading-scalar-octupole} and~\eqref{eq:leading-electric-octupole}
through relative 1PN gives
\begin{align}
\frac{\Psi_{ijk}}{\mu_r(\kappa/x)^3}={}&
 [B_\alpha-3xf_\gamma B_\alpha]n_{ijk}\nonumber\\
&-x\left[\frac{(1-2\nu)B_\alpha-\nu^2\Delta_s}{2}
         +\frac{V_{s3}}g\right]n_{ijk}\nonumber\\
&+\frac{x[(1-2\nu)B_\alpha-\nu^2\Delta_s]}{18}
                    \partial_\Phi^2n_{ijk},
\label{eq:memory-scalar-octupole-1pn}\\
\frac{Q_{ijk}}{\sqrt G\mu_r(\kappa/x)^3}={}&
 [B_e-3xf_\gamma B_e]n_{ijk}\nonumber\\
&-\frac{x(1-3\nu)\Delta_v}{g}n_{ijk}\nonumber\\
&+\frac{x[(1-2\nu)B_e-\nu^2\Delta_v]}{12}
                    \partial_\Phi^2n_{ijk}.
\label{eq:memory-octupole-1pn}
\end{align}
The scalar source on body $I$ is proportional to
$m_{I,\phi}\,\dd\tau_I/\dd t$, where
$m_{I,\phi}=\partial m_I/\partial\phi$. For an STF scalar moment
of rank $\ell$, the correction from the companion potentials
has the charge weight
\begin{align}
&X_B^\ell[\ah_A+(\ah_A^2+\bh_A)\ah_B]\nonumber\\
             &+(-X_A)^\ell[\ah_B+(\ah_B^2+\bh_B)\ah_A].
\label{eq:memory-static-scalar-weight}
\end{align}
The rank $\ell$ also equals the angular degree of the corresponding
scalar harmonic. In particular, $\ell=3$ is the octupole $\Psi_{ijk}$.
At $\ell=3$, the weight~\eqref{eq:memory-static-scalar-weight}
is $V_{s3}$ in Eq.~\eqref{eq:memory-new-weights}, which explains
the potential term $-xV_{s3}n_{ijk}/g$ in
Eq.~\eqref{eq:memory-scalar-octupole-1pn}.
The kinetic and retardation corrections are separate from the
potential correction in Eq.~\eqref{eq:memory-static-scalar-weight}.
For a scalar moment of rank $\ell$, they multiply the charge factor
$X_B^{\ell+1}\ah_A+(-1)^\ell X_A^{\ell+1}\ah_B$ with the
harmonic coefficient $-1/2-m^2/[2(2\ell+3)]$.
In the octupole~\eqref{eq:memory-scalar-octupole-1pn}, the kinetic
part is the term
$-x[(1-2\nu)B_\alpha-\nu^2\Delta_s]n_{ijk}/2$ in the second line.
The retardation part is the last line, proportional to
$\partial_\Phi^2n_{ijk}/18$. On a component with phase dependence
$e^{im\Phi}$, $\partial_\Phi^2$ acts as $-m^2$, so their combined
coefficient is $-1/2-m^2/18$ for $\ell=3$.

For an electric moment of rank $\ell$, retardation and transverse
current corrections multiply
$X_B^{\ell+1}e_A+(-1)^\ell X_A^{\ell+1}e_B$ with coefficient
$-m^2(\ell+3)/[2(\ell+1)(2\ell+3)]$.
Their combined contribution to the electric
octupole~\eqref{eq:memory-octupole-1pn} is its last line,
proportional to $\partial_\Phi^2n_{ijk}/12$.
Thus its coefficient on a harmonic $m$ is $-m^2/12$ for $\ell=3$.

The metric dependence of the Maxwell action induces the charge
density in the second term of Eq.~\eqref{eq:maxwell-effective-density}.
To obtain its contribution to the rank-$\ell$ electric moment, we
integrate this density against the STF polynomial $y_{\langle L\rangle}$
defined before Eq.~\eqref{eq:stf-cartesian-products}. This gives
\begin{align}
&-\frac{1}{2\pi}\operatorname{FP}\!\int\dd^3y\,y_{\langle L\rangle}
       \bm\nabla\cdot(U\bm\nabla\Phi^{\rm G})\nonumber\\
&\quad=\frac{G}{r}(m_A\qG{B}-m_B\qG{A})
       (x_A^{\langle L\rangle}-x_B^{\langle L\rangle}).
\label{eq:memory-static-maxwell-source}
\end{align}
Here the potentials are the leading fields in Appendix~\ref{app:unreduced}.
The polynomial is harmonic, $\nabla_{\bm y}^2y_{\langle L\rangle}=0$,
because the STF projection removes each Kronecker delta produced by
the Laplacian of the coordinate product.
Integrating by parts with $\nabla_{\bm y}^2 f_I=-4\pi\delta^{(3)}(\bm y-\bm x_I)$
then gives the second line. Self terms have zero finite part.
The binary reduction gives the relative
weight $-(\gamma/g)\Delta_v[X_B^\ell-(-X_A)^\ell]$.
For $\ell=3$ the bracket is $1-3\nu$, giving
the term $-x(1-3\nu)\Delta_v n_{ijk}/g$ in the second line of
Eq.~\eqref{eq:memory-octupole-1pn}.

For $\ell=1,m=1$, the scalar and electric kinetic/retardation
coefficients reduce to $-3/5$ and $-1/5$, the coefficients of
$B_\alpha$ and $B_e$ in the dipoles
\eqref{eq:circular-scalar-dipole} and~\eqref{eq:circular-vector-dipole}.
For $\ell=2,m=2$, they reduce to $-11/14$ and $-10/21$ in the
quadrupole corrections~\eqref{eq:complete-scalar-quadrupole}
and~\eqref{eq:complete-quadrupoles}.
For $e_A=e_B=0$, the scalar octupole through 1PN in
Eq.~\eqref{eq:memory-scalar-octupole-1pn} and the leading rank-four
and rank-five moments in Eqs.~\eqref{eq:memory-scalar-rank-four}
and~\eqref{eq:memory-scalar-rank-five} reproduce Eqs.~(B1d)--(B1f)
of Ref.~\cite{Bernard:2022noq} on a circular orbit, respectively.

For the rank-four and rank-five moments defined in
Sec.~\ref{sec:memory-qd-full}, substituting the Newtonian
center-of-mass positions $\bm x_A=X_B\bm r$ and
$\bm x_B=-X_A\bm r$ first gives the scalar weights
$X_B^3\ah_A+X_A^3\ah_B$ and $X_B^4\ah_A-X_A^4\ah_B$.
Using $X_A+X_B=1$ and $\nu=X_AX_B$, these reduce to
$(1-2\nu)\Sigma_s-\nu S_0$ and
$(1-2\nu)B_\alpha-\nu^2\Delta_s$, respectively.
Replacing $\ah_I$ by $e_I$ gives the electric weights.
The resulting moments are
\begin{align}
\Psi_{ijkl}&=\mu_r[(1-2\nu)\Sigma_s-\nu S_0]
                  r_{\langle i}r_jr_kr_{l\rangle},
\label{eq:memory-scalar-rank-four}\\
Q_{ijkl}&=\sqrt G\mu_r[(1-2\nu)\Sigma_v-\nu\bar e]
                  r_{\langle i}r_jr_kr_{l\rangle},
\label{eq:memory-electric-rank-four}\\
\Psi_{ijklm}&=\mu_r[(1-2\nu)B_\alpha-\nu^2\Delta_s]
                  r_{\langle i}r_jr_kr_lr_{m\rangle},
\label{eq:memory-scalar-rank-five}\\
Q_{ijklm}&=\sqrt G\mu_r[(1-2\nu)B_e-\nu^2\Delta_v]
                  r_{\langle i}r_jr_kr_lr_{m\rangle}.
\label{eq:memory-electric-rank-five}
\end{align}
Cross terms between these moments and lower-rank moments have
vanishing unweighted angular integrals, so they do not contribute
to the total luminosity. The memory integral~\eqref{eq:memory-integral}
instead includes the direction-dependent kernel
$[N'_iN'_j/(1-\bm N'\cdot\bm N)]^{\rm TT}$.
With this angular weight, the same cross terms can have nonzero
integrals. We therefore include them when constructing the angular
radiation pattern to be projected into memory.

The magnetic moments are obtained from the charge-current source.
In the normalization of the leading magnetic quadrupole in
Eq.~\eqref{eq:leading-magnetic-quadrupole}, the leading moments
of ranks $\ell=2,3,4$ are
\begin{equation}
 \mathcal M_{i_1\cdots i_\ell}=\sum_{I=A,B}\qG{I}\,
 x_I^{\langle i_1}\cdots x_I^{i_{\ell-1}}
 (\bm x_I\times\bm v_I)^{i_\ell\rangle}.
 \label{eq:memory-magnetic-source-definition}
\end{equation}
Using the Newtonian center-of-mass positions and velocities gives
the leading $\mathcal M_{ijk}$ and $\mathcal M_{ijkl}$ below:
$\bm x_A\times\bm v_A=X_B^2\bm h$ and
$\bm x_B\times\bm v_B=X_A^2\bm h$ leave the charge weight
$X_B^\ell e_A+(-1)^{\ell-1}X_A^\ell e_B$ after division by
$\sqrt G\mu_r$. At ranks three and four this reduces to the
same combinations used by the electric rank-four and rank-five
moments above.
We denote the full relative-1PN coefficient of the magnetic
quadrupole by $\mathfrak q_{{\rm mag},1}$. It includes the
correction from the electromagnetic current.
We use the specific kinetic angular momentum $\bm h$ of
Sec.~\ref{sec:tensor-amplitude-1pn}.
We choose the orbital plane as the $xy$ plane and use its unit
normal $\bm e_z=\bm h/|\bm h|$, with
$\bm h=r^2\Omega\bm e_z$.
The required expressions are
\begin{align}
\mathcal M_{ij}&=\sqrt G\mu_r(\kappa/x)^3\Omega
                  [B_e+x\mathfrak q_{{\rm mag},1}]n_{\langle i}e_{zj\rangle},\nonumber\\
 \mathfrak q_{{\rm mag},1}&=-3f_\gamma B_e-\frac{[(1-2\nu)B_e-\nu^2\Delta_v]}{14}\nonumber\\
 &\quad-\frac{3\Delta_m}{2g}
           [(1+X_B)e_B+(1+X_A)e_A],\nonumber\\
 \mathcal M_{ijk}&=\sqrt G\mu_r [(1-2\nu)\Sigma_v-\nu\bar e]
                    r_{\langle i}r_jh_{k\rangle},\nonumber\\
 \mathcal M_{ijkl}&=\sqrt G\mu_r [(1-2\nu)B_e-\nu^2\Delta_v]
                    r_{\langle i}r_jr_kh_{l\rangle}.
\label{eq:memory-magnetic-moments}
\end{align}
In the Maxwell angular power at order $x^6$, $\mathcal M_{ijk}$
interferes with the electric quadrupole $Q_{ij}$, and $\mathcal M_{ijkl}$
with the leading electric dipole $\bm D_{v0}$. After the memory projection,
these cross terms contribute, respectively, to the terms proportional to
$\Sigma_v[(1-2\nu)\Sigma_v-\nu\bar e]$ and
$\Delta_v[(1-2\nu)B_e-\nu^2\Delta_v]$ in $\mathscr R_{v2}$
[Eq.~\eqref{eq:memory-R2}]. This coefficient is the Maxwell part
of $\mathscr R_2$ in the plus-memory rate~\eqref{eq:memory-rate-qd-plus}.

In $\mathfrak q_{{\rm mag},1}$, $-3f_\gamma B_e$ is the conversion of
$r^3$ to $(\kappa/x)^3$. The term
$-[(1-2\nu)B_e-\nu^2\Delta_v]/14$ is the retarded-current
correction. The last term,
$-3\Delta_m[(1+X_B)e_B+(1+X_A)e_A]/(2g)$, is the
gravitational-potential correction to the electromagnetic current
source. It arises from the metric dependence of the Maxwell action,
as does the charge-density correction in
Eq.~\eqref{eq:maxwell-effective-density}.
To determine the normalization of this correction, we choose Cartesian axes
so that $\bm r$
points along positive $x$ and $\bm v$ along positive $y$ at one instant. In the spatial Maxwell
equation the terms $2U F^{\rm G}_{ji}$ and
$\omega_i\partial_j\Phi^{\rm G}-\omega_j\partial_i\Phi^{\rm G}$
correct the spatial field strength density. The leading potentials
are $A_i^{\rm G}=-\sum_I\qG{I}v_I^i f_I$ up to a gradient and
$\omega_i=-4G\sum_I m_Iv_I^i f_I$ (Appendix~\ref{app:unreduced}).
At every phase $U\bm\nabla\Phi^{\rm G}$ is axisymmetric about the
line of centers and has no azimuthal component. Its magnetic moment
therefore vanishes before taking the time derivative in Maxwell's equation.
For the $xz$ component, integration by parts in the remaining
spatial divergence gives
\begin{align}
\left.\mathcal M_{xz}\right|_{\rm field}
 &=-\frac{3G}{4}\Delta_m r^2\Omega
 \bigl[m_A\qG{B}(1+X_B)\nonumber\\
 &+m_B\qG{A}(1+X_A)\bigr].
\label{eq:magnetic-current-potential}
\end{align}
In this step the two-body integrals follow by differentiating
$\mathrm{FP}\int y_i f_Af_B\,\dd^3y=-\pi r(x_{Ai}+x_{Bi})$
with respect to the source positions. Using
$\big(n_{\langle i}e_{zj\rangle}\big)_{xz}=1/2$ and $GM/r=x/g+\ord{x^2}$
recovers the potential term in $\mathfrak q_{{\rm mag},1}$.
This correction enters $\mathscr R_{v2}$ below.

\subsection{Evaluated angular projections}
The angular patterns use
$c'=\cos\theta'=\bm N'\cdot\bm e_z$, defined in
Sec.~\ref{sec:memory-circular-leading}. Here $\theta'$ is the angle
between the emission direction $\bm N'$ and the orbital normal
$\bm e_z$, while $\cos\iota=\bm N\cdot\bm e_z$ fixes the observer
inclination. The angular projections are expressed directly in
$\cos\iota$ and $\sin\iota$.
We form the angular flux from scalar and transverse electric news
through rank five, magnetic news through rank four, and the tensor
modes in Table~\ref{tab:complete-modes}. The orbital average obeys
$\langle e^{i(m-m')\Phi}\rangle=\delta_{mm'}$, so products with
the same azimuthal index $m$ survive even when their angular ranks
$\ell$ differ.
In the observer coordinates of Eq.~\eqref{eq:memory-rate-nlo},
$\zeta_N=\bm N'\cdot\bm N$ and $\zeta$ is the azimuth around
$\bm N$ measured from the plus-polarization axis.
Thus $\dd\Omega'=\dd\zeta_N\dd\zeta$ and
$c'=\sin\iota\sqrt{1-\zeta_N^2}\cos\zeta+\cos\iota\zeta_N$.
We integrate the orbit-averaged patterns with the plus-memory kernel
$(1+\zeta_N)\cos2\zeta$ in Eq.~\eqref{eq:memory-rate-nlo}.
The integrals of $1,c'^2,c'^4$ against this kernel, divided by
$2\pi$, are respectively
$0$, $\sin^2\iota/3$, and
$2\sin^2\iota(2+\cos^2\iota)/15$.
A leading channel $i$ with luminosity $\mathcal F_i$ contributes
$(G\sin^2\iota/D_L)W_i\mathcal F_i$ to $\dot h_+$. We obtain the
signed, dimensionless weight $W_i$ by projecting the normalized
angular pattern $\mathcal P_i(c')$ of Eq.~\eqref{eq:memory-angular-distribution}
onto the observer's plus polarization and factoring out $\sin^2\iota$,
\begin{equation}
W_i=\frac{2}{\sin^2\iota}\int\dd\Omega'\,
 (1+\zeta_N)\cos2\zeta\,\mathcal P_i(c').
\label{eq:memory-projection-weights}
\end{equation}
Substituting the patterns from Table~\ref{tab:leading-angular-patterns}
into Eq.~\eqref{eq:memory-projection-weights} gives the weights
listed in that table. For example, the scalar dipole pattern
$3(1-c'^2)/(8\pi)$ has weight
\begin{equation}
\frac{2}{\sin^2\iota}\frac{3}{8\pi}(2\pi)
 \left(-\frac{\sin^2\iota}{3}\right)=-\frac12.
\label{eq:memory-scalar-dipole-weight}
\end{equation}
Inserting $\dd\mathcal F/\dd\Omega'
=\sum_i\mathcal F_i\mathcal P_i(c')$ into
Eq.~\eqref{eq:memory-rate-nlo} then gives
\begin{equation}
\dot h_+=\frac{G\sin^2\iota}{D_L}\sum_iW_i\mathcal F_i.
\label{eq:memory-weighted-luminosities}
\end{equation}
Time integration with $\Delta E_i=\int\mathcal F_i\dd t$
yields Eq.~\eqref{eq:memory-all}; the cross projection vanishes
by the reflection symmetry described in
Sec.~\ref{sec:memory-circular-leading}.

To check the luminosity coefficients, we use the normalization
$\mathcal F_0=32\nu^2/(5Gg^2)$ of Eq.~\eqref{eq:qd-tensor-flux}
and integrate the angular flux without the memory kernel. For example,
$\int N'_iN'_j\dd\Omega'=4\pi\delta_{ij}/3$ gives the two leading
dipole powers. The two powers add in the total luminosity. In the
plus-memory rate they carry the scalar dipole weight $W_{sD}=-1/2$
and the Maxwell dipole weight $W_{vD}=1/4$, obtained from
Eq.~\eqref{eq:memory-projection-weights} and listed in
Table~\ref{tab:leading-angular-patterns}. The two combinations are
\begin{align}
\mathcal F_{sD}+\mathcal F_{vD}&=\mathcal F_0x^5\frac b x,\nonumber\\
-\frac12\mathcal F_{sD}+\frac14\mathcal F_{vD}
 &=\frac{\nu^2x^4}{6Gg^2}(\Delta_v^2-\Delta_s^2).
\label{eq:memory-leading-dipole-luminosity}
\end{align}
The second line gives $\mathscr R_0$ in
Eq.~\eqref{eq:memory-leading-projection-coefficients} after applying
the prefactor in Eq.~\eqref{eq:memory-weighted-luminosities}.
The coefficients of $\mathcal F_0x^5$, $\mathcal F_0x^{11/2}$,
and $\mathcal F_0x^6$ in the integrated scalar-plus-Maxwell flux
are $\delta_0,\tau_D,\delta_1$, respectively.
Likewise, the coefficients of $\mathcal F_0x^6$,
$\mathcal F_0x^{13/2}$, and $\mathcal F_0x^7$ in the integrated
tensor flux are $t_1,t_{3/2},t_2$ in
Eq.~\eqref{eq:qd-tensor-series}.
Cross terms between different multipole ranks vanish in these
unweighted integrals by angular orthogonality. They are retained
in the direction-weighted memory projection.

The coefficients $\mathscr R_j$ are defined by the scalar-plus-Maxwell
part of the main-text memory rate~\eqref{eq:memory-rate-qd-plus}.
The indices $j=0,1,3/2,2$ label the terms proportional to
$x^4,x^5,x^{11/2},x^6$, respectively.
We denote their separate scalar and Maxwell contributions by
$\mathscr R_{sj}$ and $\mathscr R_{vj}$, so that
$\mathscr R_j=\mathscr R_{sj}+\mathscr R_{vj}$.
The leading and tail coefficients are given in
Eq.~\eqref{eq:memory-leading-projection-coefficients}; the next term is
\begin{align}
 \frac{\mathscr R_{s1}}{\sin^2\iota}={}&-\frac{\Delta_sd_{s1}}3
       -\frac4{15}(3-\cos^2\iota)\Sigma_s^2
       +\frac{1-\cos^2\iota}{60}\Delta_sB_\alpha,\nonumber\\
 \frac{\mathscr R_{v1}}{\sin^2\iota}={}&\frac{\Delta_vd_{v1}}3
       -\frac4{15}(2+\cos^2\iota)\Sigma_v^2
       +\frac{11+\cos^2\iota}{60}\Delta_vB_e.
\label{eq:memory-R01}
\end{align}
In $\mathscr R_{s1}$, the three terms are the leading-dipole/1PN-dipole
interference, the leading scalar-quadrupole power, and the
dipole--octupole interference, respectively.
The first two terms of $\mathscr R_{v1}$ have the corresponding
electric origins; its last term combines dipole--octupole and
dipole--magnetic-quadrupole interferences.
The ratios by $\sin^2\iota$ below denote polynomials and are regular at
$\sin\iota=0$; the physical projections vanish there.
The higher source coefficients needed by the QD memory are
\begin{align}
 \frac{\mathscr R_{s2}}{\sin^2\iota}={}&
 -\frac{d_{s1}^2+2\Delta_sd_{s2}}6
 -\frac8{15}(3-\cos^2\iota)\Sigma_s\mathfrak q_{s1}\nonumber\\
 &+\frac{1-\cos^2\iota}{60}
    \left[B_\alpha d_{s1}-3f_\gamma\Delta_sB_\alpha
                            -\frac{\Delta_sV_{s3}}g\right]\nonumber\\
 &-\frac{(\cos^2\iota-1)(\cos^2\iota-25)}{2688}\Delta_s\nonumber\\
 &\quad\times[(1-2\nu)B_\alpha-\nu^2\Delta_s]\nonumber\\
 &+\frac2{21}(1-\cos^2\iota)^2\Sigma_s [(1-2\nu)\Sigma_s-\nu S_0]\nonumber\\
 &-\left(\frac{27375\cos^4\iota-98438\cos^2\iota+158551}{67200}\right)B_\alpha^2,
 \label{eq:memory-Rs2}\\[1mm]
 \frac{\mathscr R_{v2}}{\sin^2\iota}={}&
 \frac{d_{v1}^2+2\Delta_vd_{v2}}6
 -\frac8{15}(2+\cos^2\iota)\Sigma_v\mathfrak q_{v1}\nonumber\\
 &+\frac{11+\cos^2\iota}{60}B_e d_{v1}
       -\frac{1+\cos^2\iota}{20}f_\gamma\Delta_vB_e\nonumber\\
 &-\frac{1+\cos^2\iota}{60g}(1-3\nu)\Delta_v^2
       +\frac{\Delta_v\mathfrak q_{{\rm mag},1}}6\nonumber\\
 &+\frac{5\cos^4\iota+38\cos^2\iota-27}{13440}\Delta_v\nonumber\\
 &\times[(1-2\nu)B_e-\nu^2\Delta_v]\nonumber\\
 &+\frac2{63}(1-\cos^2\iota)(3\cos^2\iota+17)\Sigma_v\nonumber\\
 &\times[(1-2\nu)\Sigma_v-\nu\bar e]\nonumber\\
 &+\frac{9125\cos^4\iota+1478\cos^2\iota-49163}{22400}B_e^2.
\label{eq:memory-R2}
\end{align}
The first term in each expression contains the squared 1PN dipole
correction and the interference of the leading and 2PN dipoles;
the second contains the leading/1PN quadrupole interference.
The following terms retain the corrected dipole--octupole and
magnetic contributions, dipole--rank-five and quadrupole--rank-four
interferences, and higher-multipole powers.
These angular contributions explain why $\mathscr R_2$ cannot be
obtained from the sky-integrated coefficient $\delta_1$ alone.

The tensor coefficients are $k_{22}$ from
Eq.~\eqref{eq:tensor-mode-coefficient} and $z_{22}$ and the other
$k_{\ell m}$ from Eqs.~\eqref{eq:complete-tensor-quadrupole}--\eqref{eq:complete-mode-corrections}.
Their normalization is given in Eq.~\eqref{eq:normalized-source-modes}.
The tensor coefficients $\mathscr T_0,\mathscr T_{3/2}$ are in
Eq.~\eqref{eq:memory-leading-projection-coefficients}.
The two remaining coefficients multiply $x^6$ and $x^7$,
respectively, in the memory rate~\eqref{eq:memory-rate-qd-plus}.
At relative 1PN we obtain
\begin{align}
\frac{\mathscr T_1}{\sin^2\iota}={}&
 \frac8{15}(17+\cos^2\iota)k_{22}\nonumber\\
&+\frac1{8064}\bigl[(10836\nu-2517)\cos^4\iota\nonumber\\
&+(93432\nu-18622)\cos^2\iota\nonumber\\
&+34579-108876\nu\bigr].
\label{eq:memory-T01}
\end{align}
The term proportional to $k_{22}$ is the correction from the dominant
tensor mode. The polynomial in $\cos\iota$ collects the other mode
products retained at this order.

In Eq.~\eqref{eq:memory-L-coefficients}, $\mathscr T_1$ contributes
$-b\mathscr T_1$ to $L_0$ and $a_0\mathscr T_1$ to $L_1$. These
multiply $x_{\rm fin}-x_{\rm ini}$ and
$(x_{\rm fin}^2-x_{\rm ini}^2)/2$ in Eq.~\eqref{eq:memory-QD-final}.
The same kernel term $-b/x$ brings the 2PN source into $L_1$
as $-b\mathscr T_2$, with
\begingroup
\setlength{\jot}{8pt}
\begin{align}
\frac{\mathscr T_2}{\sin^2\iota}={}&
 \frac4{15}(17+\cos^2\iota)(k_{22}^2+2z_{22})\nonumber\\
 &+\frac{\sum_{j=0}^3 A_{2j}(\nu)\cos^{2j}\iota}{111767040}\nonumber\\
 &+(1-3\nu)\biggl[
  \frac2{63}(\cos^2\iota+23)(3\cos^2\iota+5)k_{22}\nonumber\\
 &+\frac{16}{9}(\cos^2\iota+2)k_{32}\nonumber\\
 &+\frac2{21}(\cos^4\iota+6\cos^2\iota+1)k_{42}\biggr]\nonumber\\
 &-\Delta_m^2\biggl[
    \frac{7\cos^2\iota+9}{90}k_{21}\nonumber\\
 &+\frac{45\cos^4\iota+734\cos^2\iota-747}{40320}k_{31}\nonumber\\[4pt]
 &+\frac{243(3\cos^4\iota+34\cos^2\iota-5)}{896}k_{33}\biggr].
\label{eq:memory-T2}
\end{align}
\endgroup
In Table~\ref{tab:memory-p2}, we give the coefficients of $A_0(\nu)$,
$A_2(\nu)$, $A_4(\nu)$, and $A_6(\nu)$ in the second term of
Eq.~\eqref{eq:memory-T2}. The row labeled $2j$ contains the constant,
linear, and quadratic coefficients in
$A_{2j}(\nu)=A_{2j,0}+A_{2j,1}\nu+A_{2j,2}\nu^2$.
Each $A_{2j}(\nu)$ multiplies $\cos^{2j}\iota$.

For an edge-on binary ($\cos\iota=0$), the sum in
\mbox{Eq.~\eqref{eq:memory-T2}} reduces to $A_0(\nu)$. If the masses are
equal ($\nu=1/4$), the polynomial contribution to $\mathscr T_2$ is
\begin{equation}
\left.\frac{\sin^2\iota}{111767040}
 \sum_{j=0}^3 A_{2j}(\nu)\cos^{2j}\iota\right|_{\nu=1/4,\,\iota=\pi/2}
 =-\frac{929363}{3492720}.
\label{eq:memory-T2-polynomial}
\end{equation}
For any inclination, the polynomial contributes to $L_1$ through
$-b\mathscr T_2$ in Eq.~\eqref{eq:memory-L-coefficients} and hence to
the term proportional to $x_{\rm fin}^2-x_{\rm ini}^2$ in
Eq.~\eqref{eq:memory-QD-final}.
\begin{center}
\begin{minipage}{\columnwidth}
\makeatletter
\def\@captype{table}
\makeatother
\centering\footnotesize\setlength{\tabcolsep}{4pt}
\caption{Coefficients of $A_{2j}(\nu)=A_{2j,0}+
A_{2j,1}\nu+A_{2j,2}\nu^2$ in
Eq.~\eqref{eq:memory-T2}.}
\label{tab:memory-p2}
\begin{tabular}{|c|r|r|r|}\hline
$2j$&$A_{2j,0}$&$A_{2j,1}$&$A_{2j,2}$\\\hline
0&192812969&$-1159060470$&1075400520\\
2&$-1029571671$&6185031690&$-9201161400$\\
4&118433059&$-687943890$&1516705560\\
6&40748939&$-243665730$&395259480\\\hline
\end{tabular}
\end{minipage}
\end{center}

\makeatletter
\let\grqc@bib@device\bib@device
\def\bib@device#1#2{\vskip12\p@\grqc@bib@device{#1}{#2}}
\makeatother
\raggedbottom
\bibliographystyle{mybibstyle}
\bibliography{bib,review-references}
\end{document}